\documentclass[lettersize,journal]{IEEEtran}
\usepackage{amsmath,amsfonts}
\usepackage{algorithmic}
\usepackage{algorithm}
\usepackage{array}
\usepackage[caption=false,font=footnotesize]{subfig}
\usepackage{textcomp}
\usepackage{stfloats}
\usepackage{url}
\usepackage{verbatim}
\usepackage{graphicx}
\usepackage{cite}
\usepackage{xcolor}
\usepackage{amssymb}
\usepackage{multirow}
\usepackage{amsmath,amsfonts}
\newtheorem{lemma}{Lemma}

\begin{document}

\title{Model-Based Near-Field Channel Charting for Extremely Large-Scale Antenna Arrays}

\author{Yonghong Jiang,~\IEEEmembership{Graduate Student Member,~IEEE}, and~Ender Ayanoglu,~\IEEEmembership{Fellow,~IEEE}  % <-this % stops a space
\thanks{The authors are with the Department of Electrical Engineering and Computer Science, University of California, Irvine, Irvine, CA 92617, USA. Emails: yonghonj@uci.edu, ayanoglu@uci.edu.}}% <-this % stops a space


\maketitle

\begin{abstract}
Channel charting (CC) recovers the spatial layout of users from channel state information (CSI) without labeled locations. In extremely large-scale antenna array (ELAA) systems, however, spherical wavefronts degrade the accuracy of conventional far-field methods. To address this issue, we formulate a 3D multi-subcarrier near-field channel model incorporating spherical-wave propagation and multipath scattering, and propose a model-based near-field CC framework. Using the Fresnel approximation, we analyze the coherence between 3D steering vectors, derive an analytical upper bound on linear phase distortion, and obtain a nonuniform range-sampling rule. Based on this rule, we construct an offline codebook of exact spherical-wave steering vectors and evaluate it online via Bartlett, minimum variance distortionless response (MVDR), multiple signal classification (MUSIC), and minimum-norm estimators. For fixed array and codebook sizes, the online computational cost scales linearly with the number of users. Simulation results show that the proposed nonuniform codebook substantially reduces storage requirements and online runtime relative to a uniform codebook, with virtually unchanged trustworthiness (TW) and continuity (CT). Moreover, the near-field Bartlett, MVDR, and MUSIC estimators accurately recover the 2D user geometry and outperform principal component analysis (PCA) and Sammon's mapping (SM) baselines.

\end{abstract}

%\blfootnote{The authors are with the Department of Electrical Engineering and Computer Science, %University of California, Irvine.}


\section{Introduction}
\IEEEPARstart{T}{he} IMT-2030 framework identifies high-accuracy positioning and spatial awareness as essential capabilities for sixth-generation (6G) wireless networks~\cite{RecommendationITURM21600, pennanen6GIntelligentNetwork2025}. Conventional wireless localization and fingerprinting techniques~\cite{heWiFiFingerprintBasedIndoor2016, voSurveyFingerprintBasedOutdoor2016, savicFingerprintingBasedPositioning2015, vieiraDeepConvolutionalNeural2017} rely on labor-intensive site surveys and supervised training with labeled ground-truth coordinates, which do not scale well to dynamically changing radio environments. Moreover, application-layer positioning services such as global navigation satellite systems (GNSS) are generally unavailable within the cellular radio access network (RAN)~\cite{studerChannelChartingLocating2018}.

Channel charting (CC)~\cite{studerChannelChartingLocating2018} offers an unsupervised alternative that exploits spatial information embedded in channel state information (CSI) to construct a low-dimensional representation preserving local spatial relationships without requiring labeled user equipment (UE) locations. Since its introduction, CC has attracted extensive research interest across architectural, algorithmic, and application fronts. For multipoint CC, recent studies have shifted from centralized schemes---where all access points (APs) aggregate raw CSI at a central node for joint dimensionality reduction~\cite{alyRef2,alyRef6,alyRef9,alyRef14,alyRef20}---toward distributed local charting at each AP combined with cross-site alignment over overlapping coverage regions, substantially reducing fronthaul bandwidth overhead~\cite{garauBurgueraDistributedMultipointChannel2026,garauBurgueraDistributedAlgorithmsWideArea2026,vindasMultiSiteWirelessChannel2024}. Methodologically, CC algorithms have evolved from temporal-proximity-based triplet construction to refined loss designs, online mapping, and empirical validation~\cite{alyRef8,alyRef11,alyRef16,alyRef19,alyRef21}. On the application side, CC has been extended from cellular signal-to-noise ratio (SNR) prediction~\cite{alyRef7} to beam-level SNR prediction~\cite{alyRef13} and beam tracking~\cite{alyRef23}, as well as pilot reuse and allocation in multi-cell and cell-free massive MIMO networks~\cite{alyRef10,alyRef22,garauBurgueraPilotAllocationCellFree2024}. Furthermore, CC has recently been leveraged for long-horizon channel prediction by extrapolating UE trajectories in the channel chart and interpolating future high-dimensional CSI, outperforming conventional Wiener predictors on real-world distributed massive MIMO measurements~\cite{stephanChannelChartingBasedChannel2025}.

Existing CC techniques can be broadly categorized into data-driven and model-based approaches. Representative data-driven methods, such as principal component analysis (PCA) and Sammon's mapping (SM)~\cite{studerChannelChartingLocating2018}, operate as global batch algorithms that require CSI from all UEs simultaneously; consequently, they scale unfavorably with the number of UEs $U$, lack native out-of-sample mapping, and struggle to unfold highly nonlinear channel manifolds, often leading to severe geometric distortion or topological collapse. Although neural-network-based CC approaches enable parametric online mapping, they require extensive offline training and offer limited physical interpretability. In contrast, our previous works~\cite{alyModelBasedApproachesChannel2024, jiangAlternativeChannelCharting2024} proposed model-based CC techniques---including Bartlett, minimum variance distortionless response (MVDR, also known as Capon's algorithm), multiple signal classification (MUSIC), and minimum-norm estimators---to directly extract angle-of-arrival (AoA) and distance information embedded in the physical channel model and map each UE independently onto a 2D channel chart. However, these methods rely on the far-field planar-wavefront assumption. Under this planar-wavefront model, the spatial steering vector contains no range information; consequently, prior far-field model-based CC schemes~\cite{alyModelBasedApproachesChannel2024,jiangAlternativeChannelCharting2024} estimate the range separately via frequency-domain phase differences across subcarriers (i.e., time-of-arrival (ToA) estimation). Because the frequency-domain phase varies linearly with distance, uniform range sampling is sufficient in that setting; however, accurate ToA estimation implicitly relies on strict clock synchronization between the BS and UEs. In contrast, exploiting the nonlinear curvature of the spherical wavefront in the radiative near-field enables joint spatial-domain angle and range estimation without requiring tight clock synchronization, while motivating the use of a nonuniform range-sampling codebook to compress the resulting 2D spatial search space.

As antenna apertures grow in extremely large-scale antenna array (ELAA) systems, wavefront curvature becomes appreciable across the array, making the near-field channel response dependent on both the direction and range of the UE~\cite{luTutorialNearFieldXLMIMO2024, leiNearFieldUserLocalization2025}. Extending model-based CC to this near-field regime therefore requires a joint 2D angle--range search. Because the candidate steering vectors depend solely on the known array geometry and are independent of the instantaneous CSI, they can be precomputed offline and stacked into a codebook. However, a uniformly sampled codebook incurs prohibitive storage and online computational overhead while suffering from severe candidate redundancy at larger ranges. Although a 2D nonuniform polar-domain range-sampling strategy based on steering-vector coherence was developed in~\cite{cuiChannelEstimationExtremely2022a}, in practical 3D scenarios the elevation offset between the base station (BS) and UEs introduces inherent coupling between the azimuth angle and slant range, rendering 2D decoupled sampling rules inapplicable.

To address these challenges, this paper proposes a 3D-aware, model-based near-field channel charting framework for ELAA systems. Our main contributions are summarized as follows:
\begin{itemize}
    \item We formulate a 3D fixed-height, multi-subcarrier near-field channel model for uplink ELAA systems that incorporates exact spherical-wavefront line-of-sight (LoS) propagation, point-scatterer non-line-of-sight (NLoS) multipath components, and power-normalized $K$-factor ($\kappa$) weighting, enabling controlled evaluation from pure NLoS to LoS-dominated regimes.

    \item We analyze the coherence between neighboring near-field steering vectors under a fixed-height 3D propagation geometry via the Fresnel approximation, establish an analytical upper bound on the elevation-induced linear phase distortion, and derive a nonuniform range-sampling rule whose unique grid points are computed via the bisection method. Here, coherence means, in the context of two UEs at different locations, how strongly their channels are related. We further provide an \emph{a posteriori} phase-error verification and end-fire analysis, and assemble the offline codebook using exact spherical-wave steering vectors.
    \item  We decouple offline codebook construction from online estimation and integrate the precomputed codebook into four vectorized spatial spectrum estimators---subspace-based MUSIC-NF and MinNorm-NF, and beamforming-based Bartlett-NF and MVDR-NF. By exploiting factored matrix evaluations, the proposed framework avoids forming full $Q \times Q$ matrices where $Q$ is the number of candidates, supports per-UE online charting, and scales linearly with the number of UEs $U$.
    \item We systematically evaluate the proposed framework across uniform and nonuniform codebooks as well as different factors $\kappa$ between the LoS and NLoS components, benchmarking against data-driven PCA and SM in terms of trustworthiness (TW), continuity (CT), empirical runtime, and theoretical big-$\mathcal{O}$ complexity.
\end{itemize}
Simulation results demonstrate that the nonuniform codebook reduces storage overhead by an order of magnitude and achieves $6.2\times$--$12.5\times$ online runtime speedups with virtually lossless charting accuracy, while Bartlett-NF, MVDR-NF, and MUSIC-NF accurately recover the 2D spatial geometry and substantially outperform PCA and SM.

It is worth clarifying how this work builds upon and fundamentally differs from the 2D polar-domain representation in~\cite{cuiChannelEstimationExtremely2022a} beyond adopting the Fresnel-integral coherence principle. First, whereas~\cite{cuiChannelEstimationExtremely2022a} addresses near-field channel estimation under a 2D propagation geometry where the spatial angle and distance are decoupled, this paper targets unsupervised, model-based near-field CC under a practical 3D fixed-height geometry. In this 3D setting, the elevation offset between the BS and UEs induces inherent coupling between the azimuth angle and slant range: Specifically, even for two candidate locations sharing the same azimuth angle, their spatial-direction parameters generally differ due to the dependence on slant range, which introduces a non-zero linear phase perturbation absent in~\cite{cuiChannelEstimationExtremely2022a}. Second, accounting for this 3D coupling reformulates the coherence-based range-sampling rule from a 2D closed-form expression into a nonlinear cubic equation incorporating an elevation-dependent curvature term; we establish its strict monotonicity to guarantee unique numerical solutions via the bisection method, derive an analytical upper bound on the elevation-induced linear phase distortion, and provide both an \emph{a posteriori} phase-error verification and an end-fire analysis. Finally, while the Fresnel approximation guides the nonuniform grid construction, we assemble the offline codebook using exact spherical-wave steering vectors and integrate it into four factored, vectorized spectral estimators to enable per-UE online charting with linear complexity in the number of UEs $U$.

The remainder of this paper is organized as follows. Section~II introduces the 3D system geometry and formulates the multi-subcarrier near-field channel model. Section~III derives the 3D spherical-wavefront steering vector, presents the coherence-based nonuniform range-sampling rule, and provides an \emph{a posteriori} phase-error verification along with an end-fire analysis. Section~IV details the online model-based near-field CC estimators and the 2D channel chart construction procedure. Section~V evaluates the charting performance across different codebooks and factors $\kappa$ and analyzes the computational complexity of each algorithm. Finally, Section~VI concludes the paper.

\emph{Notation:} Throughout this paper, boldface lowercase and uppercase letters denote column vectors and matrices, respectively, while calligraphic letters denote sets. The operators $(\cdot)^T$, $(\cdot)^H$, and $(\cdot)^{-1}$ denote the transpose, Hermitian transpose, and matrix inverse, respectively. The $(b,n)$-th entry of a matrix $\mathbf{A}$ and the $b$-th entry of a vector $\mathbf{a}$ are denoted by $[\mathbf{A}]_{b,n}$ and $[\mathbf{a}]_b$, respectively. Moreover, $|\cdot|$ denotes the magnitude of a scalar or the cardinality of a set, $\|\cdot\|_2$ denotes the Euclidean ($\ell_2$) norm, $\|\cdot\|_F$ denotes the Frobenius norm, and $\mathrm{diag}(\cdot)$ extracts the main diagonal of a square matrix as a column vector. The sets of positive integers, $M \times N$ real matrices, and $M \times N$ complex matrices are denoted by $\mathbb{Z}^+$, $\mathbb{R}^{M \times N}$, and $\mathbb{C}^{M \times N}$, respectively. Finally, $\mathbf{I}_B$ denotes the $B \times B$ identity matrix, and $\mathcal{CN}(0, \sigma_n^2)$ represents the circularly symmetric complex Gaussian distribution with zero mean and variance $\sigma_n^2$.

\section{Near-Field Channel Model}
\subsection{System Geometry}
\begin{figure}[!t]
    \centering
    \includegraphics[width=0.95\columnwidth]{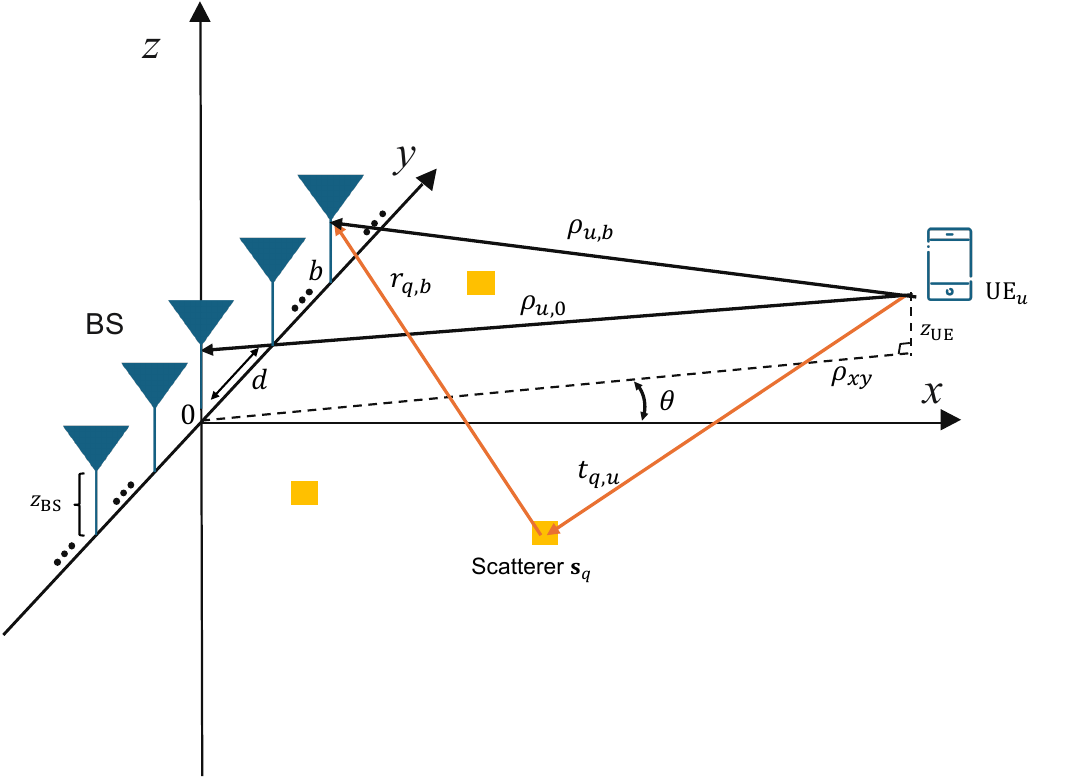}
    \caption{System geometry with a ULA deployed along the $y$-axis.}
    \label{fig:near-field_channel}
\end{figure}

We consider an uplink single-input multiple-output (SIMO) system in which $U$ single-antenna UEs transmit to a base station (BS) equipped with a $B$-element uniform linear array (ULA). Fig.~\ref{fig:near-field_channel} illustrates the three-dimensional (3D) propagation scenario. Specifically, the BS ULA is deployed along the $y$-axis at height $z_{\tt{BS}}$ and centered at the origin, with an adjacent element spacing of $d = \lambda_c / 2$, where $\lambda_c$ denotes the carrier wavelength. For UE~$u \in \{1,\ldots,U\}$, let $\rho_{u,0}$ and $\rho_{u,b}$ denote its Euclidean distances to the array center and to the $b$-th array element ($b \in \{1,\ldots,B\}$), respectively. Furthermore, let $\rho_{xy}$ denote the magnitude of the projection of the displacement vector from the array center to UE~$u$ onto the $xy$-plane, and let $\theta$ denote the azimuth angle measured from the positive $x$-axis to this projection. In addition, environmental scatterers are modeled as $L$ point scatterers. For the $q$-th scatterer ($q \in \{1,\ldots,L\}$) located at $\boldsymbol{s}_q$, let $t_{q,u}$ denote the distance from UE~$u$ to $\boldsymbol{s}_q$, and let $r_{q,b}$ denote the distance from $\boldsymbol{s}_q$ to the $b$-th BS antenna element.
\subsection{Near-Field Channel Model}
The signal transmitted from UE~$u$ reaches the BS via a direct line-of-sight (LoS) path as well as $L$ non-line-of-sight (NLoS) paths induced by the point scatterers. Following~\cite{luCommunicatingExtremelyLargeScale2022}, the LoS channel state information (CSI) at the $b$-th array element and the $n$-th subcarrier ($n \in \{1,\ldots,N_{\mathrm{sc}}\}$) is expressed as
\begin{align}
    [\mathbf{H}_u^{\mathrm{LoS}}]_{b,n}
    = \frac{\lambda_n}{4\pi \rho_{u,b}}
      e^{-j\frac{2\pi}{\lambda_n}\rho_{u,b}},
\end{align}
where $\lambda_n$ denotes the wavelength corresponding to the $n$-th subcarrier frequency. Note that$\sqrt{\beta_0}$ in~\cite{luCommunicatingExtremelyLargeScale2022} is equal to $\lambda_n/4\pi$ with unity transmit and receive antenna gains at the reference distance 1~$\text{m}$.

Following~\cite{dongNearFieldSpatialCorrelation2022a}, the NLoS CSI between UE~$u$ and the BS via the point scatterers is modeled as
\begin{align}
    [\mathbf{H}_u^{\mathrm{NLoS}}]_{b,n} = \sum_{q=1}^{L} \frac{\lambda_n \sqrt{\sigma_q}}{(4\pi)^{3/2} t_{q,u} r_{q,b}} e^{-j\frac{2\pi}{\lambda_n}(t_{q,u} + r_{q,b}) + j\psi_q},
\end{align}
where $\sigma_q \sim \mathrm{Exp}(\alpha)$ denotes the radar cross section (RCS) of the $q$-th scatterer with rate parameter $\alpha$, and $\psi_q \sim \mathcal{U}[-\pi, \pi)$ represents its independent random reflection phase.

In matrix form, the LoS and NLoS channel matrices for UE~$u$ are denoted by $\mathbf{H}_u^{\mathrm{LoS}}, \mathbf{H}_u^{\mathrm{NLoS}} \in \mathbb{C}^{B \times N_{\mathrm{sc}}}$, respectively, where $N_{\mathrm{sc}}$ is the total number of subcarriers. Specifically, the NLoS channel matrix can be compactly written as
\begin{align}
    \mathbf{H}_u^{\mathrm{NLoS}} = \sum_{q=1}^{L} \sqrt{\sigma_q} e^{j\psi_q} \mathbf{G}_{q,u},
\end{align}
where the $(b,n)$-th entry of $\mathbf{G}_{q,u} \in \mathbb{C}^{B \times N_{\mathrm{sc}}}$ is given by
\begin{align}
    [\mathbf{G}_{q,u}]_{b,n} = \frac{\lambda_n}{(4\pi)^{3/2} t_{q,u} r_{q,b}} e^{-j\frac{2\pi}{\lambda_n}(t_{q,u} + r_{q,b})}.
\end{align}
To regulate the relative power between the LoS and NLoS components while preserving the average channel power, $\mathbf{H}_u^{\mathrm{NLoS}}$ is first normalized to match the average power of $\mathbf{H}_u^{\mathrm{LoS}}$ across all users, antennas, and subcarriers:
\begin{align}
    \tilde{\mathbf{H}}_u^{\mathrm{NLoS}} = \sqrt{\frac{P_{\mathrm{LoS}}}{P_{\mathrm{NLoS}}}} \, \mathbf{H}_u^{\mathrm{NLoS}},
\end{align}
where $P_{\mathrm{LoS}} = \frac{1}{U B N_{\mathrm{sc}}} \sum_{u=1}^{U} \Vert\mathbf{H}_u^{\mathrm{LoS}}\Vert_F^2$ and $P_{\mathrm{NLoS}} = \frac{1}{U B N_{\mathrm{sc}}} \sum_{u=1}^{U} \Vert\mathbf{H}_u^{\mathrm{NLoS}}\Vert_F^2$. Consequently, the composite near-field channel matrix for UE~$u$ is formulated as
\begin{align}
    \mathbf{H}_u = \sqrt{\frac{\kappa}{\kappa + 1}} \mathbf{H}_u^{\mathrm{LoS}} + \sqrt{\frac{1}{\kappa + 1}} \tilde{\mathbf{H}}_u^{\mathrm{NLoS}},
    \label{eq:CSI}
\end{align}
where $\kappa \in [0, \infty)$ is an analog of the linear Rician $K$-factor that ties the LoS and NLoS models. In reception, the channel adds $\mathbf{n}_u$, which represents the additive white Gaussian noise (AWGN) vector whose entries are independent and identically distributed (i.i.d.) circularly symmetric complex Gaussian random variables following $\mathcal{CN}(0, \sigma_n^2)$ with noise variance $\sigma_n^2$. Equation (5) performs a global power normalization that scales the NLoS component $\mathbf{H}_u^{\mathrm{NLoS}}$ to match the average power of the LoS component $P_{\mathrm{LoS}}$ across all users, antennas, and subcarriers, following~\cite{ben-itzhakRISEnabledWirelessChannel2026}. This equalizes their baseline power levels so that the factor $\kappa$ in (6) accurately controls the LoS-to-NLoS power ratio while keeping the total average channel power constant at $P_{\mathrm{LoS}}$.

\begin{figure*}[!t]
    \centering
    \includegraphics[width=\textwidth]{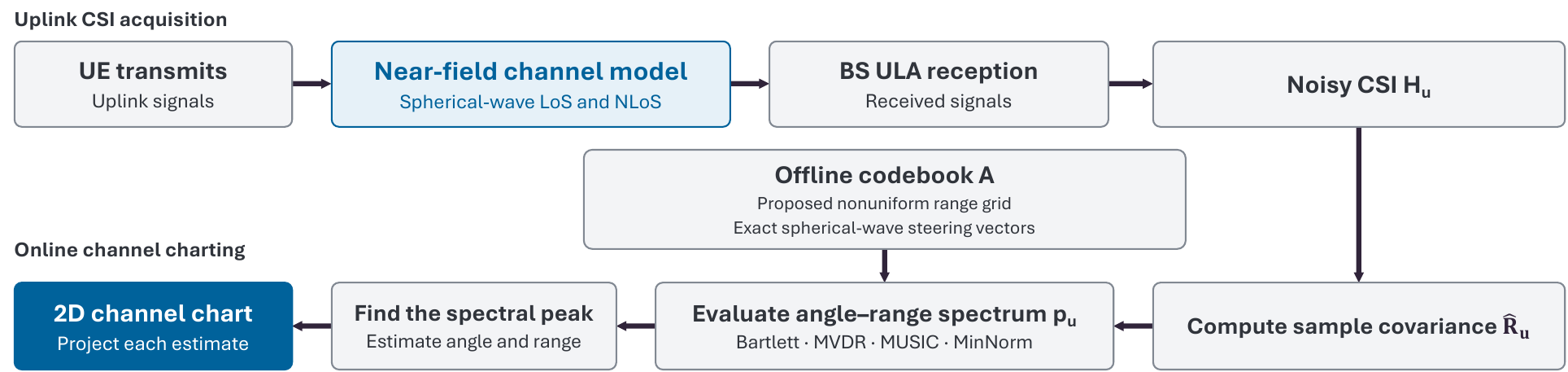}
     \caption{ Overview of the proposed 3D geometry-aware near-field channel charting workflow.}
    \label{fig:flowchart}
\end{figure*}
\section{Proposed 3D Geometry-Aware Nonuniform Codebook Design}
Conventional channel charting~\cite{studerChannelChartingLocating2018} typically assumes that UEs are located in the far-field region, where the planar-wavefront assumption holds and the array steering vector depends solely on the angle-of-arrival (AoA). However, in extremely large-scale antenna array (ELAA) systems with significantly increased array apertures, UEs frequently reside within the Rayleigh distance $2D^2/\lambda_c$, where $D$ denotes the physical aperture of the BS array~\cite{liuNearFieldCommunicationsTutorial2023}. In this radiative near-field regime, spherical-wavefront curvature introduces pronounced range-dependent phase variations across the array. In our previous far-field-region-based work~\cite{jiangAlternativeChannelCharting2024, alyModelBasedApproachesChannel2024}, the steering vector is evaluated at each sampling point. Directly applying this strategy to the near-field scenario incurs prohibitive computational complexity owing to the expanded angle–range search space. Fig.~\ref{fig:flowchart} illustrates the overall two-phase workflow of the proposed 3D geometry-aware near-field channel charting framework, decoupling offline codebook construction from online spectral estimation. To address this issue, a uniform sampling codebook is first introduced as a baseline, followed by the proposed 3D nonuniform range-sampling strategy and the corresponding codebook design. In the following subsections, we first derive the near-field spherical wavefront steering vector and present the uniform sampling codebook. Next, we conduct the coherence analysis to establish the nonuniform range-sampling rule. Subsequently, we provide an a posteriori error verification along with an end-fire analysis, and finally assemble the proposed nonuniform codebook.

\subsection{Near-Field Spherical Wavefront Steering Vector}
Let $\mathbf{p}_0 = [0,0, z_{\mathrm{BS}}]^T$ be the position of the BS center, and let the position of the $b$-th antenna element be $\mathbf{p}_b = [0,t_b, z_{\mathrm{BS}}]^T$, where $t_b = (b-\frac{B+1}{2})d$, $b \in \{1,2,\dots, B\}$, and $d$ is the spacing between adjacent elements. Define the height difference between the UE and the antenna element as $h = z_\mathrm{BS} - z_{\mathrm{UE}}$, thus the horizontal distance $\rho_{xy} = \sqrt{\rho_{u,0}^2-  h^2}$. Therefore, the UE location is expressed as
\begin{align}
    \mathbf{p}(\theta,\rho_{u,0}) = \begin{bmatrix}   \sqrt{\rho_{u,0}^2-h^2}\cos\theta \\   \sqrt{\rho_{u,0}^2-h^2}\sin\theta \\ z_{\mathrm{UE}} \end{bmatrix}.
\end{align}
Under the spherical wavefront propagation model, considering the general situation, let $\rho$ denote the distance from any UE to the center of the BS. Then the normalized steering vector is formulated as~\cite{liuNearFieldCommunicationsTutorial2023,jiangModelBasedApproachesChannel}
\begin{align}
    \mathbf{a}(\theta, \rho) = \frac{1}{\sqrt{B}} \left[e^{-j k_c(\rho_1 - \rho)}, \ldots, e^{-j k_c(\rho_B - \rho)}\right]^T,
    \label{eq:steeringvector}
\end{align}
where $k_c = 2\pi/\lambda_c$ is the wavenumber and $\rho_b = \|\mathbf{p}(\theta, \rho) - \mathbf{p}_b\|_2$.

\subsection{Proposed 3D Coherence-Based Nonuniform Range-Sampling Design}
As seen in~\eqref{eq:steeringvector}, the near-field steering vector is independent of the instantaneous CSI and depends solely on the known 3D array geometry. Consequently, the steering vectors corresponding to candidate locations can be precomputed offline and stored in a codebook. Specifically, we first define a uniform sampling grid $\mathcal{G}_{\mathrm{U}}$ by uniformly sampling $M_\theta$ points over the azimuth interval $[\theta_{\min}, \theta_{\max}]$ and $M_\rho$ points over the range interval $[\rho_{\min}, \rho_{\max}]$, yielding $Q_{\mathrm{U}} = M_\theta M_\rho$ candidate locations:
\begin{align}
    \mathcal{G}_{\mathrm{U}} = \{(\theta_i, \rho_j) \mid i=1,\ldots,M_\theta,\; j=1,\ldots,M_\rho\}.
\end{align}
By stacking the corresponding $Q_{\mathrm{U}}$ exact spherical-wave steering vectors as columns, we construct the uniform codebook matrix $\mathbf{A}_{\mathrm{U}} \in \mathbb{C}^{B\times Q_{\mathrm{U}}}$ as
\begin{align}
    \mathbf{A}_{\mathrm{U}} = \left[\mathbf{a}(\theta_m, \rho_m)\right]_{(\theta_m, \rho_m) \in \mathcal{G}_{\mathrm{U}}}.
\end{align}

Although the offline storage of $\mathbf{A}_{\mathrm{U}}$ avoids online point-by-point steering vector computation, a uniform grid requires a high sampling density to preserve near-field focusing resolution, which still incurs substantial online computational overhead. Moreover, as the distance $\rho$ increases, the spherical-wavefront curvature diminishes nonlinearly, resulting in severe candidate redundancy at larger ranges. While existing polar-domain representations~\cite{cuiChannelEstimationExtremely2022a} address this redundancy under 2D propagation geometry where the spatial angle and distance are decoupled, the elevation offset in our 3D scenario induces inherent coupling between the azimuth angle and slant range, necessitating a reformulation of the geometric relationship. To quantify this redundancy under the 3D geometry and guide an efficient nonuniform sampling strategy, we next analyze the coherence between neighboring near-field steering vectors.
The squared distance between the UE and the $b$-th antenna element is 
\begin{align}
\rho_{u,b}^2(\theta,\rho_{u,0}) &= \Vert \mathbf{p}(\theta,\rho_{u,0}) - \mathbf{p}_b\Vert_2^2 \nonumber\\
&= (\rho_{u,0}^2-h^2)\cos^2\theta \nonumber\\
&\quad + \left(\sqrt{\rho_{u,0}^2-h^2}\sin\theta - t_b\right)^2 + h^2 \nonumber\\
&= \rho_{u,0}^2 + t_b^2 - 2t_b\sqrt{\rho_{u,0}^2-h^2}\sin\theta.
\label{eq:squaredistance}
\end{align}

Following~\cite{cuiChannelEstimationExtremely2022a}, we define the spatial-direction parameter, which represents the normalized projection of the UE direction vector onto the positive $y$-axis of the ULA, as
\begin{align}
    u(\theta,\rho_{u,0}) = \frac{\sqrt{\rho_{u,0}^2-h^2}}{\rho_{u,0}}\sin\theta.
    \label{eq:uthetarho}
\end{align}
Substituting~\eqref{eq:uthetarho} into~\eqref{eq:squaredistance} and applying the Fresnel approximation~\cite{cuiChannelEstimationExtremely2022a}, the propagation distance $\rho_{u,b}(\theta,\rho_{u,0})$ can be approximated as
\begin{align}
    \rho_{u,b}(\theta,\rho_{u,0}) \approx \rho_{u,0} - u(\theta,\rho_{u,0})t_b + \frac{1 - u^2(\theta,\rho_{u,0})}{2\rho_{u,0}} t_b^2.
    \label{eq:rhoub}
\end{align}
By defining $g(\theta,\rho_{u,0}) \triangleq \frac{1 - u^2(\theta,\rho_{u,0})}{\rho_{u,0}}$ to simplify the quadratic term and subtracting the reference distance $\rho_{u,0}$ from both sides of~\eqref{eq:rhoub}, the relative path-length difference is expressed as
\begin{align}
    \rho_{u,b}(\theta,\rho_{u,0}) - \rho_{u,0} \approx -u(\theta,\rho_{u,0})t_b + \frac{1}{2}g(\theta,\rho_{u,0})t_b^2.
    \label{eq:linear-and-nonlinear-phase}
\end{align}
Equation \eqref{eq:linear-and-nonlinear-phase} separates the array-position-dependent path-length difference into a linear term governed by $u(\theta,\rho_{u,0})$ and a quadratic term governed by $g(\theta,\rho_{u,0})$. This separation provides the basis for analyzing the coherence between neighboring codebook candidates. Substituting \eqref{eq:uthetarho} into 
$g(\theta,\rho_{u,0})$ gives the explicit 3D geometry-dependent expression
\begin{align}
    g(\theta,\rho_{u,0})=
\frac{\cos^2\theta}{\rho_{u,0}}
+\frac{h^2\sin^2\theta}{\rho_{u,0}^3}.
\label{eq:def_of_g_theta_rho}
\end{align}

As stated earlier, in the context of two UEs at different locations, coherence refers to how strongly their radio channels are related. We next derive the coherence expression for the proposed 3D polar-domain codebook. Consider two neighboring angle-range candidates
$\mathbf{q}_{i}= (\theta_{i},\rho_{i,0}), \, \mathbf{q}_{j} = (\theta_{j},\rho_{j,0})$. Their steering vector inner product is given by
\begin{equation}
\begin{aligned}
\mathbf a_i^H \mathbf a_j
&= \frac{1}{B}\sum_{b=1}^{B} e^{j k_c\left[(\rho_{i,b}-\rho_{i,0})-(\rho_{j,b}-\rho_{j,0})\right]} \\
&\approx \frac{1}{B}\sum_{b=1}^{B} \exp\left\{j k_c\left[(u_j-u_i)t_b+\frac{g_i-g_j}{2}t_b^2\right]\right\}.
\end{aligned}
\end{equation}
Defining $\Delta u =u_{j} - u_{i}$ and $\Delta g = g_{j} - g_{i}$, the coherence between these candidates can be written as
\begin{align}
    \mu_{ij} \approx \left| \frac1B \sum_{b=1}^{B} \exp\left[ jk_ct_b\Delta u -jk_c\frac{t_b^2}{2}\Delta g \right] \right|. 
    \label{eq:coherence}
\end{align}
To derive a distance-sampling rule, we now restrict attention to two candidates sharing the same azimuth angle $\theta$ but having different distances. Differentiating \eqref{eq:uthetarho} with respect to $\rho_{u,0}$ gives 
\begin{align}
    \frac{\partial u}{\partial\rho_{u,0}} = \frac{h^2\sin\theta} {\rho_{u,0}^3\sqrt{1-h^2/\rho_{u,0}^2}}.
    \label{eq:derutorho}
\end{align}
\begin{lemma}
For two candidate locations sharing the same azimuth angle $\theta$ with ranges $\rho_{i,0}, \rho_{j,0} \ge \rho_{\min} > |h|$ and radial separation $\Delta\rho_{u,0} \triangleq \rho_{j,0} - \rho_{i,0}$, the maximum magnitude of the linear phase term in~\eqref{eq:coherence} is upper-bounded by
\begin{align}
    \Delta\Phi_{\mathrm{Linear}} \triangleq \max_b |k_c t_b \Delta u| \le \frac{k_c(B-1)d}{2}\,\Xi\,|\Delta\rho_{u,0}|,
\end{align}
where $\Xi \triangleq \frac{h^2|\sin\theta|}{\rho_{\min}^3\sqrt{1 - h^2/\rho_{\min}^2}}$.
\end{lemma}

\begin{IEEEproof}
Since $u(\theta, \rho_{u,0})$ is continuously differentiable on $[\rho_{\min}, \infty)$, applying Lagrange's Mean Value Theorem yields $|\Delta u| = \left|\frac{\partial u}{\partial \rho_{u,0}}\right|_{\rho_{u,0}=\xi} |\Delta\rho_{u,0}|$ for some $\xi \in (\rho_{i,0}, \rho_{j,0})$. Differentiating~\eqref{eq:derutorho} with respect to $\rho_{u,0}$ for $\rho_{u,0} > |h|$ gives
\begin{align*}
    \frac{\partial^2 u}{\partial \rho_{u,0}^2} = -\frac{h^2 \sin\theta \left(3\rho_{u,0}^2 - 2h^2\right)}{\rho_{u,0}^3 \left(\rho_{u,0}^2 - h^2\right)^{3/2}}.
\end{align*}
Since $3\rho_{u,0}^2 - 2h^2 > 0$ for all $\rho_{u,0} > |h|$, $\frac{\partial^2 u}{\partial \rho_{u,0}^2}$ always has the opposite sign to $\frac{\partial u}{\partial \rho_{u,0}}$ whenever $\sin\theta \neq 0$. Hence, $\left|\frac{\partial u}{\partial \rho_{u,0}}\right|$ is strictly decreasing on $[\rho_{\min}, \infty)$ and attains its maximum at $\rho_{\min}$, i.e., $|\Delta u| \le \Xi |\Delta\rho_{u,0}|$. Combining this with $\max_b |t_b| = \frac{(B-1)d}{2}$ completes the proof.
\end{IEEEproof}

Although the two candidates share the same azimuth angle $\theta$, their spatial-direction parameters $u(\theta,\rho)$ are generally different because of the dependency on $\rho$. This marks a key distinction from~\cite{cuiChannelEstimationExtremely2022a}. When $\rho_{u,0}\gg h$, the derivative in $\eqref{eq:derutorho}$ becomes small. Therefore, for sufficiently small distance increments, we may approximate $u_i\approx u_j$, provided that the resulting linear phase perturbation is negligible. To isolate the effect of range-focusing in the coherence analysis, we first consider two adjacent candidates with small $\Delta \rho_{u,0}$. When $\Delta \rho_{u,0}$ is sufficiently small such that $\vert{}k_c t_b \Delta u\vert{} \ll 1$, the linear term in the argument of the exponential function~\eqref{eq:coherence} can be ignored. Under this condition, retaining the quadratic curvature mismatch $\Delta g$ reduces $\eqref{eq:coherence}$ to
\begin{align}
    \mu_{ij} \approx \left| \frac1B \sum_{b=1}^{B} \exp\left[ -jk_c\frac{t_b^2}{2}\Delta g \right] \right|. 
    \label{eq:muijofDeltag}
\end{align}
Recall that $g(\theta,\rho_{u,0})=(1-u^2)/\rho_{u,0}$. For two candidates with the same azimuth angle $\theta$, we have
\begin{align}
\Delta g =\frac{1-u_j^2}{\rho_{j,0}}-\frac{1-u_i^2}{\rho_{i,0}}.
 \end{align}
If their spatial-direction parameters are treated as a common value $u$, the inverse-range approximation is 
\begin{align}
|\Delta g| \approx  (1-u^2) \left | \left(\frac{1}{\rho_{j,0}}-\frac{1}{\rho_{i,0}}\right) \right |. 
\end{align}
Applying the Fresnel-integral approximation from Lemma 1 of \cite{cuiChannelEstimationExtremely2022a} to $\eqref{eq:muijofDeltag}$, we obtain
\begin{align}
    \mu_{ij} \approx |G(\beta)|, 
\end{align}
where $G(\beta) =\frac{ C(\beta) + jS(\beta)}{\beta}$ with the parameter $\beta$ defined by $\beta = \sqrt{ \frac{B^2d^2}{2\lambda_{c}}|\Delta g| }.$
Here, $C(\beta)$ and $S(\beta)$ denote the Fresnel integrals \cite{shermanPropertiesFocusedApertures1962}. Thus, the approximate coherence is characterized by the difference $|\Delta g|$, providing a basis for selecting distance samples. To control the coherence between neighboring distance samples, we fix $\beta = \beta_{\Delta}$, which yields a constant sampling increment $|\Delta g| = 1/Z_{\Delta}$, where $Z_{\Delta} \triangleq \frac{B^2 d^2}{2\beta_{\Delta}^2 \lambda_c}$. Uniformly sampling the transformed variable $g$ at each azimuth angle $\theta_i$ and substituting~\eqref{eq:def_of_g_theta_rho} leads to the proposed nonuniform distance-sampling rule:
\begin{align}
    g\bigl(\theta_i, \rho_{i,0}^{(s)}\bigr) = \frac{\cos^2\theta_i}{\rho_{i,0}^{(s)}} + \frac{h^2\sin^2\theta_i}{\bigl(\rho_{i,0}^{(s)}\bigr)^3} = \frac{s}{Z_{\Delta}},
    \label{eq:nonuniform_rule}
\end{align}
where $s \in \mathbb{Z}^+$ is the sampling index and $\rho_{i,0}^{(s)}$ denotes the corresponding range at $\theta_i$. Although the samples are uniformly spaced in $g$, the resulting ranges $\rho_{i,0}^{(s)}$ are nonuniform. To guarantee a unique numerical solution to~\eqref{eq:nonuniform_rule}, we differentiate $g$ with respect to $\rho_{u,0}$:
\begin{align}
    \frac{\partial g}{\partial \rho_{u,0}} = - \frac{\cos^2\theta}{\rho_{u,0}^2} - \frac{3h^2\sin^2 \theta}{\rho_{u,0}^4}.
    \label{eq:dev_g_to_rho}
\end{align}
For $h\ne 0$, $\eqref{eq:dev_g_to_rho}$ is strictly negative over the valid distance domain. On a search interval $[\rho_{\min},\rho_{\max}]$, we retain positive integers $s$ for which $g(\theta_i,\rho_{\max})\le s/Z_\Delta\le g(\theta_i,\rho_{\min})$. Each retained level determines a unique distance, which can be computed using the bisection method~\cite{burdenNumericalAnalysis2011}. 

Note that in~\cite{cuiChannelEstimationExtremely2022a}, $\theta_n$ corresponds to the spatial-direction parameter in $[-1, 1]$, whereas in this paper, $\theta_i$ is the physical azimuth angle itself. Thus, $\theta_n$ in~\cite{cuiChannelEstimationExtremely2022a} corresponds to $u(\theta, \rho)$ in this paper. When $h = 0$, \eqref{eq:uthetarho} reduces to $u(\theta, \rho) = \sin\theta$, and consequently, \eqref{eq:nonuniform_rule} reduces to the same expression in Step~6 of Algorithm~1 of~\cite{cuiChannelEstimationExtremely2022a}.

\subsection{A Posteriori Error Verification, End-Fire Analysis, and Codebook Assembly}
Since the distance samples are obtained numerically using the bisection method, the contribution of the neglected linear phase term is evaluated through a posteriori numerical analysis. Specifically, for each angular grid point, we calculate the linear phase perturbation between consecutive distance samples as
\begin{align}
\Delta \Phi_{i,s}^{\text{Linear}} = k_c\frac{(B-1)d}{2}
\left|u(\theta_i,\rho_{i,0}^{(s+1)})-u(\theta_i,\rho_{i,0}^{(s)})\right|.
\label{eq:linearphase}
\end{align}
The maximum linear phase perturbation is taken over all angular grid points within the azimuth range spanned by the simulated UEs and all pairs of consecutive distance samples at each grid point. It is defined as
\begin{align}
    \Delta\Phi_{\max,\mathrm{UE}}^{\mathrm{Linear}} = \max_{\substack{i:\,\theta_{\min}^{\mathrm{UE}}\le \theta_i\le\theta_{\max}^{\mathrm{UE}} \\ s}} \Delta\Phi_{i,s}^{\mathrm{Linear}},
    \label{eq:maxLinearphase}
\end{align}
where $\theta^{\mathrm{UE}}_{\text{min}} = -77.7^\circ$ and $\theta_{\max}^{\mathrm{UE}} = 78.5^\circ$ are the minimum and maximum azimuth angles of all UEs in our simulation, respectively, encompassing the typical  $[-60^\circ,60^\circ]$ azimuth coverage of a 5G system~\cite{nadeemElevationBeamformingFull2019}. Over the angular grid points within the azimuth range spanned by the simulated UEs, the maximum linear phase perturbation between adjacent range samples is $0.1775\ \mathrm{rad}$, which is below the threshold of $\pi/8$. This threshold corresponds to the conventional maximum phase-error tolerance used in defining the Fraunhofer distance~\cite{selvanFraunhoferFresnelDistances2017}. Therefore, this result supports the validity of neglecting the linear phase term within the UE angular coverage region. 

As $\theta_i$ approaches the endfire directions ($\pm \pi/2$), the horizontal array aperture projection scales with $\cos\theta_i$, causing the effective near-field region to contract and leaving the range-dependent curvature primarily governed by the height offset $h$ via $g(\pm \pi/2, \rho_{u,0}) = h^2/\rho_{u,0}^3$~\cite{FluidAntennaArrayEnabled}. Consequently, fewer integer indices $s$ satisfy the sampling condition in $\eqref{eq:nonuniform_rule}$, and the magnitude of the derivative in $\eqref{eq:dev_g_to_rho}$ diminishes, which naturally yields sparser range samples and larger inter-sample range steps $\vert{}\Delta\rho_{u,0}^{(s)}\vert{}$ near endfire. Rather than indicating a limitation of the proposed formulation, this behavior reflects the physical reduction in range resolution and effective near-field extent toward endfire, thereby avoiding redundant range candidates where spherical-wave curvature weakens. In addition, at least one range candidate is retained for each angular sample to preserve complete angular coverage. Meanwhile, because $\vert{}\sin\theta_i\vert{}$ approaches unity and $\vert{}\Delta\rho_{u,0}^{(s)}\vert{}$ increases near endfire, the linear phase perturbation $\Delta\Phi_{i,s}^{\text{Linear}}$ in $\eqref{eq:linearphase}$ grows toward the angular boundaries and may exceed $\pi/8$ at extreme endfire angles. Within the UE azimuth span $[\theta_{\min}^{\text{UE}}, \theta_{\max}^{\text{UE}}]$ evaluated in $\eqref{eq:maxLinearphase}$, however, $\Delta\Phi_{\max,\text{UE}}^{\text{Linear}}$ remains below $\pi/8$, justifying the omission of the linear phase term during range-grid construction over the active coverage region.

Once the nonuniform angle--range candidate set $\mathcal{G}_{\mathrm{NU}}$ of cardinality $Q_{\mathrm{NU}} = |\mathcal{G}_{\mathrm{NU}}|$ is generated via~\eqref{eq:nonuniform_rule}, the proposed nonuniform codebook $\mathbf{A}_{\mathrm{NU}} \in \mathbb{C}^{B \times Q_{\mathrm{NU}}}$ is assembled by stacking the corresponding exact spherical-wave steering vectors in~\eqref{eq:steeringvector} as columns:
\begin{align}
    \mathbf{A}_{\mathrm{NU}} = \left[\mathbf{a}(\theta_m, \rho_{m,0})\right]_{(\theta_m, \rho_{m,0}) \in \mathcal{G}_{\mathrm{NU}}},
    \label{eq:codebook_nu}
\end{align}
where $q \in \{1, \ldots, Q_{\mathrm{NU}}\}$ indexes the candidates in $\mathcal{G}_{\mathrm{NU}}$, and the $(b,m)$-th entry of $\mathbf{A}_{\mathrm{NU}}$ is given by $[\mathbf{A}_{\mathrm{NU}}]_{b,m} = [\mathbf{a}(\theta_m, \rho_{m,0})]_b$. Note that while the Fresnel approximation is employed to determine the nonuniform sampling grid $\mathcal{G}_{\mathrm{NU}}$, the final codebook $\mathbf{A}_{\mathrm{NU}}$ is constructed using the exact spherical-wave model without any phase approximation.

\begin{table}[!t]
\renewcommand{\arraystretch}{1.1}
\caption{Simulation Parameters}
\label{tab:sim_params}
\centering
\begin{tabular}{|c|c|}
\hline\hline
Parameter & Setting \\
\hline\hline
Antenna array & \begin{tabular}[c]{@{}c@{}}Uniform Linear Array (ULA)\\ with spacing $\lambda_c/2 = 7.495$ cm\end{tabular} \\
\hline
Number of array antennas ($B$) & 201 \\
\hline
SNR  (dB) & 0 \\
\hline
Number of UEs ($U$) & 2048 \\
\hline
Carrier frequency & 2.0 GHz \\
\hline
Bandwidth & 312.5 kHz \\
\hline
Number of subcarriers & 32  \\
\hline
$\beta_{\Delta}$ & 0.2  \\
\hline
$\mathcal{G}_{\mathrm{U}}$ size ($Q_{\mathrm{U}}$) &  325,261\\
\hline
$\mathcal{G}_{\mathrm{NU}}$ size ($Q_{\mathrm{NU}}$) & 31,649  \\
\hline
Number of NLoS paths ($L$) & 5  \\
\hline\hline

\end{tabular}
\label{tb:parameter_setting}
\end{table}
\section{Model-Based Near-Field Channel Charting}
With the offline precomputed near-field codebook $\mathbf{A} \in \mathbb{C}^{B \times Q}$, where $\mathbf{A} \in \{\mathbf{A_{\mathrm{U}}},\mathbf{A_{\mathrm{NU}}}\}$, we now present the online model-based near-field channel charting framework. Consider a multi-subcarrier system with $N_{\mathrm{sc}}$ subcarriers and a narrow fractional bandwidth ($W \ll f_c$), under which the beam-split effect is negligible and all subcarriers share the center-frequency steering vector model in~\eqref{eq:steeringvector}. Given the noisy CSI matrix $\mathbf{H}_u \in \mathbb{C}^{B \times N_{\mathrm{sc}}}$ collected for the $u$-th UE in \eqref{eq:CSI}, we first compute the sample covariance matrix across the $N_{\mathrm{sc}}$ subcarriers as $\hat{\mathbf{R}}_u = \frac{1}{N_{\mathrm{sc}}}\mathbf{H}_u\mathbf{H}_u^H \in \mathbb{C}^{B \times B}$
\subsection{Subspace-Based Algorithms}
To exploit the eigenstructure of the sample covariance matrix, we perform the eigenvalue decomposition (EVD) of $\hat{\mathbf{R}}_u$ as
\begin{align}
    \hat{\mathbf{R}}_u = \mathbf{U}_{s,u}\mathbf{\Lambda}_{s,u}\mathbf{U}_{s,u}^H + \mathbf{U}_{n,u}\mathbf{\Lambda}_{n,u}\mathbf{U}_{n,u}^H,
\end{align}
where the eigenvalues are sorted in descending order of magnitude, $\mathbf{U}_{s,u} \in \mathbb{C}^{B \times L}$ spans the $L$-dimensional signal subspace $\mathcal{S}$, and $\mathbf{U}_{n,u} \in \mathbb{C}^{B \times (B-L)}$ spans the orthogonal noise subspace $\mathcal{N}$. Using the precomputed codebook $\mathbf{A} \in \mathbb{C}^{B \times Q}$, both MUSIC and Minimum Norm evaluate all $Q$ candidates simultaneously~\cite{alyModelBasedApproachesChannel2024,jiangAlternativeChannelCharting2024}, where $Q$ can be $Q_\mathrm{U}$ or $Q_\mathrm{NU}$.

\textit{1) MUSIC:} Exploiting the orthogonality between $\mathcal{S}$ and $\mathcal{N}$, the near-field MUSIC spatial spectrum vector $\mathbf{p}_{\mathrm{MUSIC},u} \in \mathbb{R}^{Q}$ over the codebook $\mathbf{A}$ is given by
\begin{align}
    \mathbf{p}_{\mathrm{MUSIC},u} = \frac{1}{\mathrm{diag}\!\left(\mathbf{A}^H \mathbf{U}_{n,u}\mathbf{U}_{n,u}^H \mathbf{A}\right)},
    \label{eq:music_spec}
\end{align}
where $\mathrm{diag}(\cdot)$ extracts the main diagonal of a matrix as a column vector, and the reciprocal is applied element-wise. In practice, only the diagonal entries are evaluated via the column-wise squared norms of $\mathbf{U}_{n,u}^H \mathbf{A}$, without explicitly forming the $Q \times Q$ matrix.

\textit{2) Minimum Norm:} Instead of utilizing the entire noise subspace, the Minimum Norm algorithm constructs a single minimum-norm vector $\mathbf{w}_u \in \mathcal{N}$ whose first entry is constrained to unity~\cite{jiangAlternativeChannelCharting2024}:
\begin{align}
    \mathbf{w}_u = \frac{\mathbf{U}_{n,u}\mathbf{U}_{n,u}^H \mathbf{e}_1}{\mathbf{e}_1^H \mathbf{U}_{n,u}\mathbf{U}_{n,u}^H \mathbf{e}_1},
\end{align}
where $\mathbf{e}_1 = [1, 0, \ldots, 0]^T \in \mathbb{R}^B$. The corresponding near-field spatial spectrum vector $\mathbf{p}_{\mathrm{MinNorm},u} \in \mathbb{R}^{Q}$ is expressed in the same matrix form as
\begin{align}
    \mathbf{p}_{\mathrm{MinNorm},u} = \frac{1}{\mathrm{diag}\!\left(\mathbf{A}^H \mathbf{w}_u \mathbf{w}_u^H \mathbf{A}\right)},
    \label{eq:minnorm_spec}
\end{align}
which in implementation reduces to taking the element-wise squared magnitude of the single matrix--vector product $\mathbf{A}^H \mathbf{w}_u$.

\subsection{Beamforming-Based Algorithms}
Unlike subspace-based methods, beamforming-based algorithms operate directly on the covariance matrix $\hat{\mathbf{R}}_u$ without requiring EVD.

\textit{1) Bartlett Beamforming:} The conventional Bartlett beamformer is a low-complexity non-adaptive method that measures the received signal power along each candidate steering vector. Over the precomputed codebook $\mathbf{A}$, the near-field Bartlett spatial spectrum vector $\mathbf{p}_{\mathrm{Bartlett},u} \in \mathbb{R}^{Q}$ is given by
\begin{align}
    \mathbf{p}_{\mathrm{Bartlett},u} = \mathrm{diag}\!\left(\mathbf{A}^H \hat{\mathbf{R}}_u \mathbf{A}\right).
    \label{eq:bartlett_spec}
\end{align}

\textit{2) MVDR (Capon) Algorithm:} The minimum variance distortionless response (MVDR) beamformer, also known as Capon's method, achieves higher spatial resolution by minimizing the total output power (noise and interference) subject to a distortionless unit-gain constraint at each candidate location. The near-field MVDR spatial spectrum vector $\mathbf{p}_{\mathrm{MVDR},u} \in \mathbb{R}^{Q}$ is computed as
\begin{align}
    \mathbf{p}_{\mathrm{MVDR},u} = \frac{1}{\mathrm{diag}\!\left(\mathbf{A}^H \tilde{\mathbf{R}}_u^{-1} \mathbf{A}\right)},
    \label{eq:mvdr_spec}
\end{align}
where $\tilde{\mathbf{R}}_u = \hat{\mathbf{R}}_u + \delta \mathbf{I}_B$ denotes the diagonally loaded covariance matrix with a small diagonal loading factor $\delta > 0$ to ensure invertibility and numerical stability, and $\mathbf{I}_B$ is the $B \times B$ identity matrix. Similar to~\eqref{eq:music_spec}, only the diagonal entries in~\eqref{eq:bartlett_spec} and~\eqref{eq:mvdr_spec} are computed in practice without explicitly forming the $Q \times Q$ matrix.

\subsection{Near-Field Channel Chart Construction}
Once the spatial spectrum vector $\mathbf{p}_u \in \mathbb{R}^{Q}$ is obtained using any of the codebook-based estimators in~\eqref{eq:music_spec}, \eqref{eq:minnorm_spec}, \eqref{eq:bartlett_spec}, or~\eqref{eq:mvdr_spec}, the estimated candidate index for the $u$-th UE is identified via peak search as
\begin{align}
    \hat{q}_u = \arg\max_{q \in \{1,\ldots,Q\}} [\mathbf{p}_u]_q.
    \label{eq:peak_search}
\end{align}
Unlike conventional dimensionality reduction-based channel charting approaches~\cite{studerChannelChartingLocating2018}, the proposed model-based framework directly retrieves the angle--range estimate $(\hat{\theta}_u, \hat{\rho}_{u,0}) \in \mathcal{G}$ corresponding to $\hat{q}_u$ (where $\mathcal{G} \in \{\mathcal{G}_{\mathrm{U}}, \mathcal{G}_{\mathrm{NU}}\}$) and projects it onto the 2D horizontal plane to form the channel chart coordinate:
\begin{align}
    \hat{\mathbf{z}}_u = \left[\sqrt{\hat{\rho}_{u,0}^2 - h^2}\cos\hat{\theta}_u,\; \sqrt{\hat{\rho}_{u,0}^2 - h^2}\sin\hat{\theta}_u\right]^T.
    \label{eq:chart_coord}
\end{align}
Repeating this procedure across all $U$ UEs yields the complete near-field channel chart $\{\hat{\mathbf{z}}_u\}_{u=1}^{U}$. The overall two-phase framework is summarized in Algorithm~\ref{alg:nf_cc}. We have used a uniform azimuth grid in Algorithm~\ref{alg:nf_cc}. The grid we used was from $\pi/2$ to $\pi/2$ with 0.5-degree increments.

% algorithm
\begin{algorithm}[!t]
\caption{Proposed 3D Geometry-Aware Near-Field Channel Charting}
\label{alg:nf_cc}
\begin{algorithmic}[1]
\renewcommand{\algorithmicrequire}{\textbf{Input:}}
\renewcommand{\algorithmicensure}{\textbf{Output:}}
\REQUIRE Array parameters $(B, d, \lambda_c, h)$, azimuth grid $\{\theta_i\}_{i=1}^{M_\theta}$, range interval $[\rho_{\min}, \rho_{\max}]$, design parameter $\beta_\Delta$, and noisy multi-subcarrier CSI $\{\mathbf{H}_u\}_{u=1}^{U}$.
\ENSURE Near-field channel chart $\{\hat{\mathbf{z}}_u\}_{u=1}^{U}$.

\vspace{0.3em}
\STATE \textbf{Phase I: Offline Nonuniform Codebook Construction}
\STATE Compute $Z_{\Delta} = \frac{B^2 d^2}{2\beta_{\Delta}^2 \lambda_c}$ and initialize $\mathcal{G}_{\mathrm{NU}} = \emptyset$.
\FOR{$i = 1, \ldots, M_\theta$}
    \STATE Determine integer indices $s \in \mathbb{Z}^+$ satisfying $g(\theta_i, \rho_{\max}) \le \frac{s}{Z_{\Delta}} \le g(\theta_i, \rho_{\min})$ (retaining at least one candidate).
    \FOR{each retained index $s$}
        \STATE Solve~\eqref{eq:nonuniform_rule} via the bisection method to obtain $\rho_{i,0}^{(s)}$.
        \STATE Update $\mathcal{G}_{\mathrm{NU}} \leftarrow \mathcal{G}_{\mathrm{NU}} \cup \{(\theta_i, \rho_{i,0}^{(s)})\}$.
    \ENDFOR
\ENDFOR
\STATE Assemble $\mathbf{A}_{\mathrm{NU}} \in \mathbb{C}^{B \times Q_{\mathrm{NU}}}$ via~\eqref{eq:codebook_nu} using exact spherical-wave steering vectors in~\eqref{eq:steeringvector}.

\vspace{0.3em}
\STATE \textbf{Phase II: Online Near-Field Channel Charting}
\FOR{$u = 1, \ldots, U$}
    \STATE Compute sample covariance $\hat{\mathbf{R}}_u = \frac{1}{N_{\mathrm{sc}}}\mathbf{H}_u \mathbf{H}_u^H$.
    \IF{subspace-based method (MUSIC / MinNorm)}
        \STATE Perform EVD on $\hat{\mathbf{R}}_u$ to extract noise subspace $\mathbf{U}_{n,u}$.
        \STATE Evaluate spectrum $\mathbf{p}_u$ over $\mathbf{A}_{\mathrm{NU}}$ via~\eqref{eq:music_spec} or~\eqref{eq:minnorm_spec}.
    \ELSE[beamforming-based method (Bartlett / MVDR)]
        \STATE Evaluate spectrum $\mathbf{p}_u$ over $\mathbf{A}_{\mathrm{NU}}$ via~\eqref{eq:bartlett_spec} or~\eqref{eq:mvdr_spec}.
    \ENDIF
    \STATE Identify peak index $\hat{q}_u = \arg\max_{q} [\mathbf{p}_u]_q$ and retrieve $(\hat{\theta}_u, \hat{\rho}_{u,0}) \in \mathcal{G}_{\mathrm{NU}}$.
    \STATE Map to 2D chart coordinate: $\hat{\mathbf{z}}_u = \bigl[\sqrt{\hat{\rho}_{u,0}^2 - h^2}\cos\hat{\theta}_u,\; \sqrt{\hat{\rho}_{u,0}^2 - h^2}\sin\hat{\theta}_u\bigr]^T$.
\ENDFOR
\RETURN $\{\hat{\mathbf{z}}_u\}_{u=1}^{U}$.
\end{algorithmic}
\end{algorithm}

\section{Performance Evaluation and Computational Complexity Analysis}
In this section, we first introduce the simulation environment and present the quantitative evaluation metrics. Next, we evaluate the channel charting performance under the uniform and proposed nonuniform codebooks, and further compare the considered algorithms across different factors $\kappa$. Finally, we analyze the computational complexity of each algorithm.

\begin{figure}[!t]
    \centering
    \includegraphics[width=0.95\columnwidth]{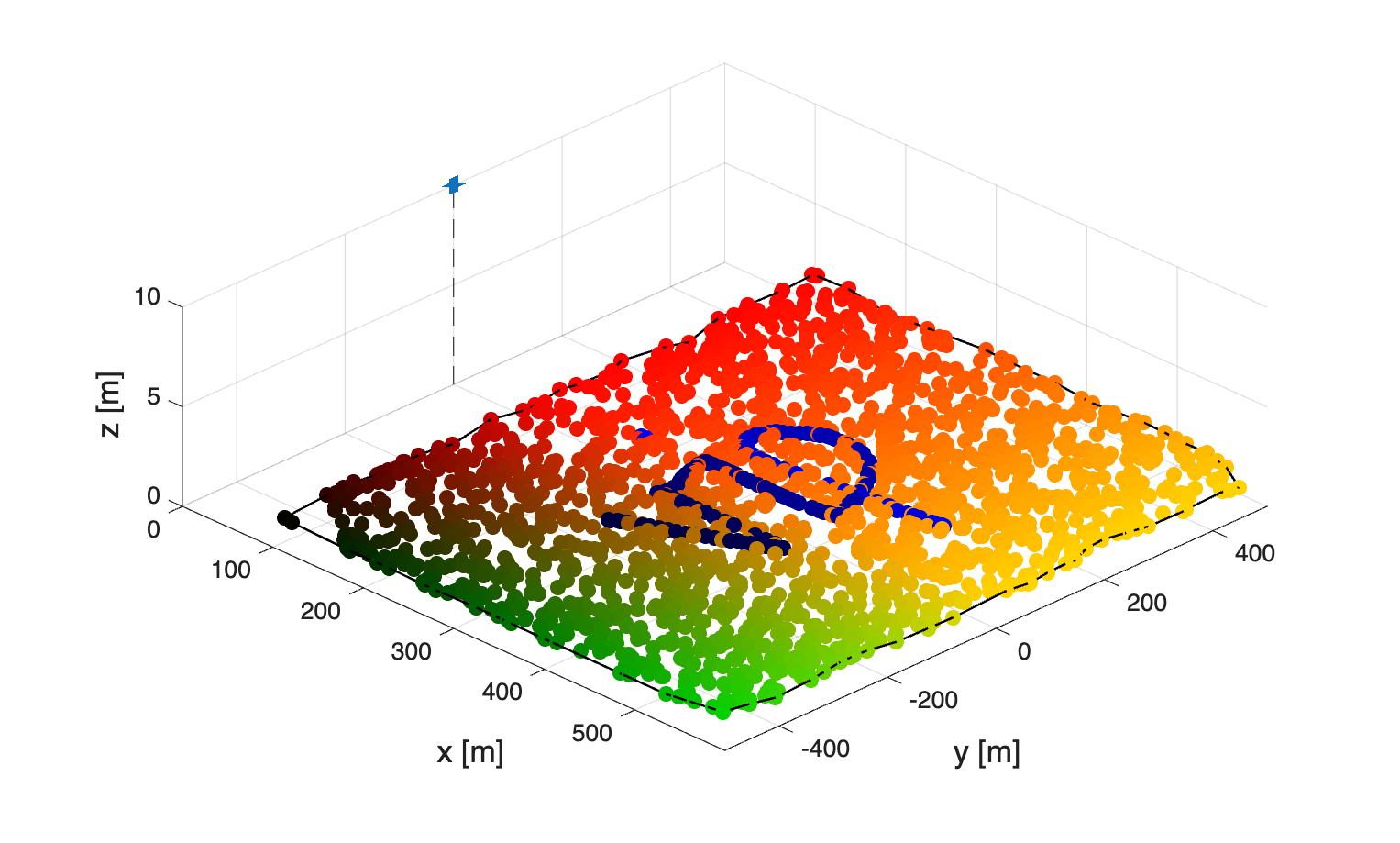}
    \caption{3D channel environment with a ``VIP'' shape.}
    \label{fig:3D-channel_environment}
\end{figure}

\subsection{Simulation Environment}
We adopt the same ground-truth UE distribution as in~\cite{studerChannelChartingLocating2018}, as illustrated in Fig.~\ref{fig:3D-channel_environment}, where the color-coded ``VIP'' pattern facilitates visual assessment of charting quality. Specifically, the UEs are located at a fixed height of $z_{\mathrm{UE}} = 1.5~\text{m}$, while the BS ULA is deployed at $z_{\mathrm{BS}} = 10~\text{m}$, yielding a constant vertical offset of $h = 8.5~\text{m}$. We assume that the multi-subcarrier CSI matrices $\{\mathbf{H}_u\}_{u=1}^{U}$ modeled in~\eqref{eq:CSI} are collected at the BS. The key system, channel, and codebook parameters are summarized in Table~\ref{tb:parameter_setting}. The UE locations are generated following the procedure described in \cite{studerChannelChartingLocating2018}. The scatterer locations are generated using a uniform random number generator with $x$, $y$, and $z$ independently sampled from $[2,20]$, $[-10,10]$, and $[1.5,11.5]$ m, respectively. The RCSs $\sigma_q$ of the scatterers are independently generated via inverse transform sampling of uniformly distributed random numbers, yielding an exponential distribution with mean $\bar{\sigma}$, which is set to 1 $\text{m}^2$ in our simulations. With the given parameters, UEs are in the near field, as their distances to the BS fall well within the Rayleigh distance $2D^2/\lambda_c$.

All simulations are implemented in MATLAB. Building upon the open-source channel charting framework provided by~\cite{studerChannelChartingLocating2018}, we implement the 3D near-field channel model and integrate it with the proposed codebook-based Bartlett, MVDR, MUSIC, and Minimum Norm algorithms. For performance comparison, we also evaluate two representative data-driven baseline methods from~\cite{studerChannelChartingLocating2018}, PCA and SM.

\subsection{Evaluation Metrics: Continuity and Trustworthiness}
Following~\cite{studerChannelChartingLocating2018}, we evaluate the channel charting quality using continuity (CT) and trustworthiness (TW), which quantify how faithfully the local neighborhood structure is preserved. Let $\mathbf{u}_i$ denote the true 3D spatial location of the $i$-th UE in the original space, and let $\mathbf{v}_i$ denote its corresponding point in the learned 2D channel chart.

Specifically, CT measures whether nearby UEs in the original space remain close in the channel chart. Let $\mathcal{V}_K(\mathbf{u}_i)$ denote the set of missing neighbors that belong to the $K$-neighborhood of $\mathbf{u}_i$ in the original space, but not to the $K$-neighborhood of $\mathbf{v}_i$ in the channel chart. Let $\hat{r}(i,j)$ denote the rank of $\mathbf{v}_j$ among the neighbors of $\mathbf{v}_i$ in the channel chart, ordered by their Euclidean distance to $\mathbf{v}_i$. The pointwise CT for UE~$i$ is then defined as
\begin{equation}
\mathrm{CT}_i(K) = 1 - \frac{2}{K(2U-3K-1)} \sum_{j \in \mathcal{V}_K(\mathbf{u}_i)} \left(\hat{r}(i,j) - K\right),
\label{eq:ct_i}
\end{equation}
and the global CT is obtained by averaging over all $U$ UEs:
\begin{equation}
\mathrm{CT}(K) = \frac{1}{U} \sum_{i=1}^{U} \mathrm{CT}_i(K).
\label{eq:ct}
\end{equation}

Conversely, TW measures how well the charting mapping avoids introducing false neighborhood relationships that do not exist in the original space. Let $\mathcal{U}_K(\mathbf{v}_i)$ denote the set of false neighbors that lie within the $K$-neighborhood of $\mathbf{v}_i$ in the channel chart, but not within the $K$-neighborhood of $\mathbf{u}_i$ in the original space. Let $r(i,j)$ denote the rank of $\mathbf{u}_j$ among the neighbors of $\mathbf{u}_i$ in the original space, ordered by their Euclidean distance to $\mathbf{u}_i$. The pointwise TW is defined as
\begin{equation}
\mathrm{TW}_i(K) = 1 - \frac{2}{K(2U-3K-1)} \sum_{j \in \mathcal{U}_K(\mathbf{v}_i)} \left(r(i,j) - K\right),
\label{eq:tw_i}
\end{equation}
and the global TW is given by
\begin{equation}
\mathrm{TW}(K) = \frac{1}{U} \sum_{i=1}^{U} \mathrm{TW}_i(K).
\label{eq:tw}
\end{equation}
Both $\mathrm{CT}(K)$ and $\mathrm{TW}(K)$ take values in $[0, 1]$, where values closer to $1$ indicate superior preservation of the local spatial geometry.

\subsection{Channel Charting Under Uniform and Nonuniform Codebooks}
\begin{figure*}[!t]
\centering
\includegraphics[width=0.245\textwidth, trim=30 3 30 3, clip]{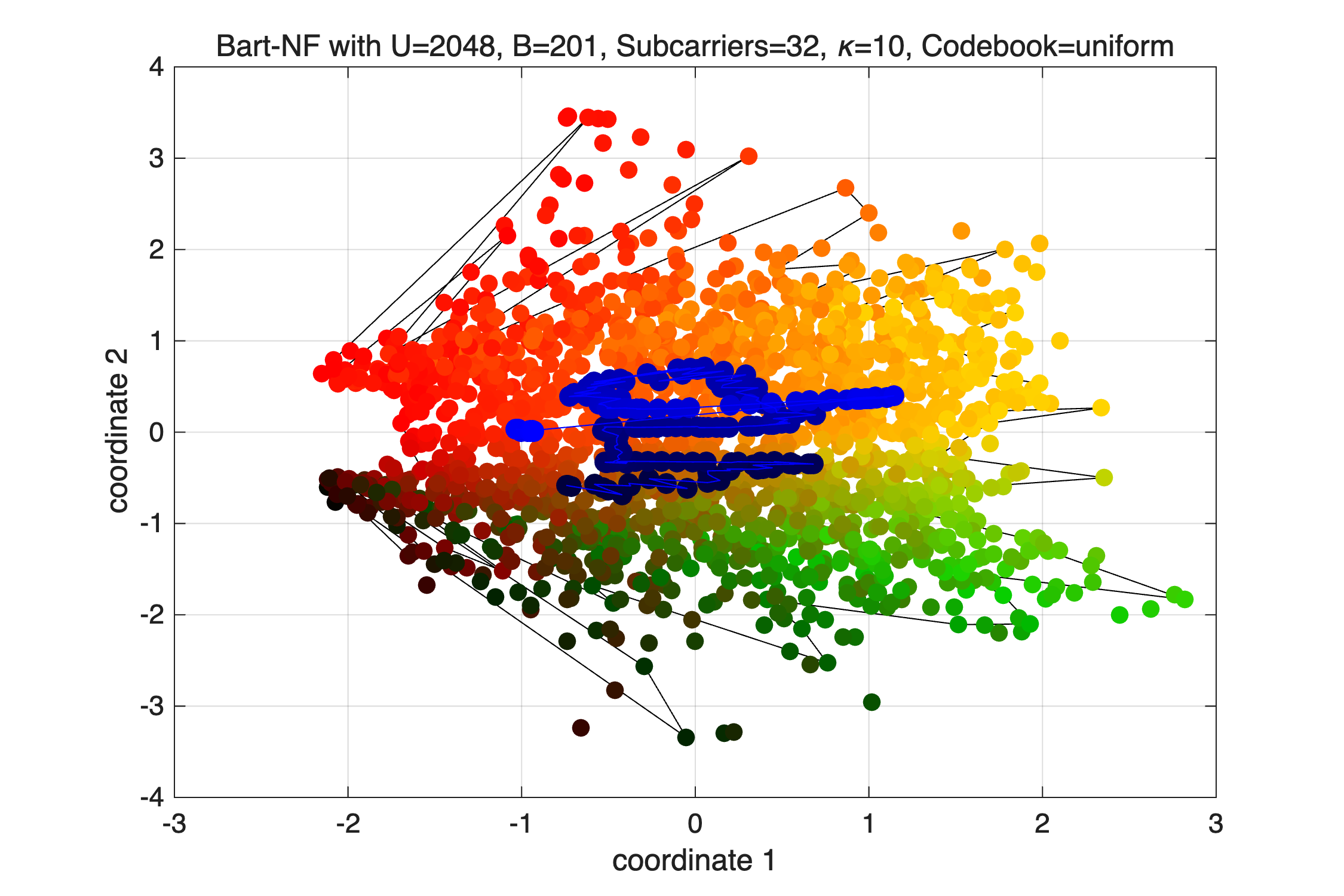}%
\hfill
\includegraphics[width=0.245\textwidth, trim=30 3 30 3, clip]{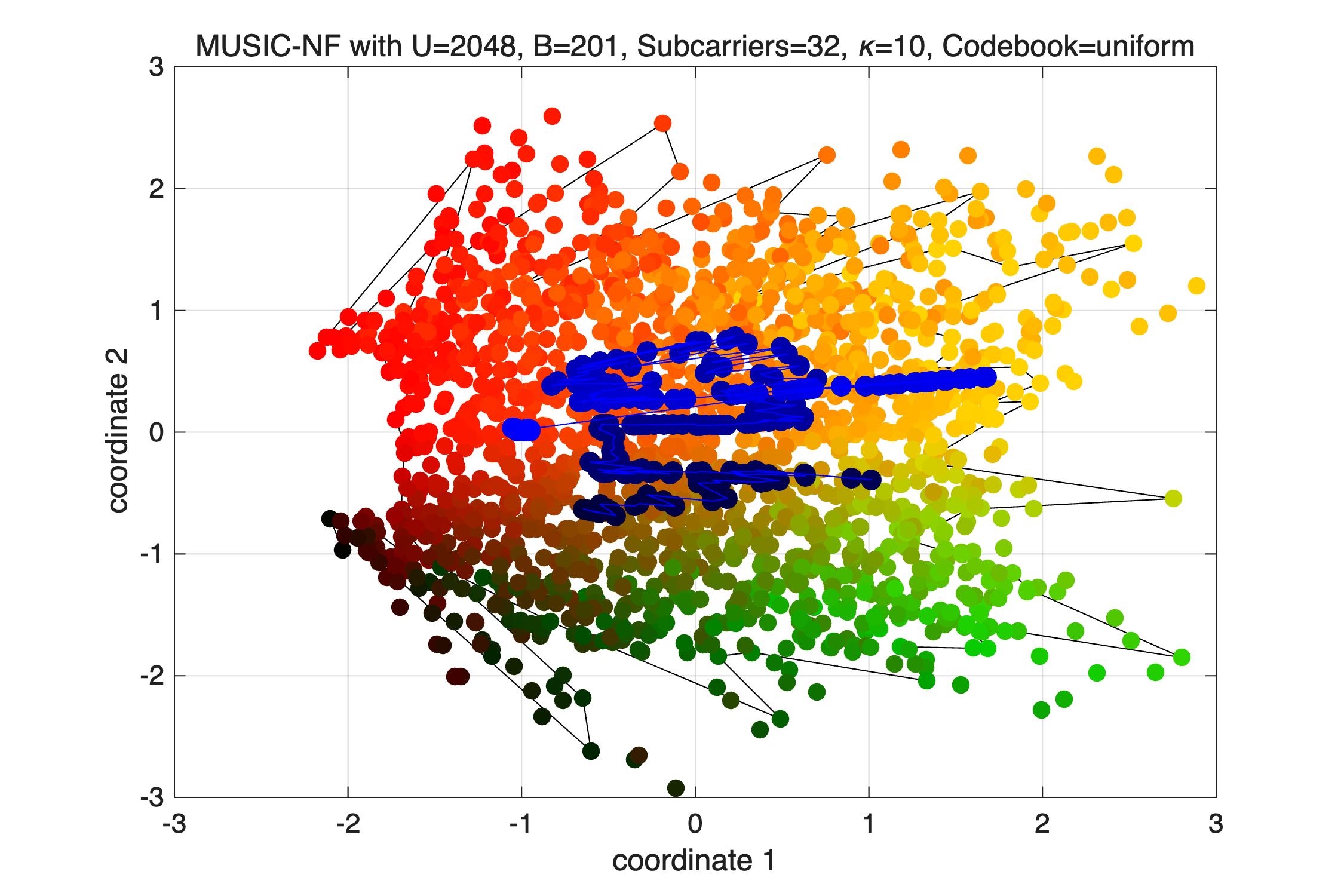}%
\hfill
\includegraphics[width=0.245\textwidth, trim=30 3 30 3, clip]{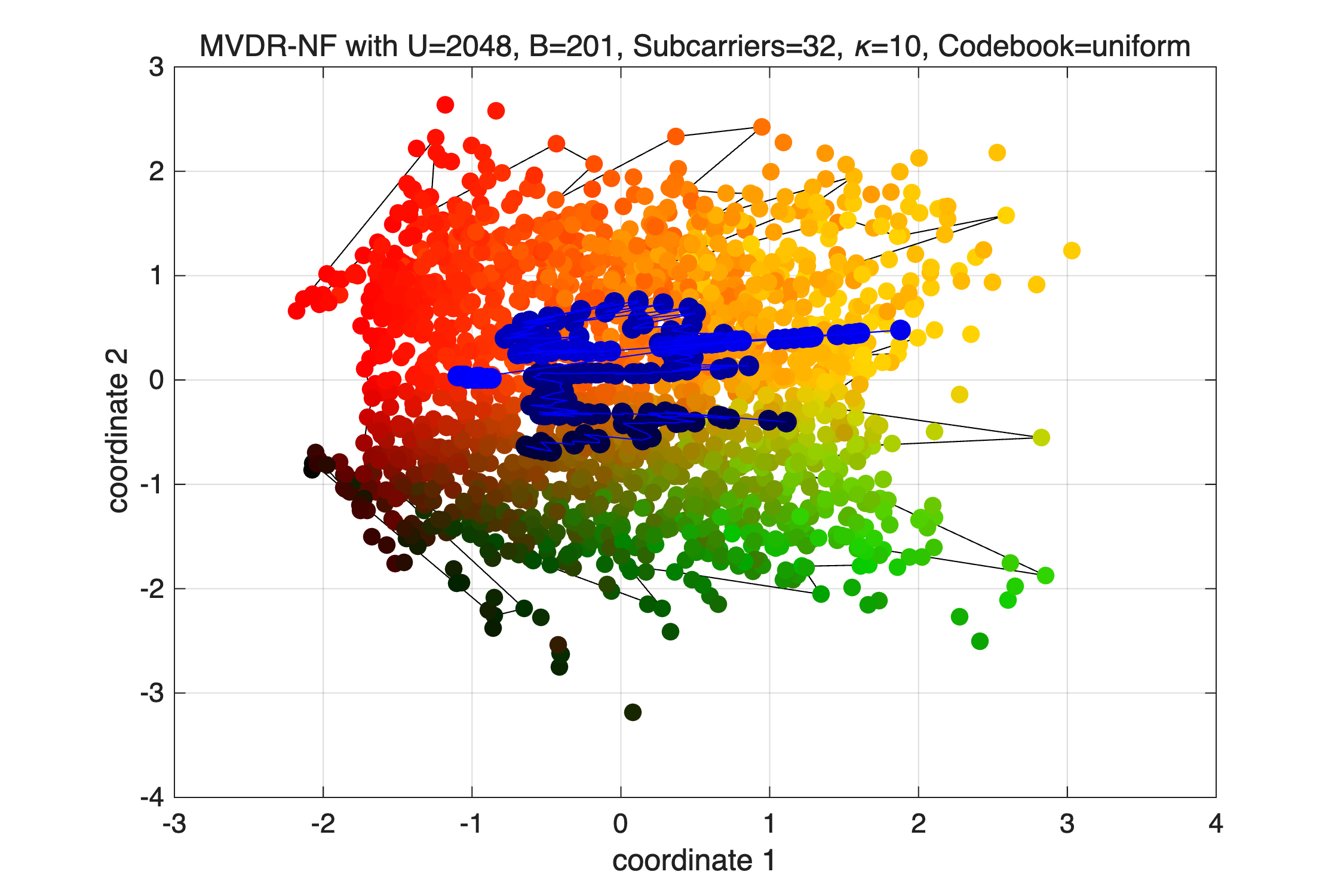}%
\hfill
\includegraphics[width=0.245\textwidth, trim=30 3 30 3, clip]{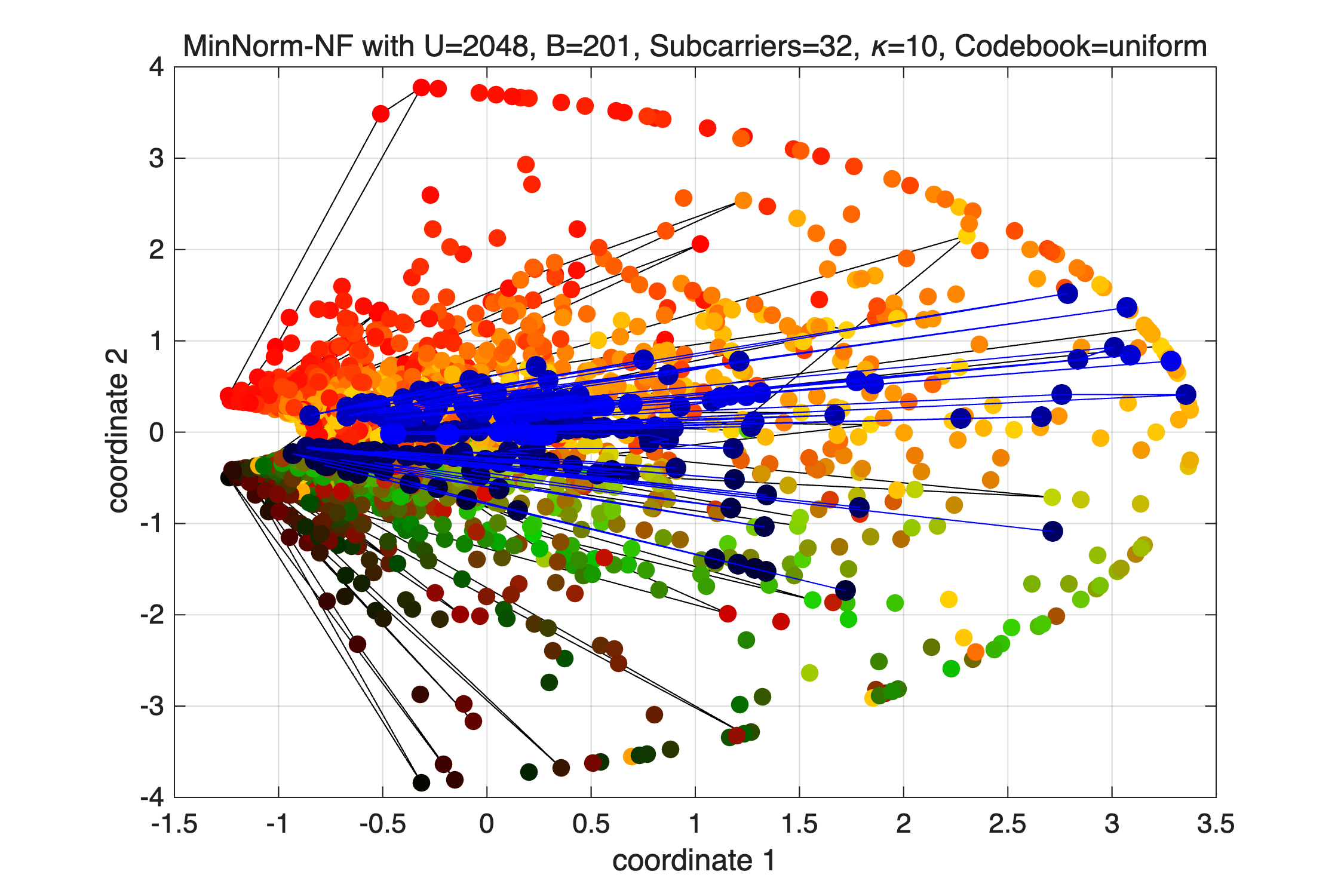}\\[-1mm]
\includegraphics[width=0.245\textwidth, trim=30 3 30 3, clip]{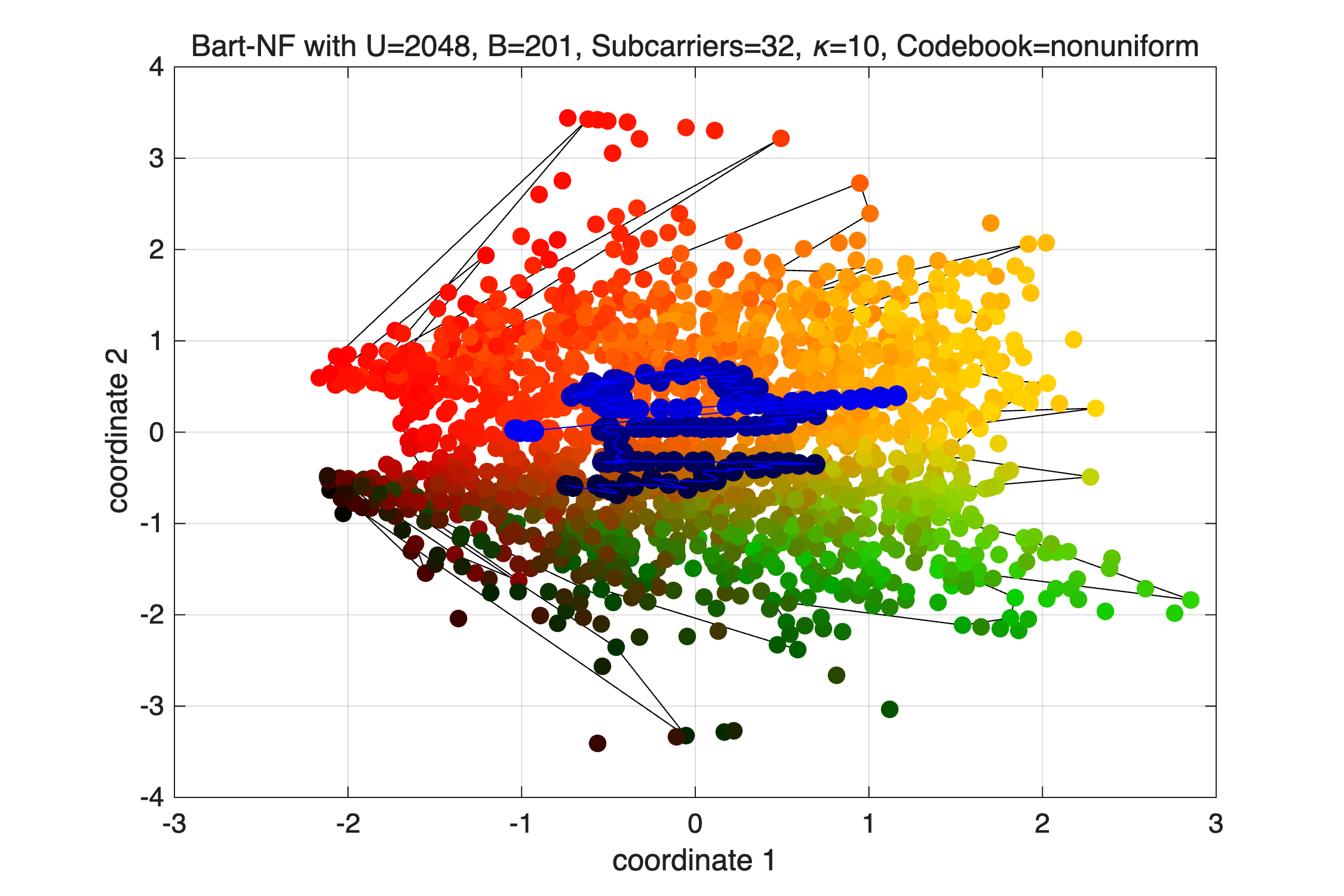}%
\hfill
\includegraphics[width=0.245\textwidth, trim=30 3 30 3, clip]{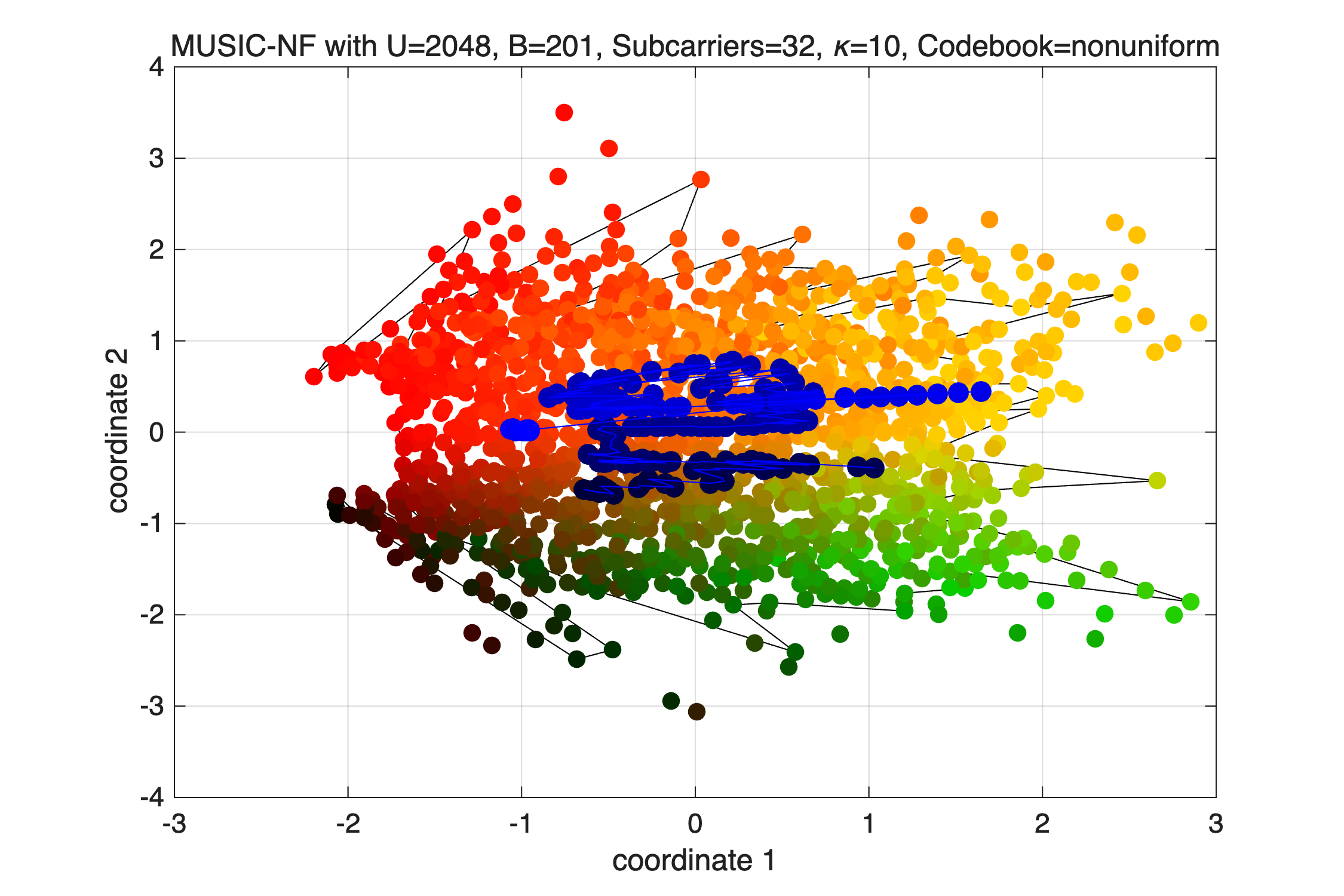}%
\hfill
\includegraphics[width=0.245\textwidth, trim=30 3 30 3, clip]{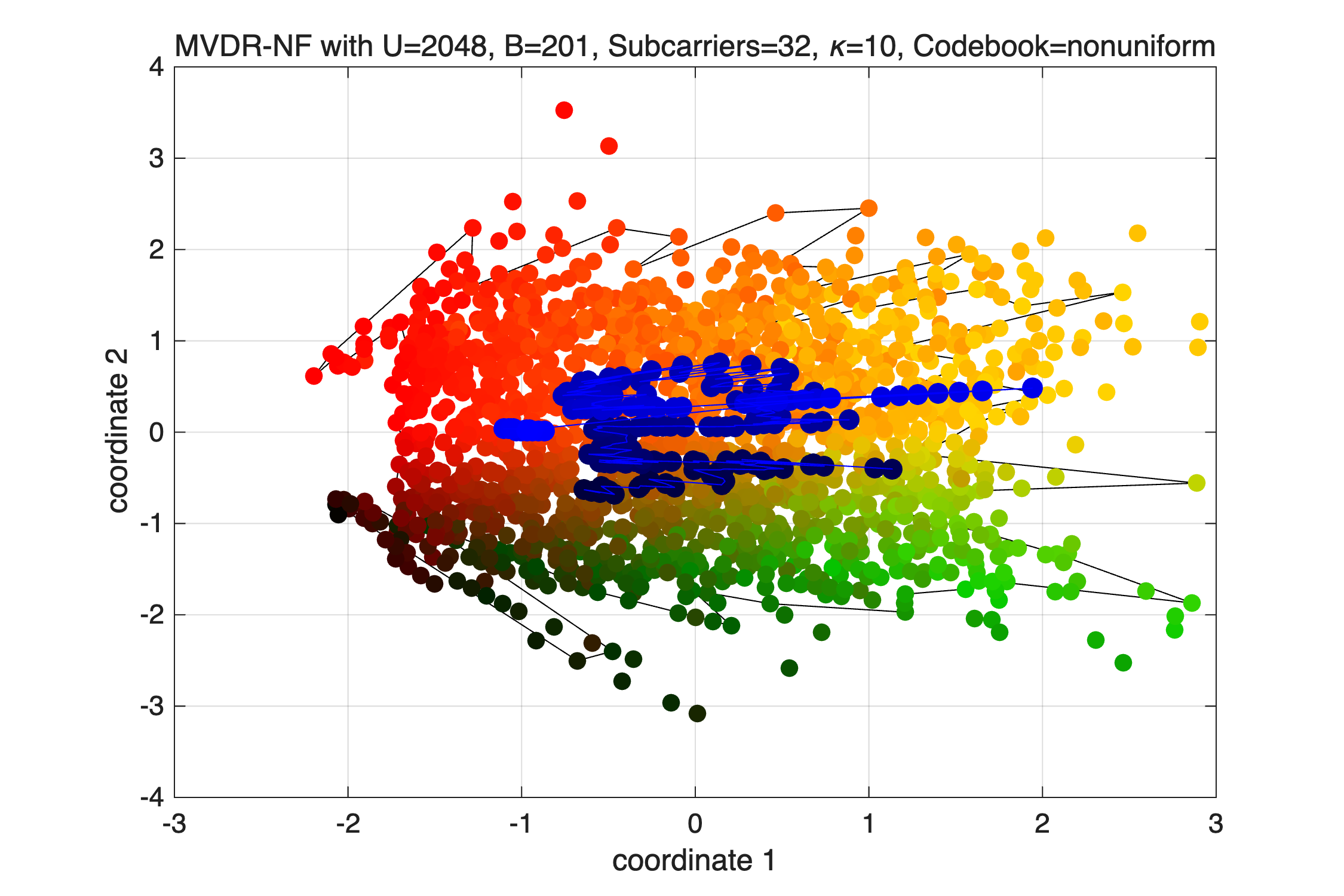}%
\hfill
\includegraphics[width=0.245\textwidth, trim=30 3 30 3, clip]{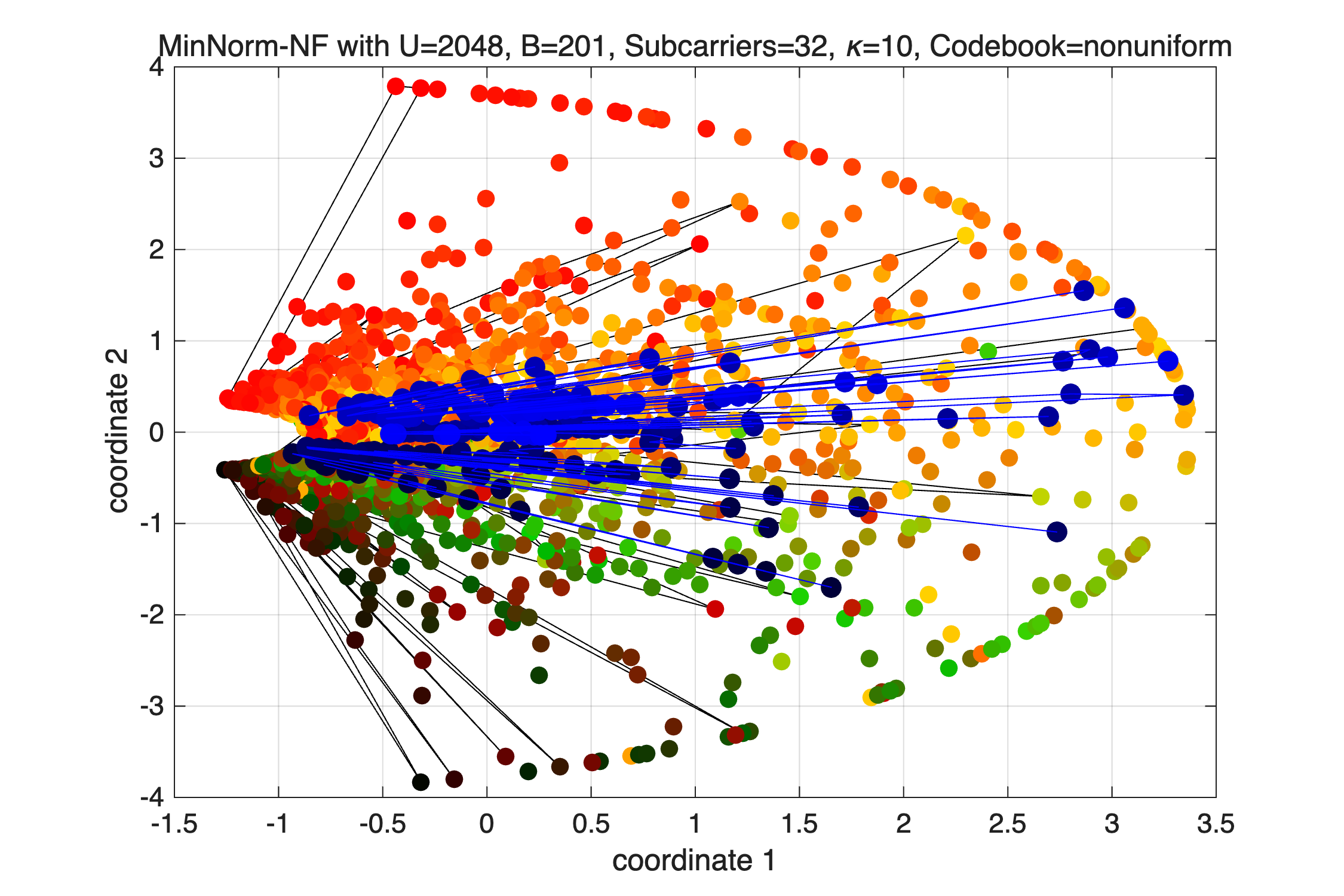}
\caption{Channel charts for different algorithms using a uniform codebook (top row) and a nonuniform codebook (bottom row).}
\label{fig:uniform_vs_nonuniform}
\end{figure*}

We first compare the charting performance of the four model-based estimators using the uniform baseline codebook and the proposed nonuniform codebook under $\kappa = 10$ and $\mathrm{SNR} = 0$ dB. As shown in Fig.~\ref{fig:uniform_vs_nonuniform}, the top row (uniform codebook) and the bottom row (nonuniform codebook) produce visually indistinguishable channel charts across all four methods.

\begin{figure*}[!t]
\centering
\includegraphics[width=0.49\textwidth]{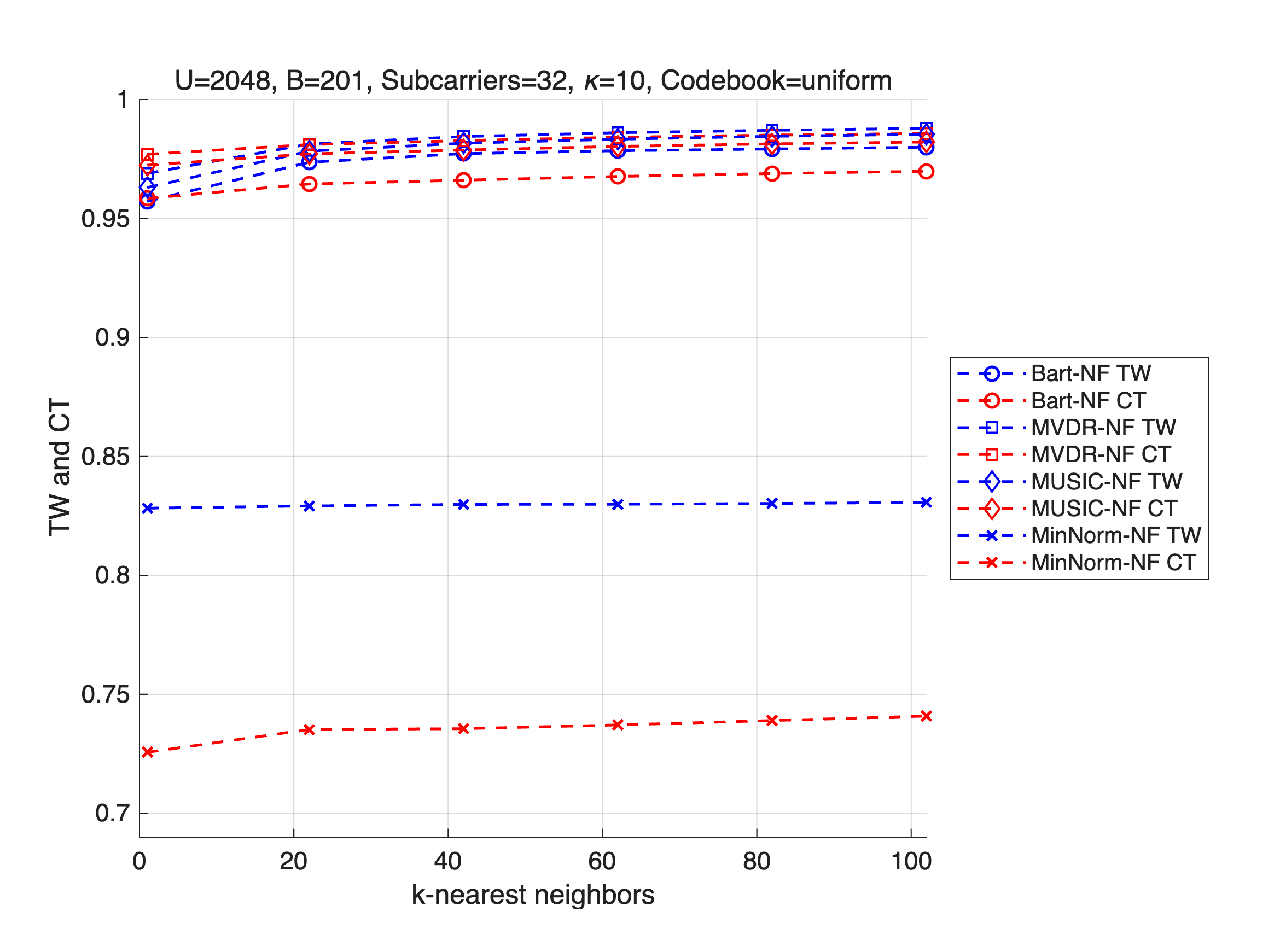}%
\includegraphics[width=0.49\textwidth]{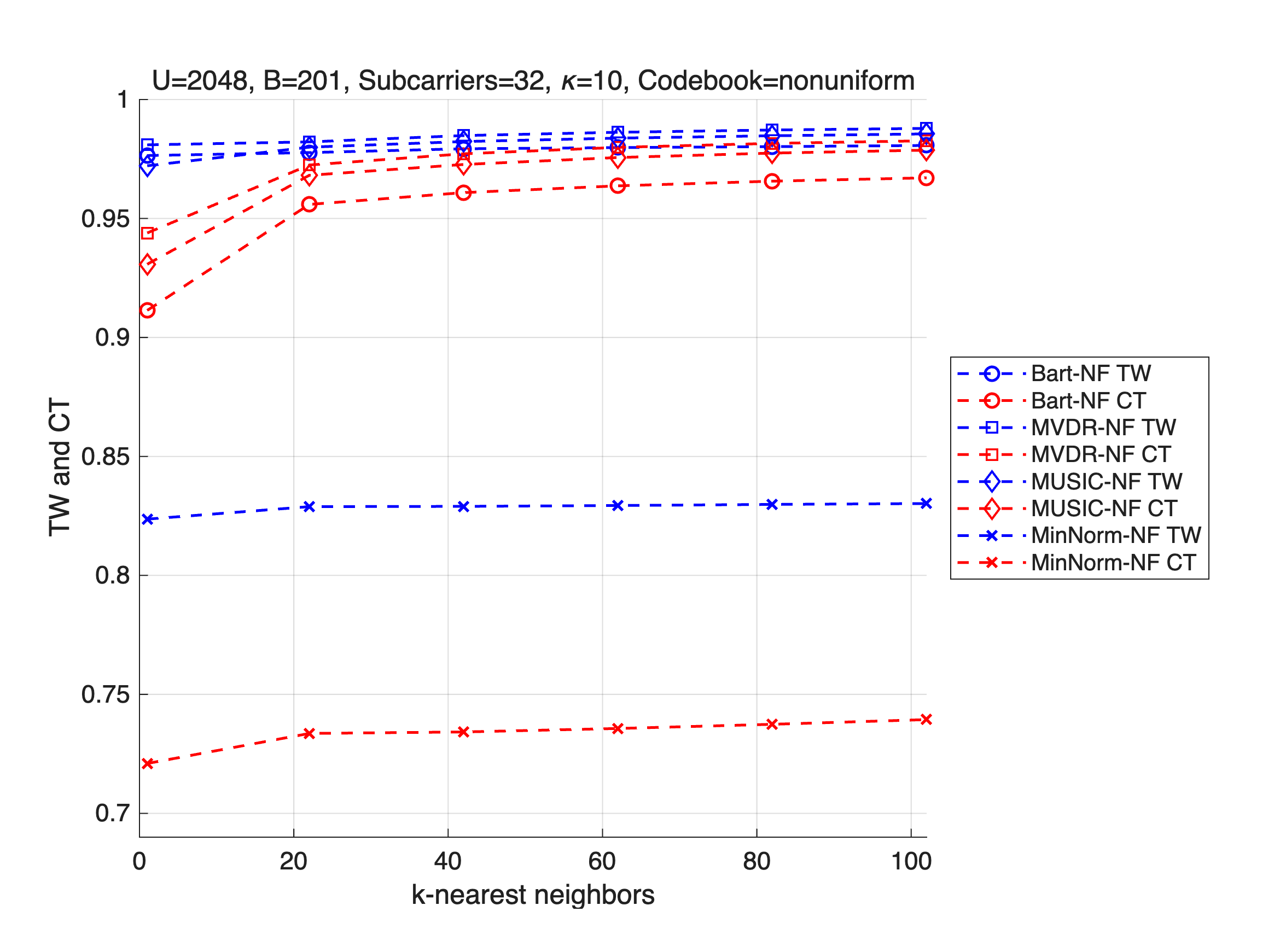}
\caption{TW and CT performance under the uniform codebook (left) and the proposed nonuniform codebook (right).}

\label{fig:twct_two_codebooks}
\end{figure*}

Table~\ref{tab:tw_ct} quantifies this comparison in terms of TW and CT at $K = 102$ nearest neighbors (corresponding to $5\%$ of the $U = 2048$ UEs, following~\cite{studerChannelChartingLocating2018}). Across all four estimators, the proposed nonuniform codebook achieves virtually identical charting accuracy to its uniform counterpart. Specifically, MVDR-NF yields the exact same TW ($0.9879$), Bartlett-NF and MUSIC-NF exhibit marginal TW gains of $0.0007$ and $0.0002$, respectively, and MinNorm-NF experiences a negligible TW drop of $0.0005$. For CT, the nonuniform codebook incurs only a minor reduction ranging from $0.0015$ to $0.0034$ across all methods. This near-lossless accuracy stems from the coherence-guided sampling rule in~\eqref{eq:nonuniform_rule}, which removes redundant range atoms in the far region while preserving fine radial resolution where wavefront curvature is pronounced. Fig.~\ref{fig:twct_two_codebooks} plots the TW and CT curves as a function of the neighborhood size $K \in \{1, 2, \dots, 102\}$ under both codebooks. Overall, the proposed nonuniform codebook closely tracks the uniform baseline across the entire tested range. For Bartlett-NF, MVDR-NF, and MUSIC-NF, both metrics remain above $0.95$ for $K \ge 20$ and gradually converge to $0.97\text{--}0.99$ as $K$ increases, with MVDR-NF and MUSIC-NF slightly outperforming Bartlett-NF in CT. 
A minor difference appears only at very small neighborhood sizes ($K = 1$), where the CT of the nonuniform codebook exhibits a slight dip (to approximately $0.91\text{--}0.95$) while its TW remains high ($0.97\text{--}0.98$). This is expected because coarser radial quantization in the far-range region makes the strict single-nearest-neighbor ordering more sensitive to grid discretization; however, this local quantization effect quickly diminishes for $K \ge 20$, confirming that the global spatial geometry is faithfully preserved. In contrast, MinNorm-NF consistently yields lower scores (TW around $0.83$ and CT around $0.73\text{--}0.74$) under both codebooks, as relying on a single minimum-norm noise-subspace vector makes it more susceptible to noise and multipath perturbations, resulting in occasional spectral outliers.

Table~\ref{tab:running_time} compares the total online running time over all $U = 2048$ UEs under the uniform and proposed nonuniform codebooks. Across all four estimators, the proposed nonuniform codebook achieves substantial speedups ranging from $6.2\times$ to $12.5\times$ while preserving virtually identical charting accuracy. Specifically, MVDR-NF and MUSIC-NF experience the largest reductions, accelerating by $12.5\times$ (from $1242.88~\text{s}$ to $99.81~\text{s}$) and $10.1\times$ (from $1404.70~\text{s}$ to $138.40~\text{s}$), respectively, whereas Bartlett-NF and MinNorm-NF achieve speedups of $7.7\times$ and $6.2\times$. The theoretical computational complexity underlying these speedup differences is analyzed in Section~\ref{sec:complexity}.

% fig. nonuniform vs. uniform

% fig.TWCT dif codebook

% table. nonuniform vs. uniform
\begin{table}[!t]
\renewcommand{\arraystretch}{1.15}
\caption{TW and CT at $K = 102$ Nearest Neighbors Under Uniform and Nonuniform Codebooks}
\label{tab:tw_ct}
\centering
\begin{tabular}{lcccc}
\hline\hline
\multirow{2}{*}{Method} & \multicolumn{2}{c}{Uniform} & \multicolumn{2}{c}{Nonuniform} \\
\cline{2-5}
 & TW & CT & TW & CT \\
\hline
Bartlett-NF & 0.9800 & 0.9699 & 0.9807 & 0.9671 \\
MVDR-NF     & 0.9879 & 0.9857 & 0.9879 & 0.9827 \\
MUSIC-NF    & 0.9854 & 0.9821 & 0.9856 & 0.9787 \\
MinNorm-NF  & 0.8307 & 0.7409 & 0.8302 & 0.7394 \\
\hline\hline
\end{tabular}
\end{table}

%table: running time with respect to the two codebooks
\begin{table}[!t]
\renewcommand{\arraystretch}{1.1}
\caption{Running Time (s) under Uniform and Nonuniform Codebooks}
\label{tab:running_time}
\centering
\begin{tabular}{lccc}
\hline\hline
Method & Uniform & Nonuniform & Speedup \\
\hline
Bart-NF    & 257.3041 & 33.5631  & $7.7\times$ \\
MVDR-NF    & 1242.8796 & 99.8096 & $12.5\times$ \\
MUSIC-NF   & 1404.7024 & 138.3959 & $10.1\times$ \\
MinNorm-NF & 375.3781  & 60.6573 & $6.2\times$ \\
\hline\hline
\end{tabular}
\end{table}

\subsection{Channel Charting Comparison Under Different Factors $\kappa$}
\begin{figure*}[p]
\centering
\includegraphics[width=0.33\textwidth]{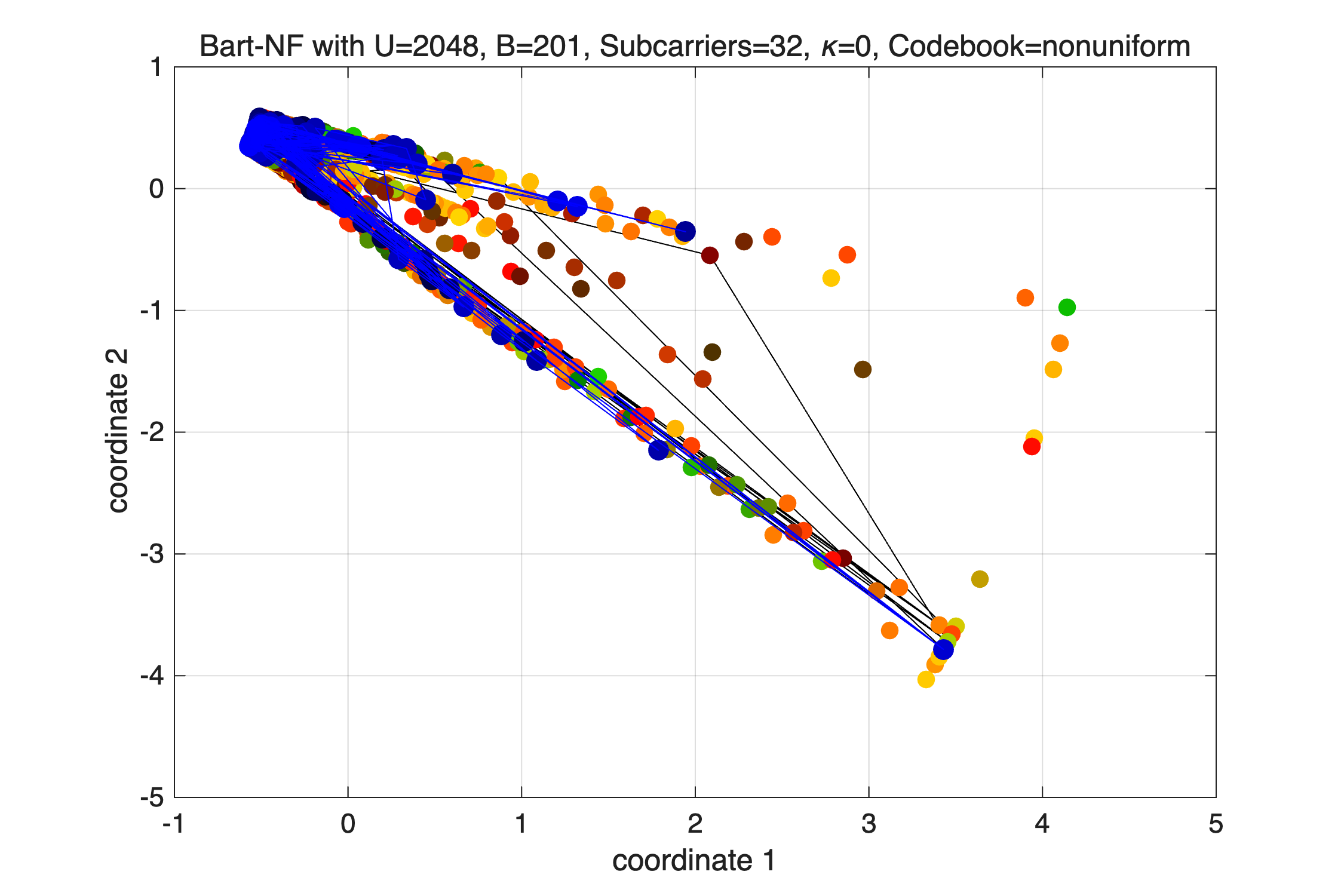}%
\includegraphics[width=0.33\textwidth]{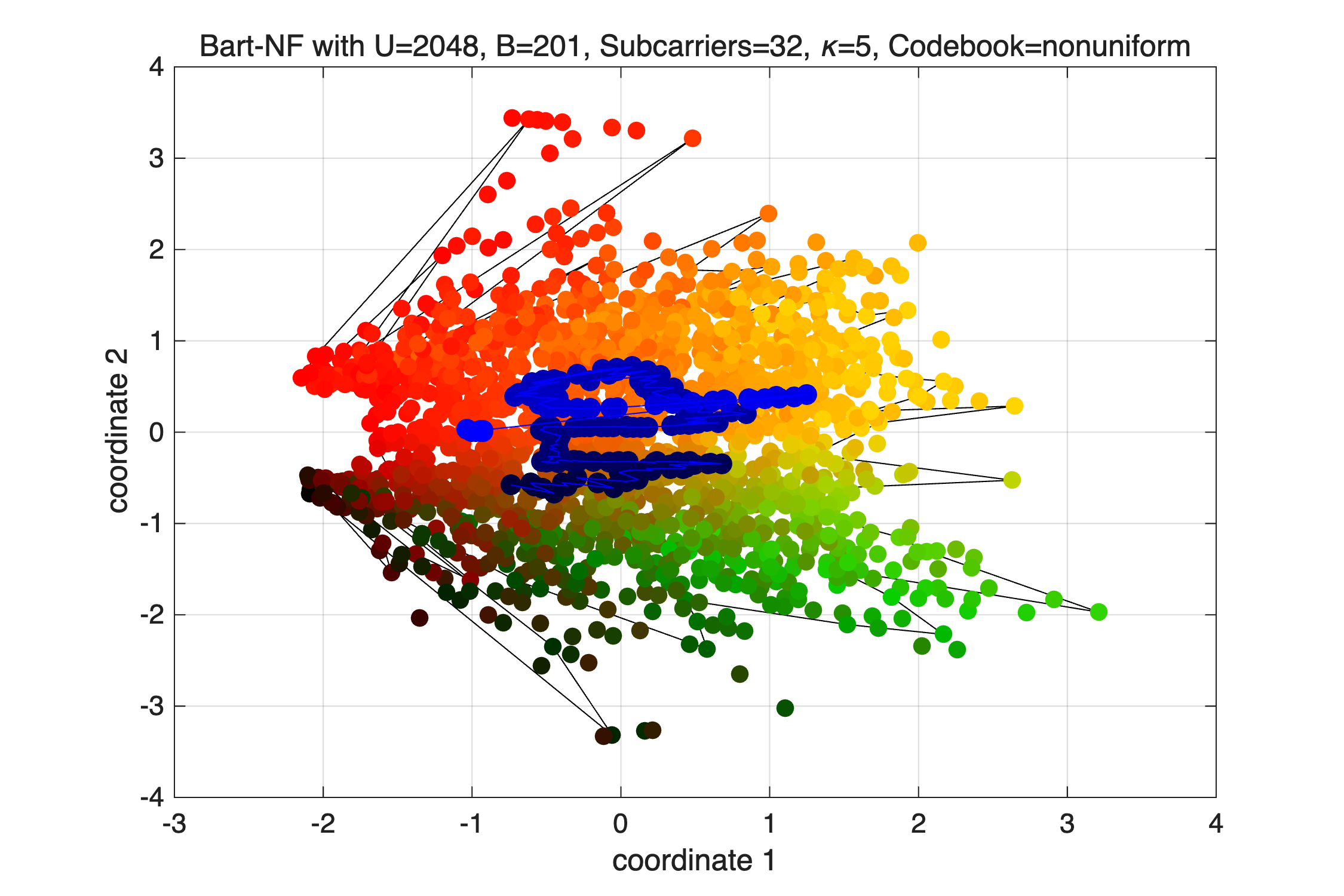}%
\includegraphics[width=0.33\textwidth]{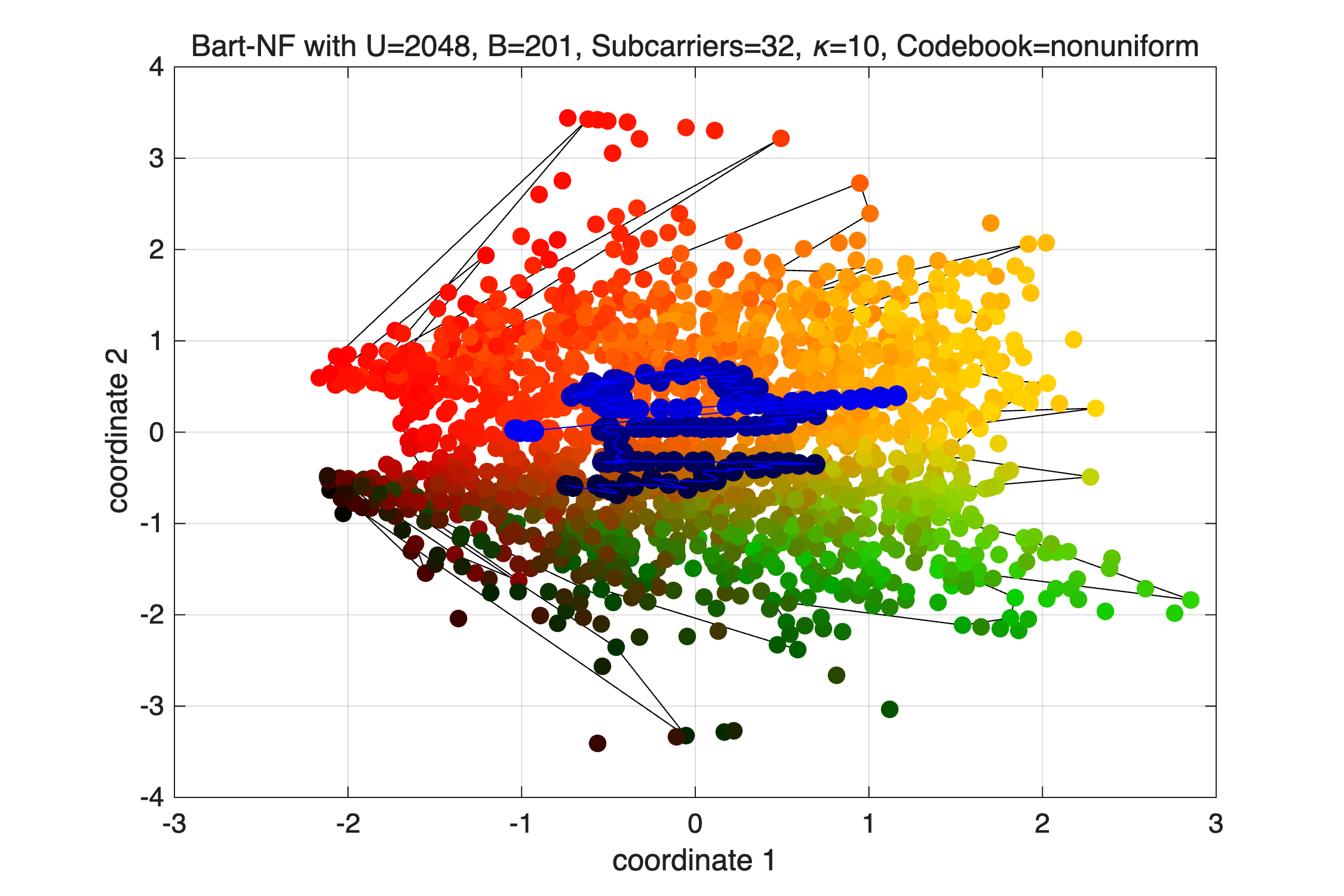}\\
\includegraphics[width=0.33\textwidth]{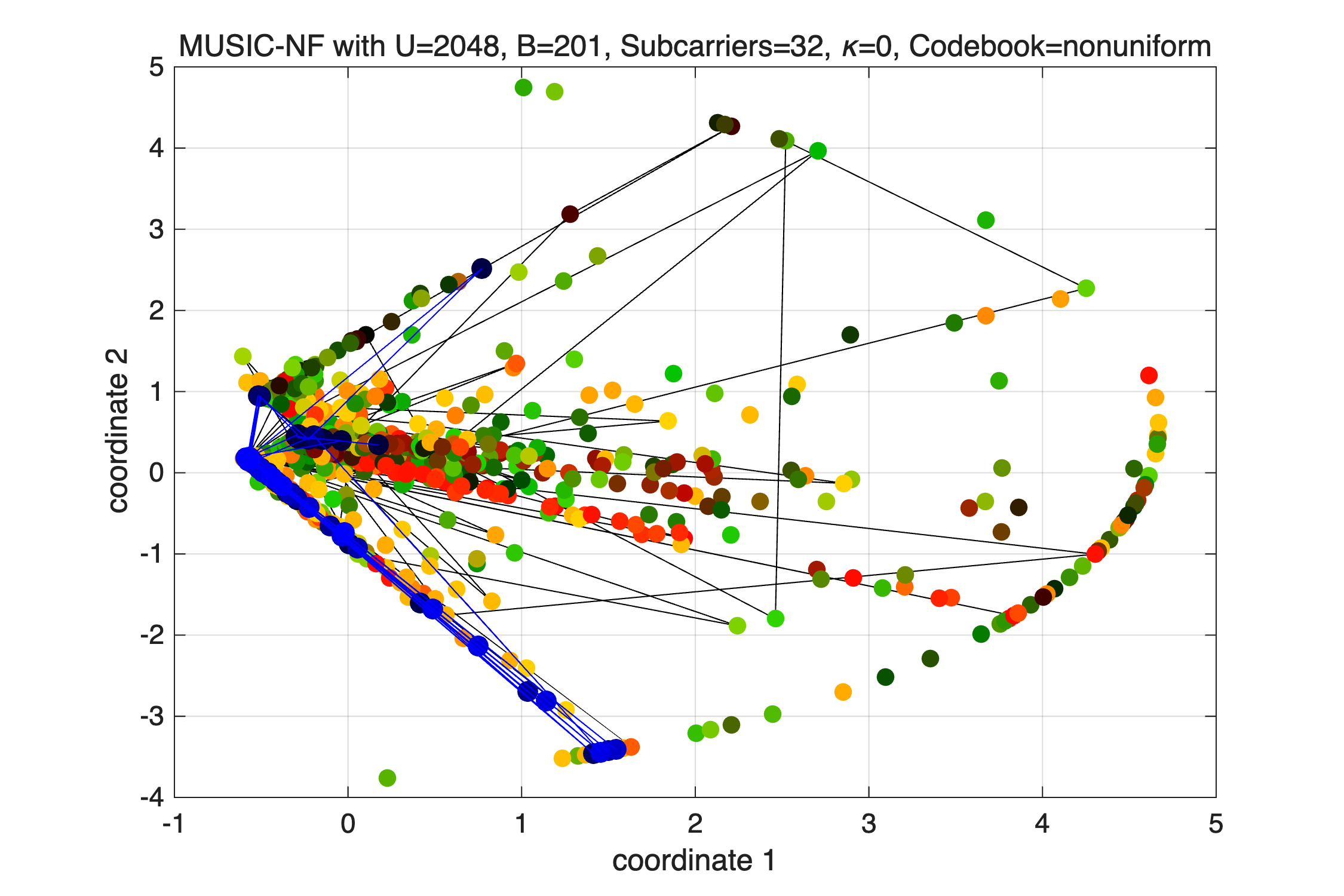}%
\includegraphics[width=0.33\textwidth]{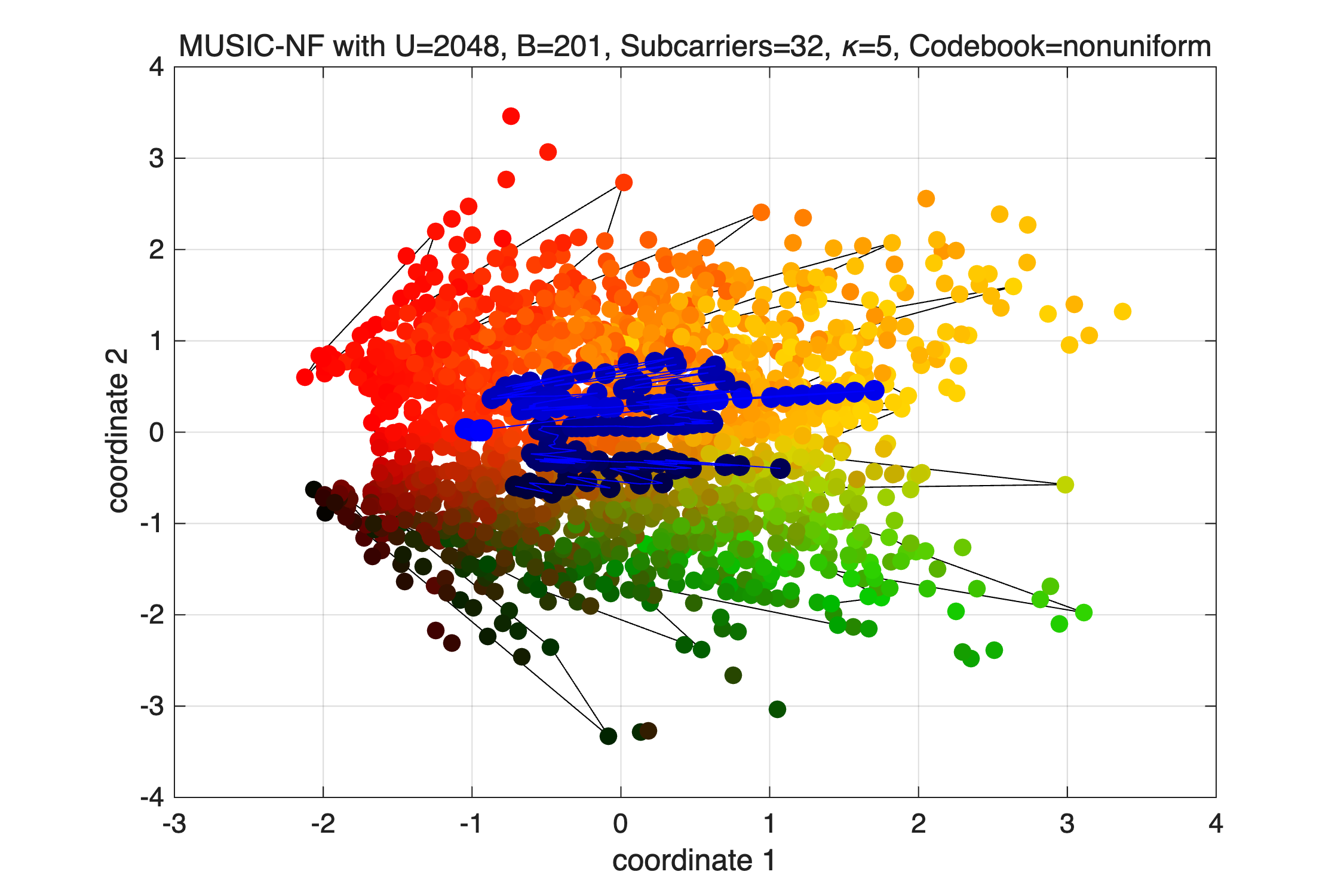}%
\includegraphics[width=0.33\textwidth]{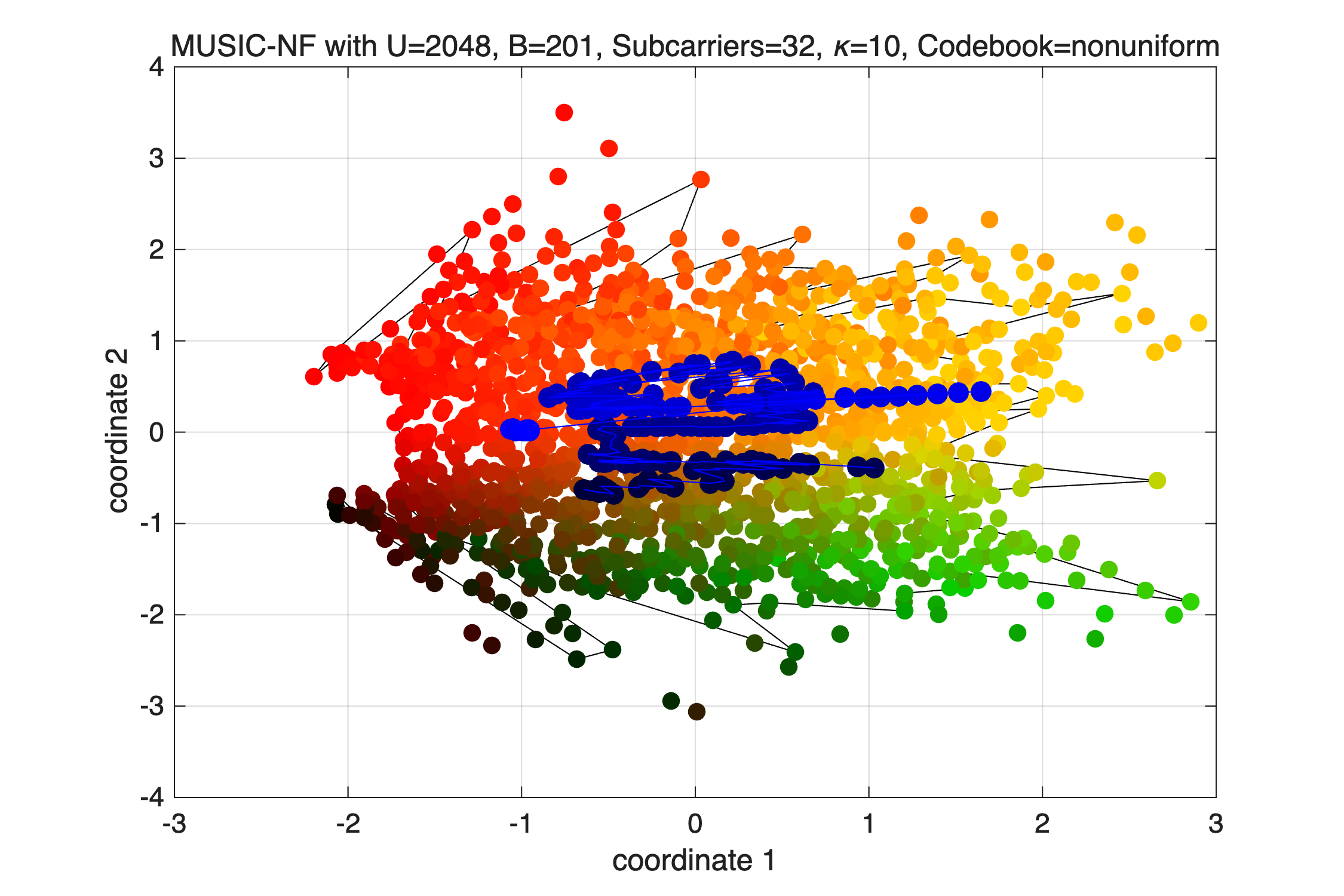}\\
\includegraphics[width=0.33\textwidth]{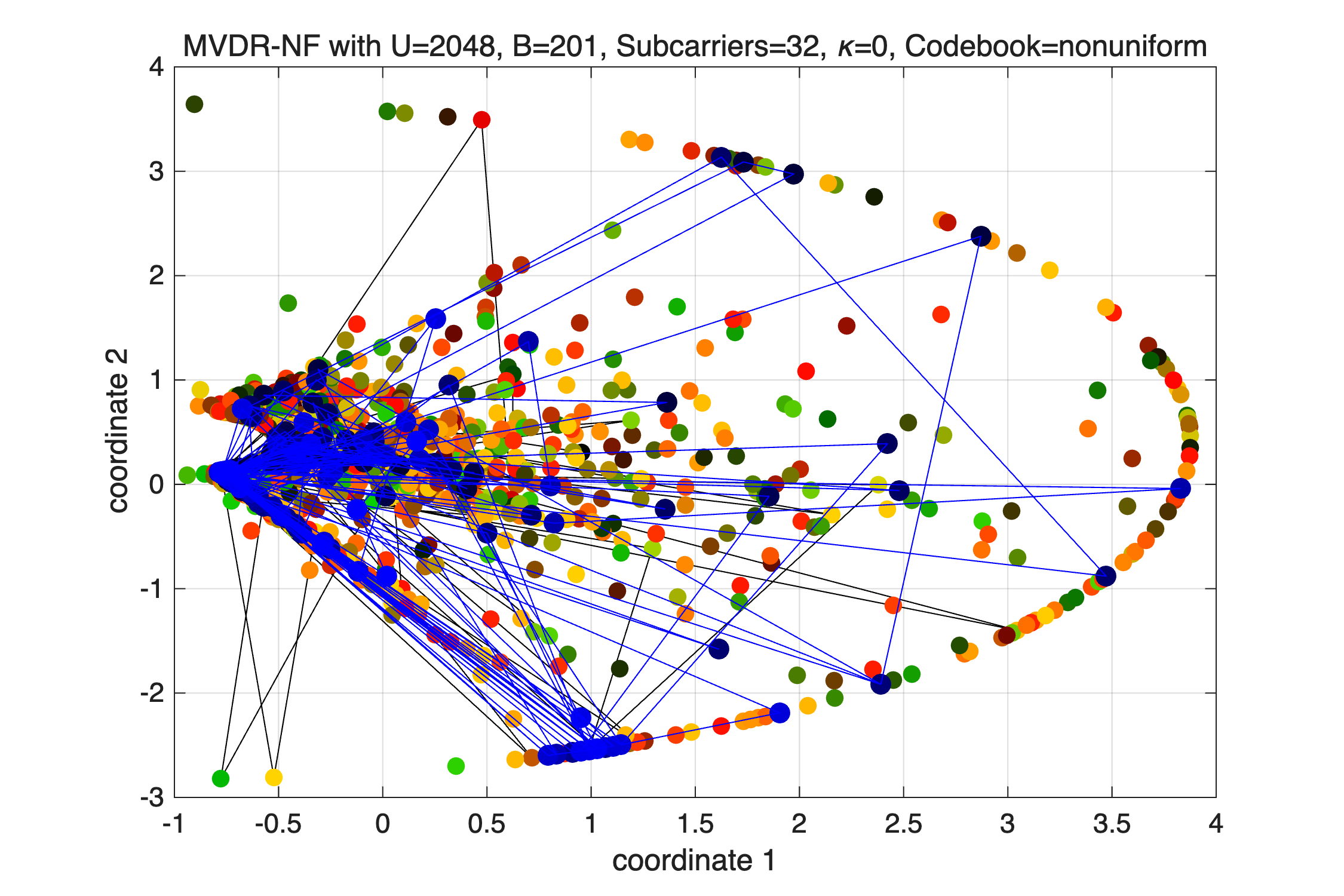}%
\includegraphics[width=0.33\textwidth]{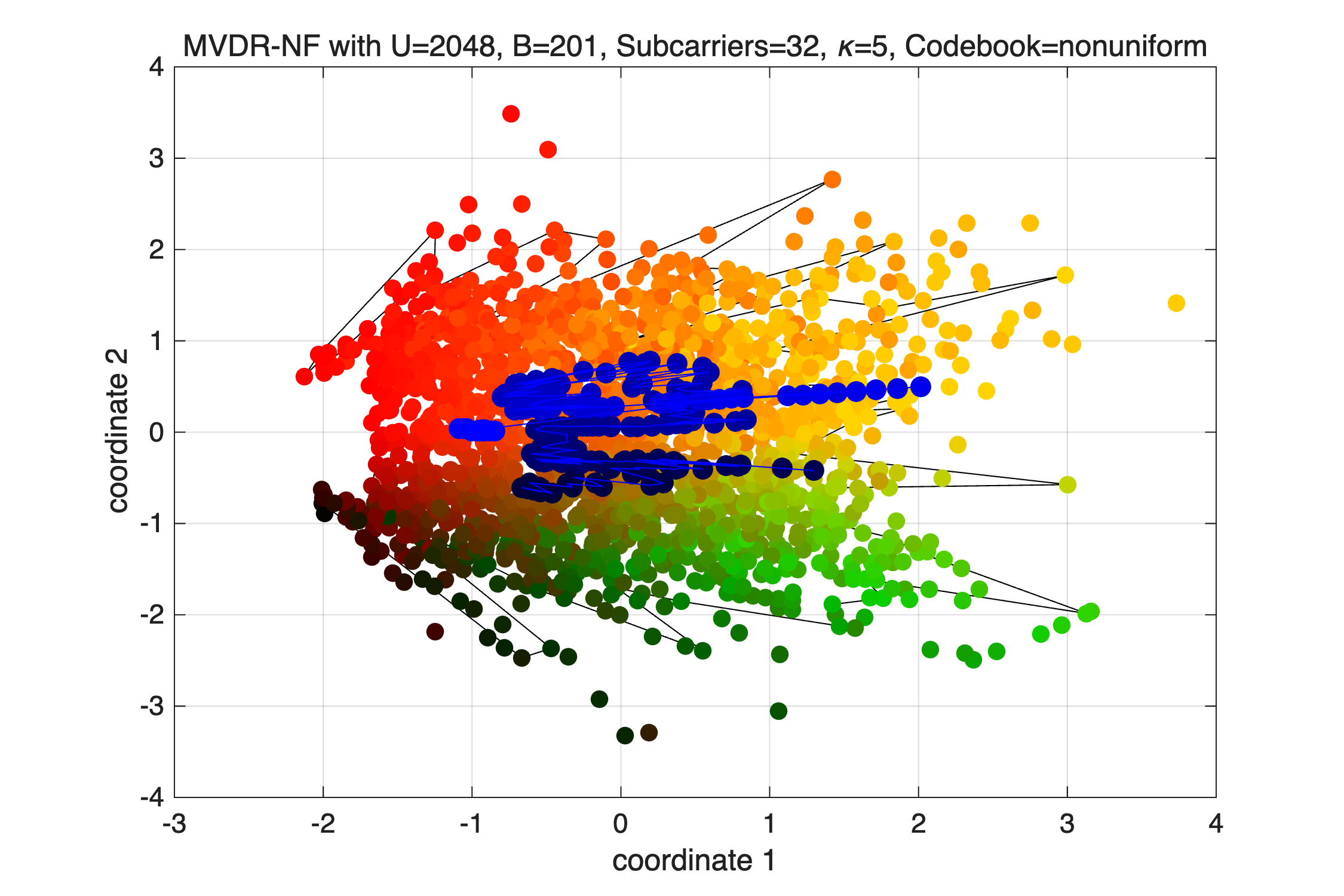}%
\includegraphics[width=0.33\textwidth]{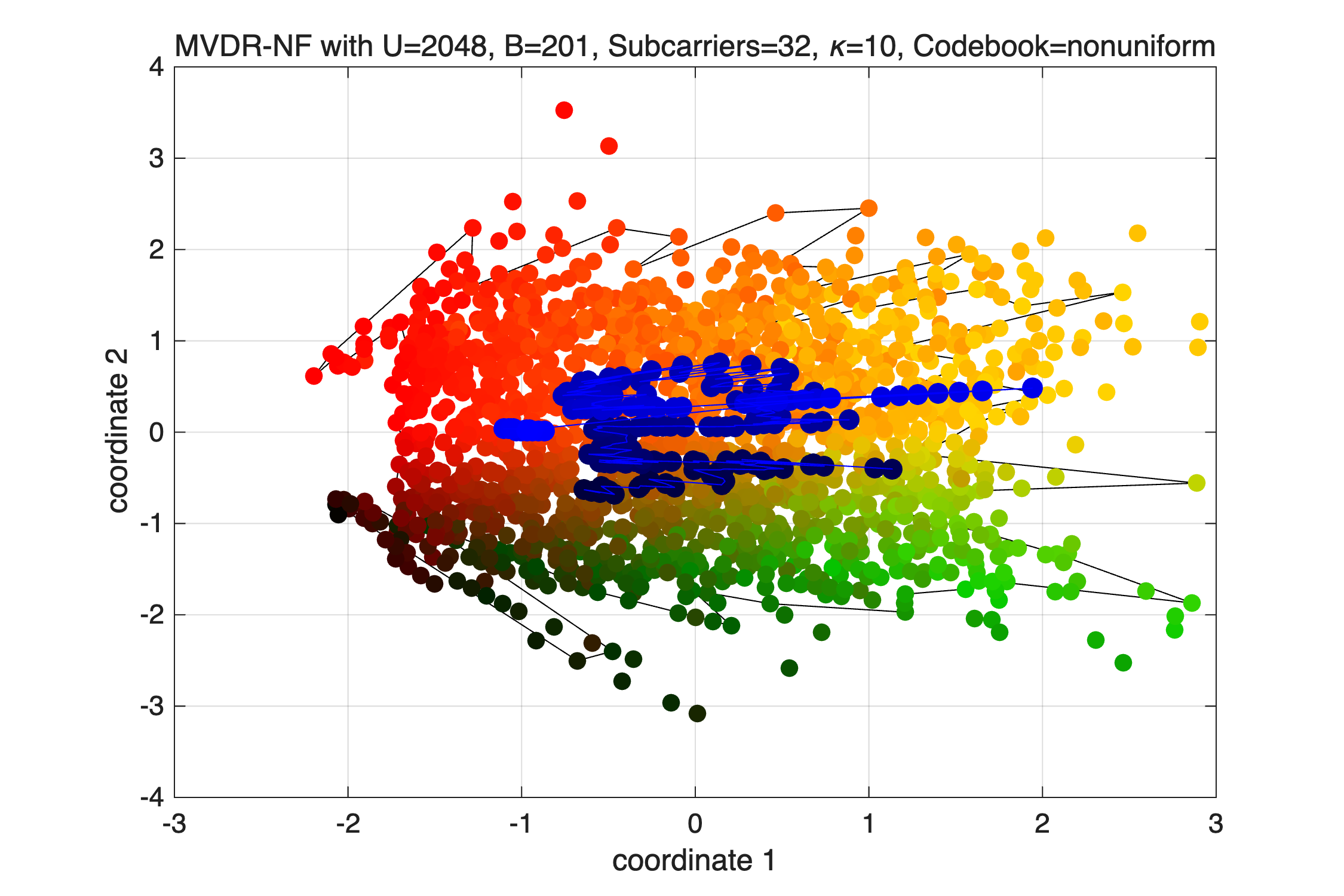}\\
\includegraphics[width=0.33\textwidth]{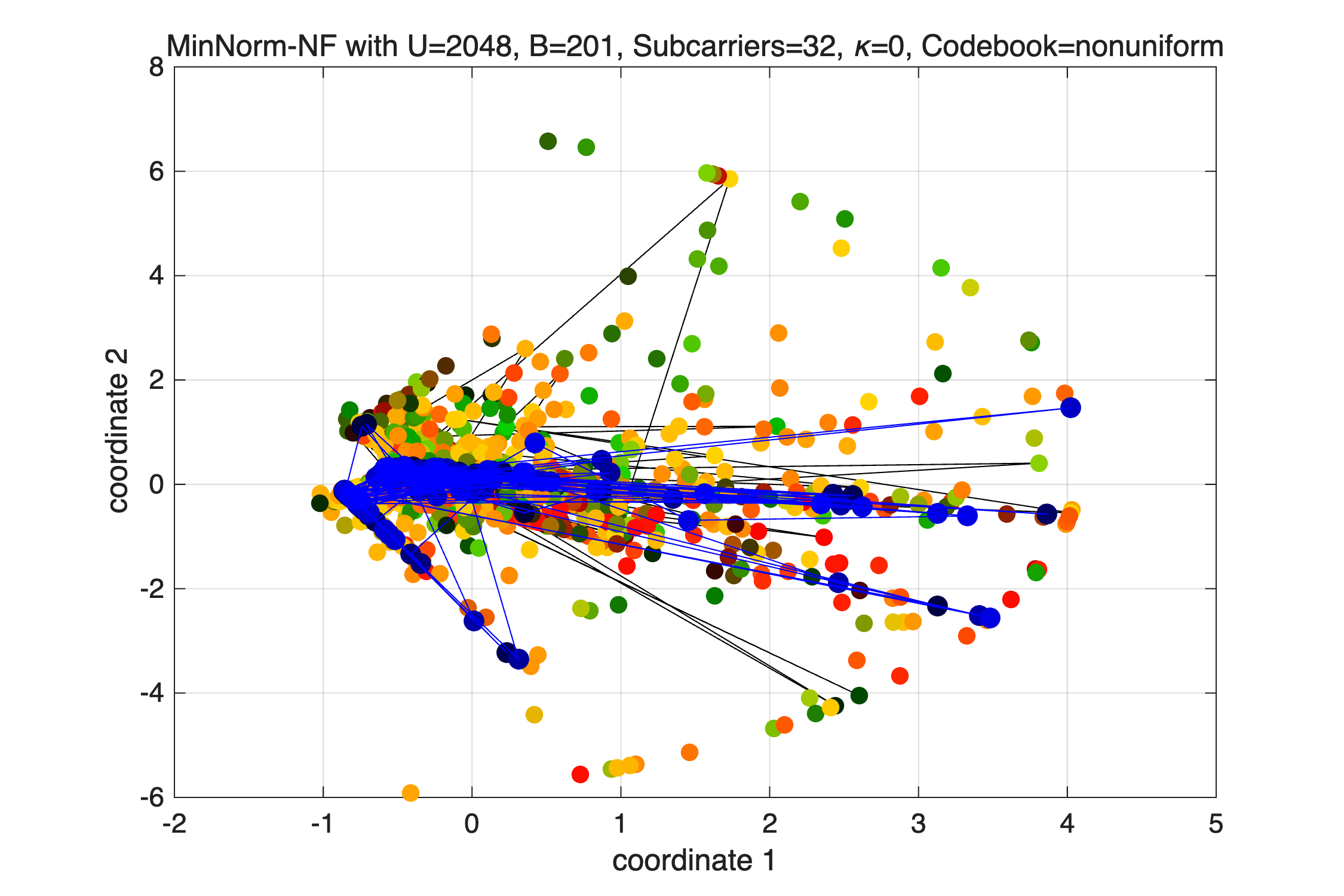}%
\includegraphics[width=0.33\textwidth]{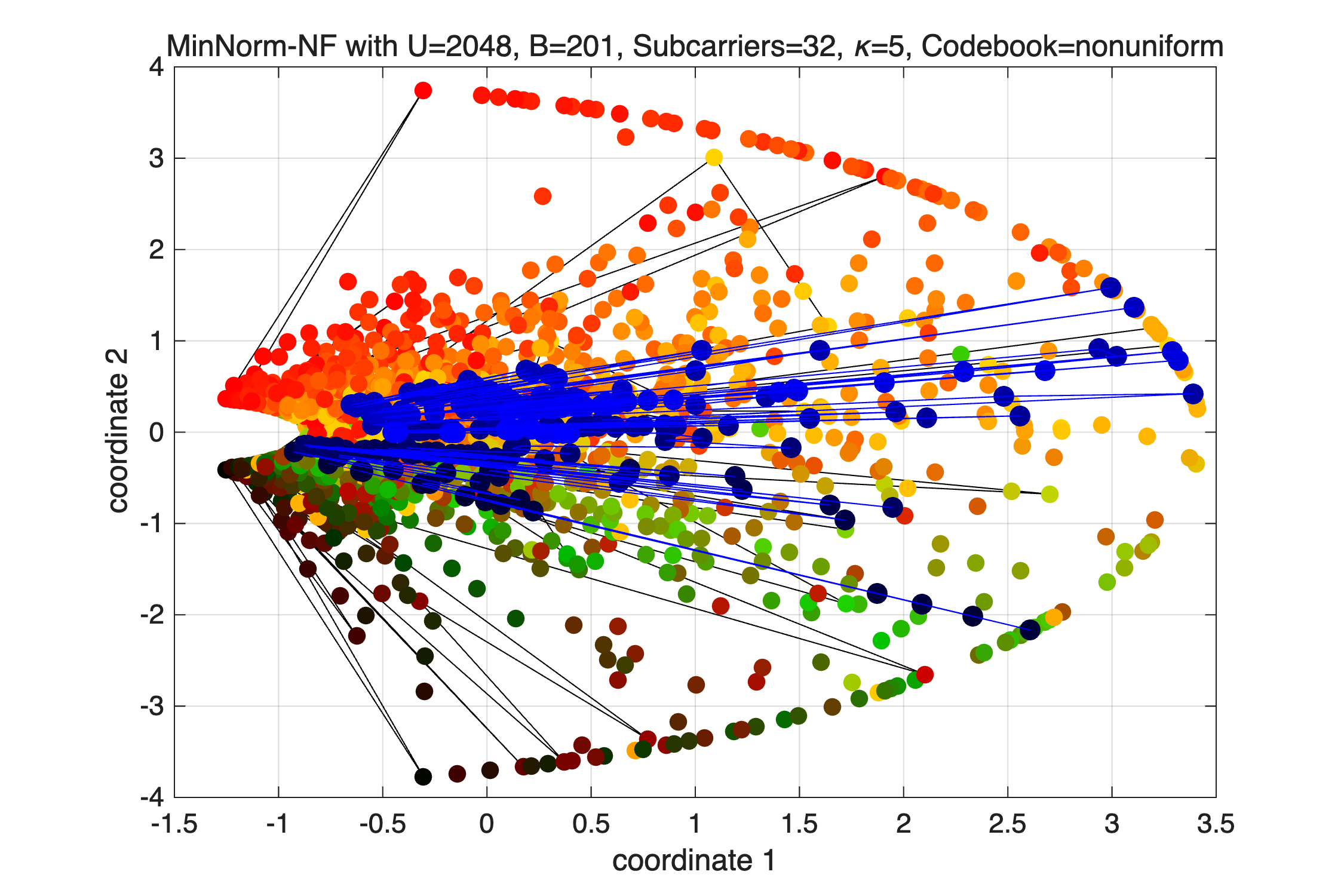}%
\includegraphics[width=0.33\textwidth]{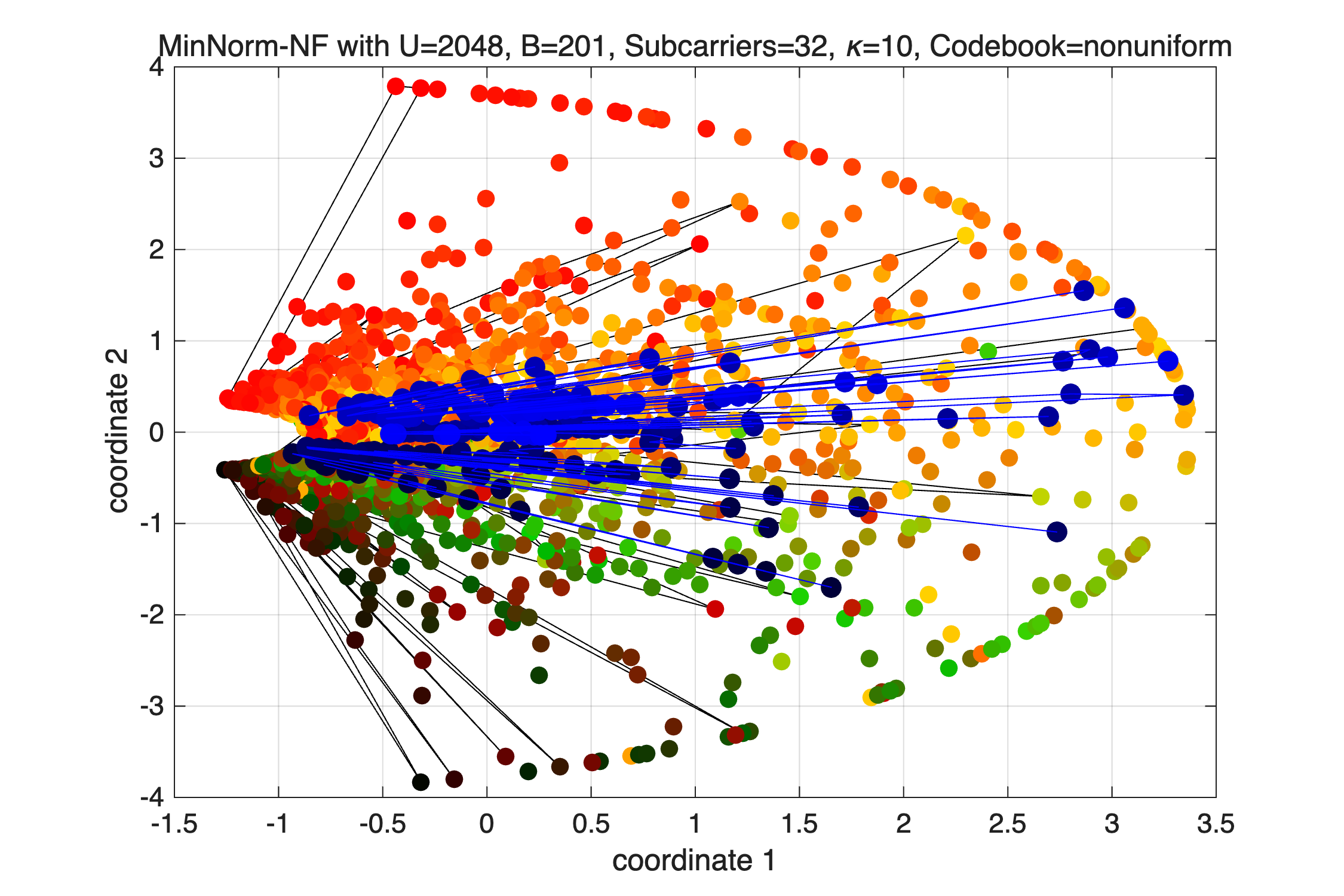}\\
\includegraphics[width=0.33\textwidth]{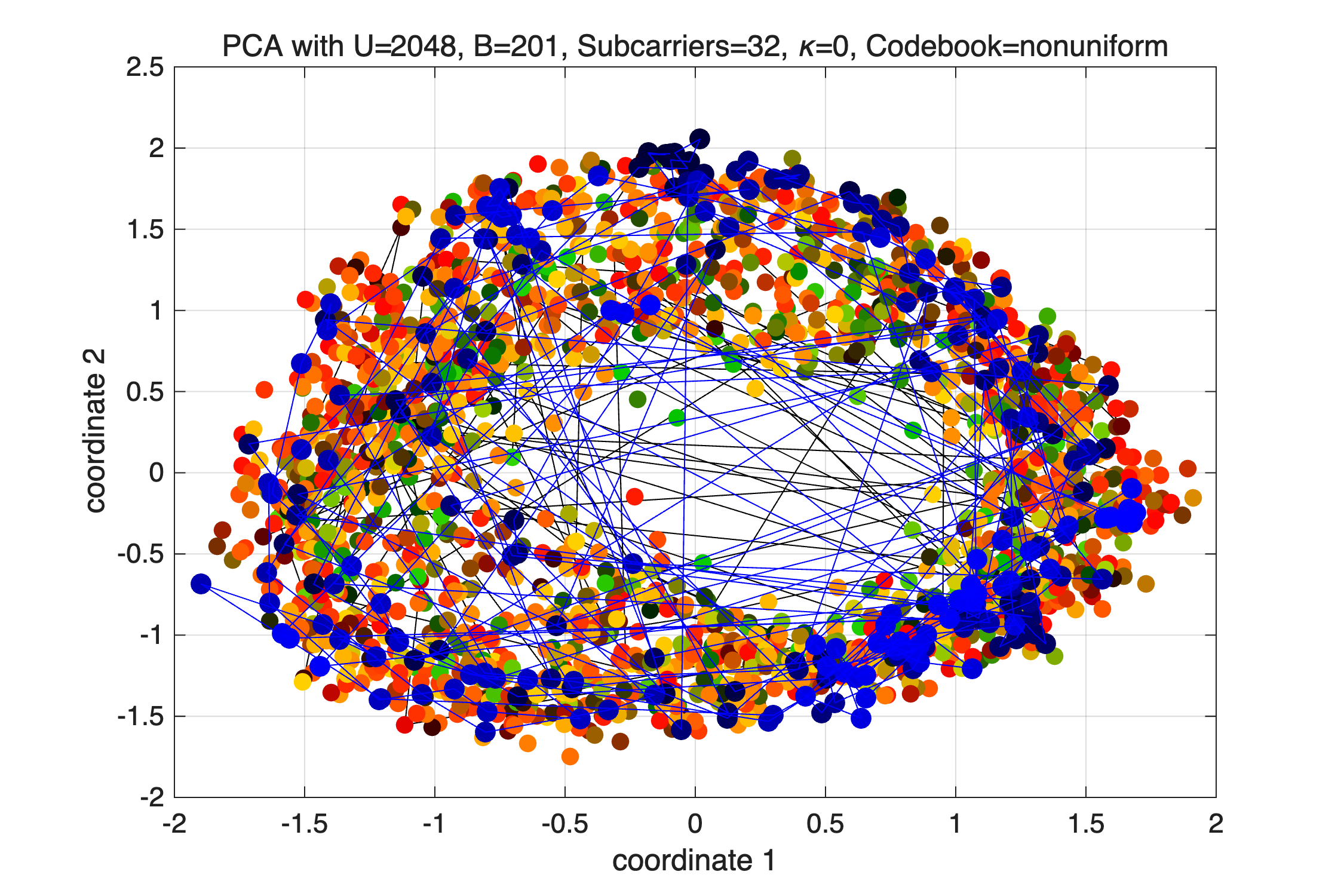}%
\includegraphics[width=0.33\textwidth]{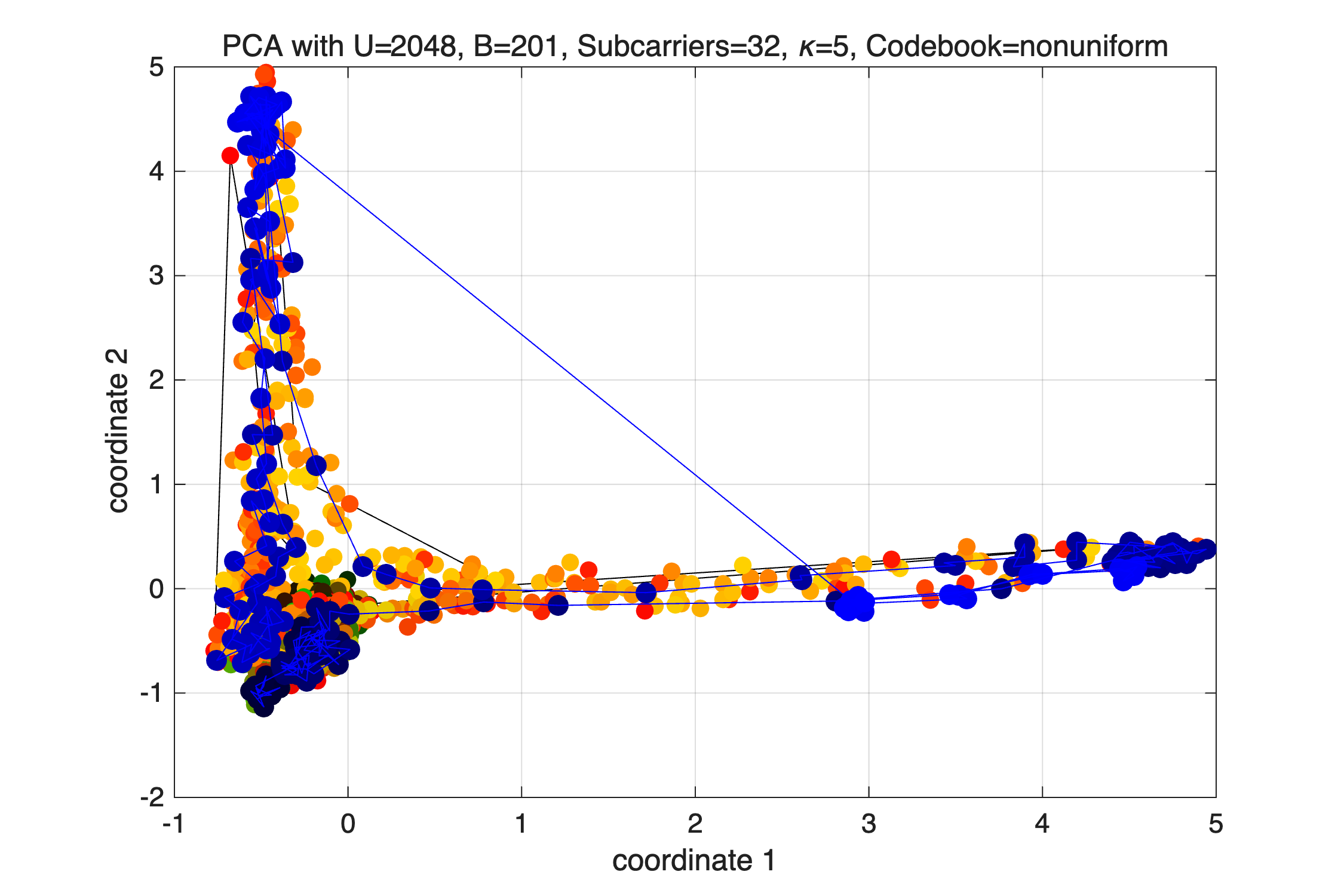}%
\includegraphics[width=0.33\textwidth]{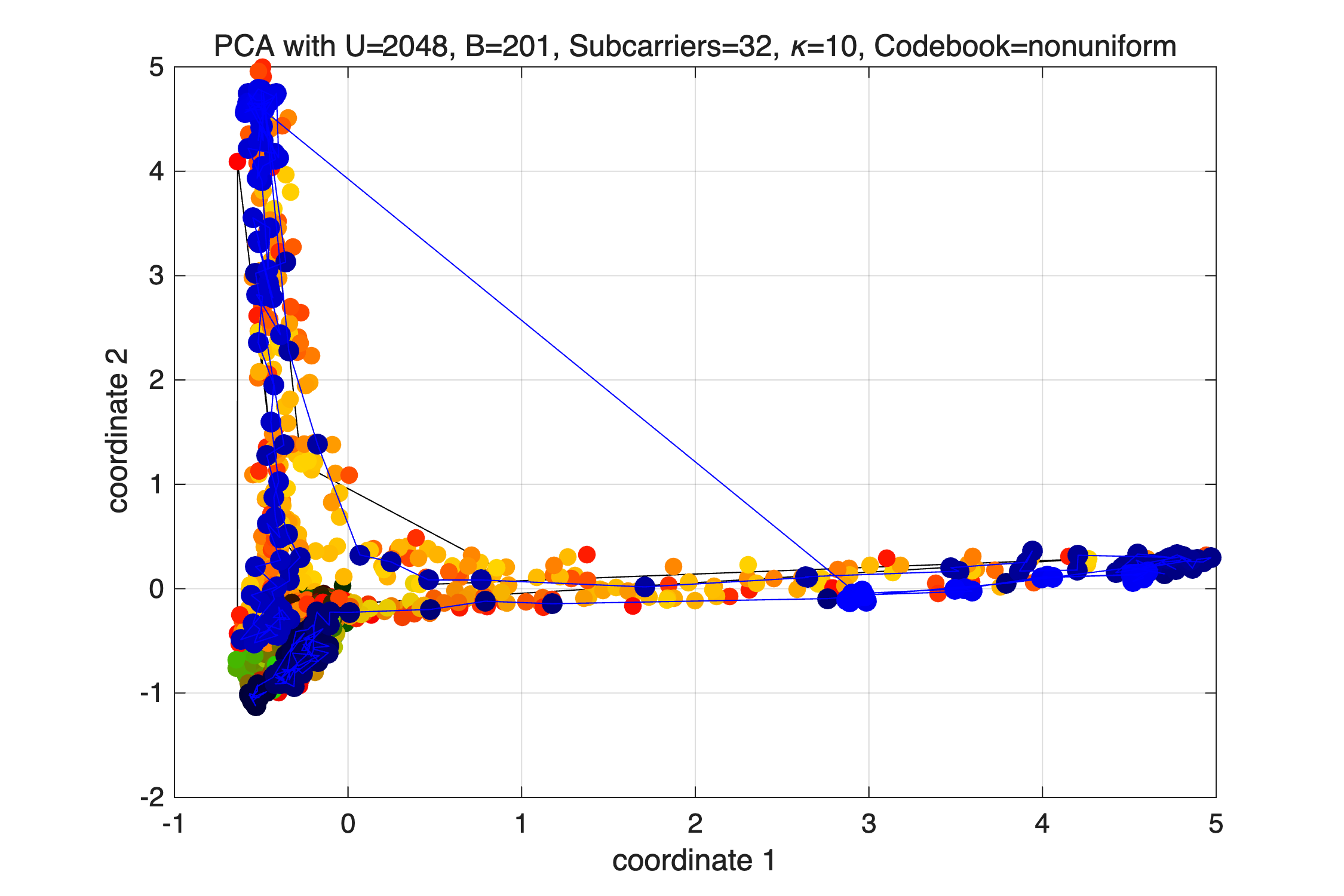}\\
\includegraphics[width=0.33\textwidth]{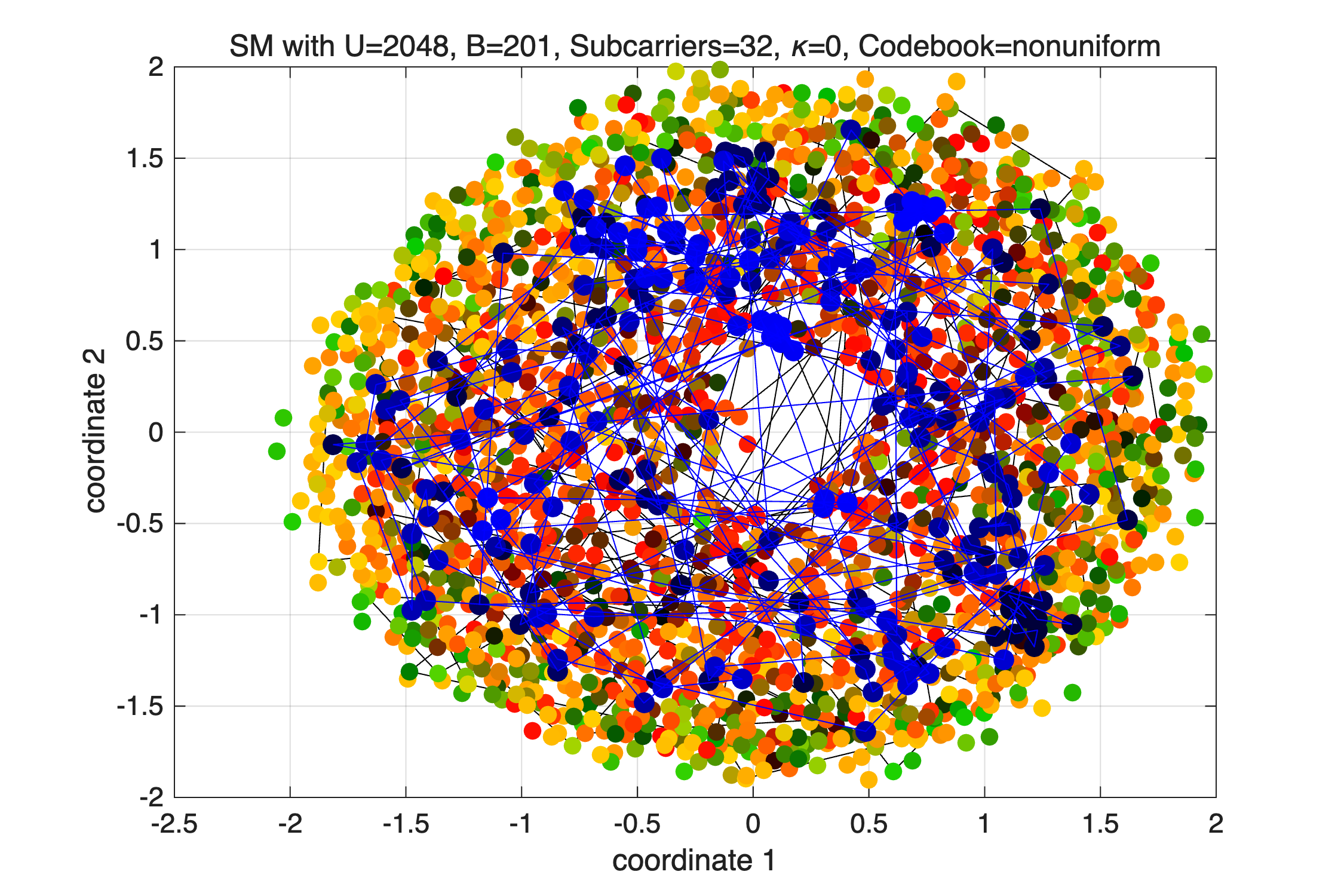}%
\includegraphics[width=0.33\textwidth]{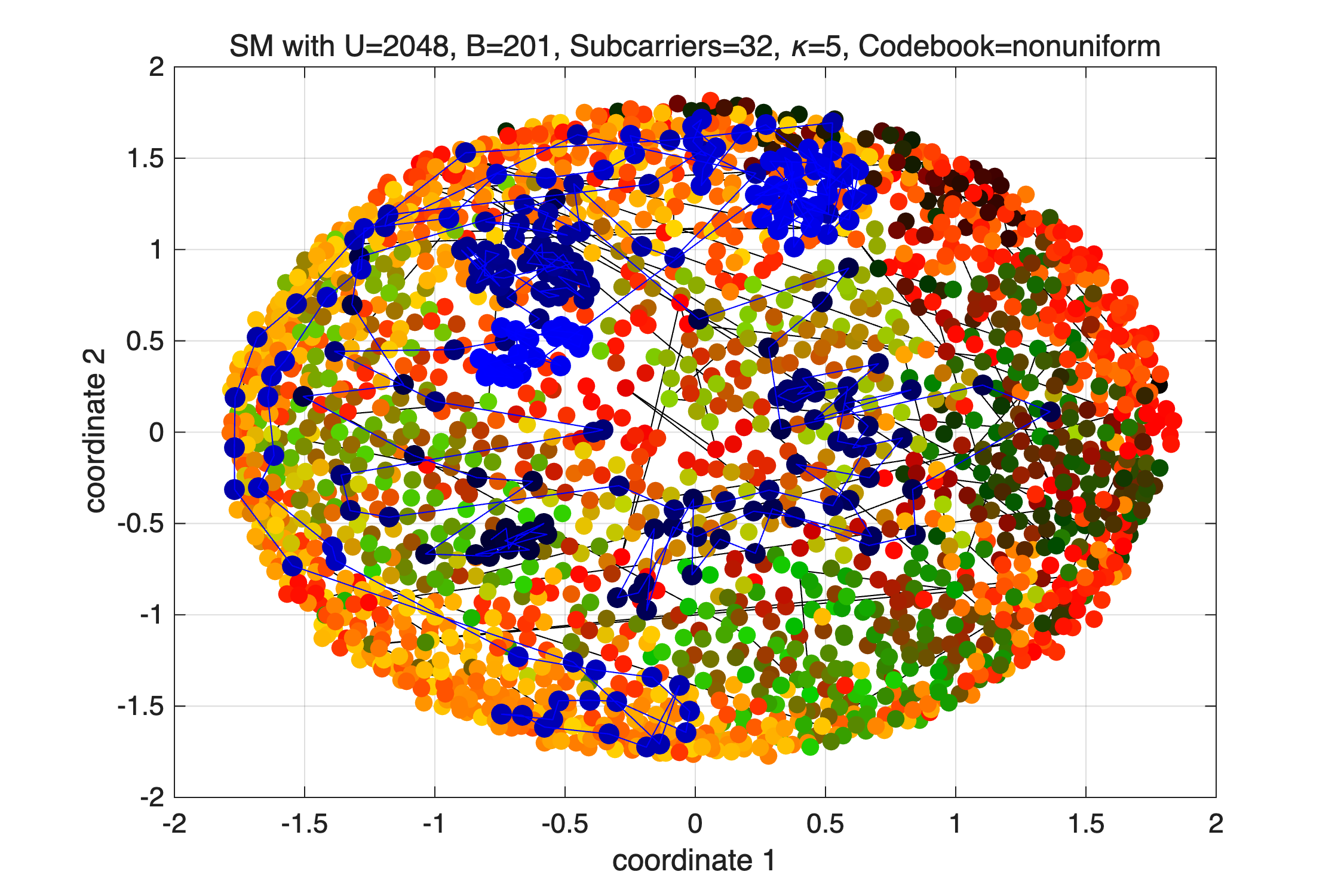}%
\includegraphics[width=0.33\textwidth]{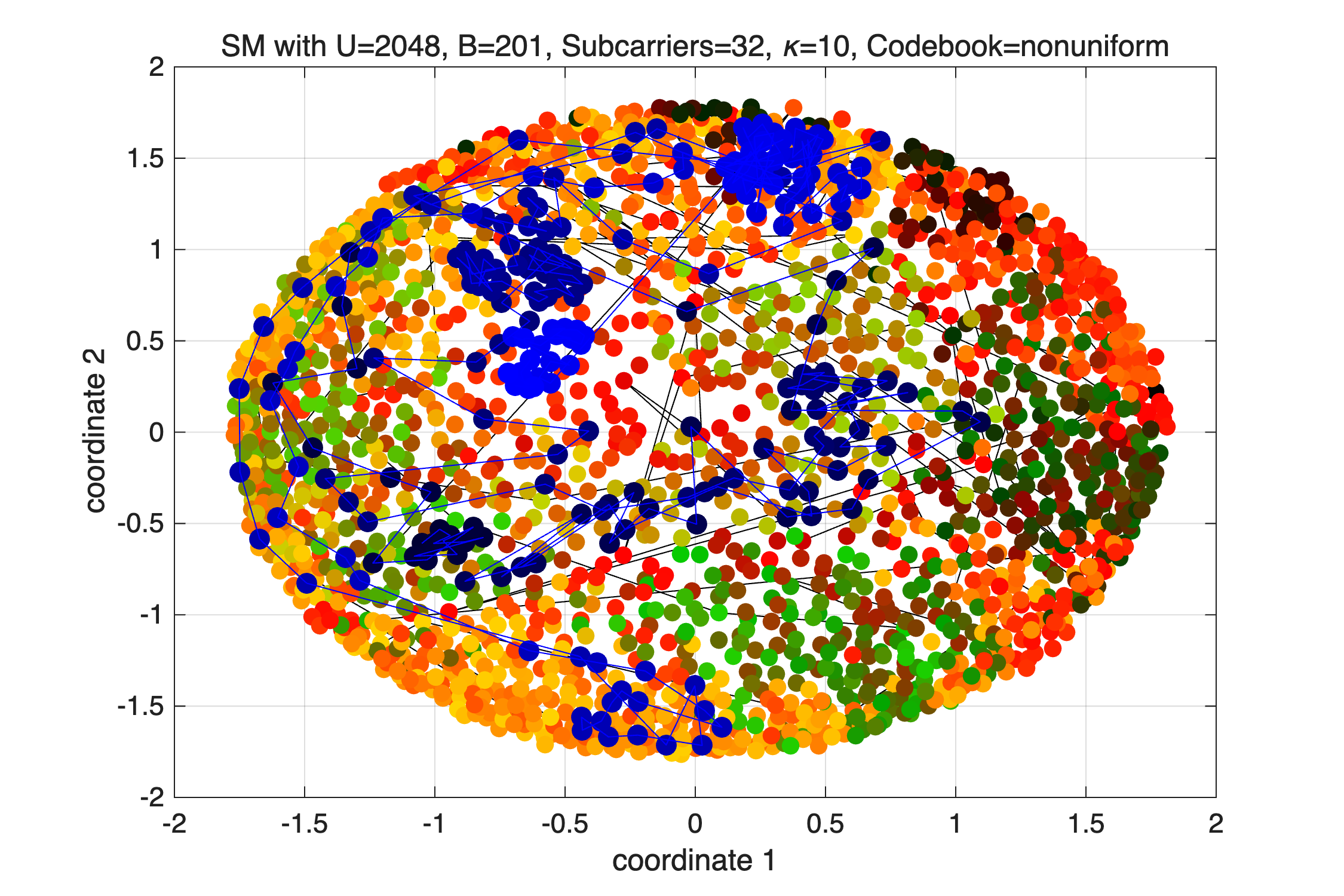}
\caption{Channel charts for different factors $\kappa$. From left to right, the columns correspond to $\kappa=0$, $\kappa=5$, and $\kappa=10$. From top to bottom, the rows show the charts obtained with Bart-NF, MUSIC-NF, MVDR-NF, MinNorm-NF, PCA, and SM, respectively.}
\label{fig:diffKappa}
\end{figure*}

We next evaluate the channel charting performance under different factors $\kappa$. Fig.~\ref{fig:diffKappa} presents the resulting 2D channel charts for $\kappa = 0$, $\kappa = 5$, and $\kappa = 10$, comparing the four model-based estimators (with the proposed nonuniform codebook) against the data-driven PCA and SM baselines~\cite{studerChannelChartingLocating2018}. For a fair comparison, the same CSI feature scaling technique as in~\cite{studerChannelChartingLocating2018} is applied to PCA and SM.

\begin{figure*}[!t]
\centering
\includegraphics[width=0.33\textwidth]{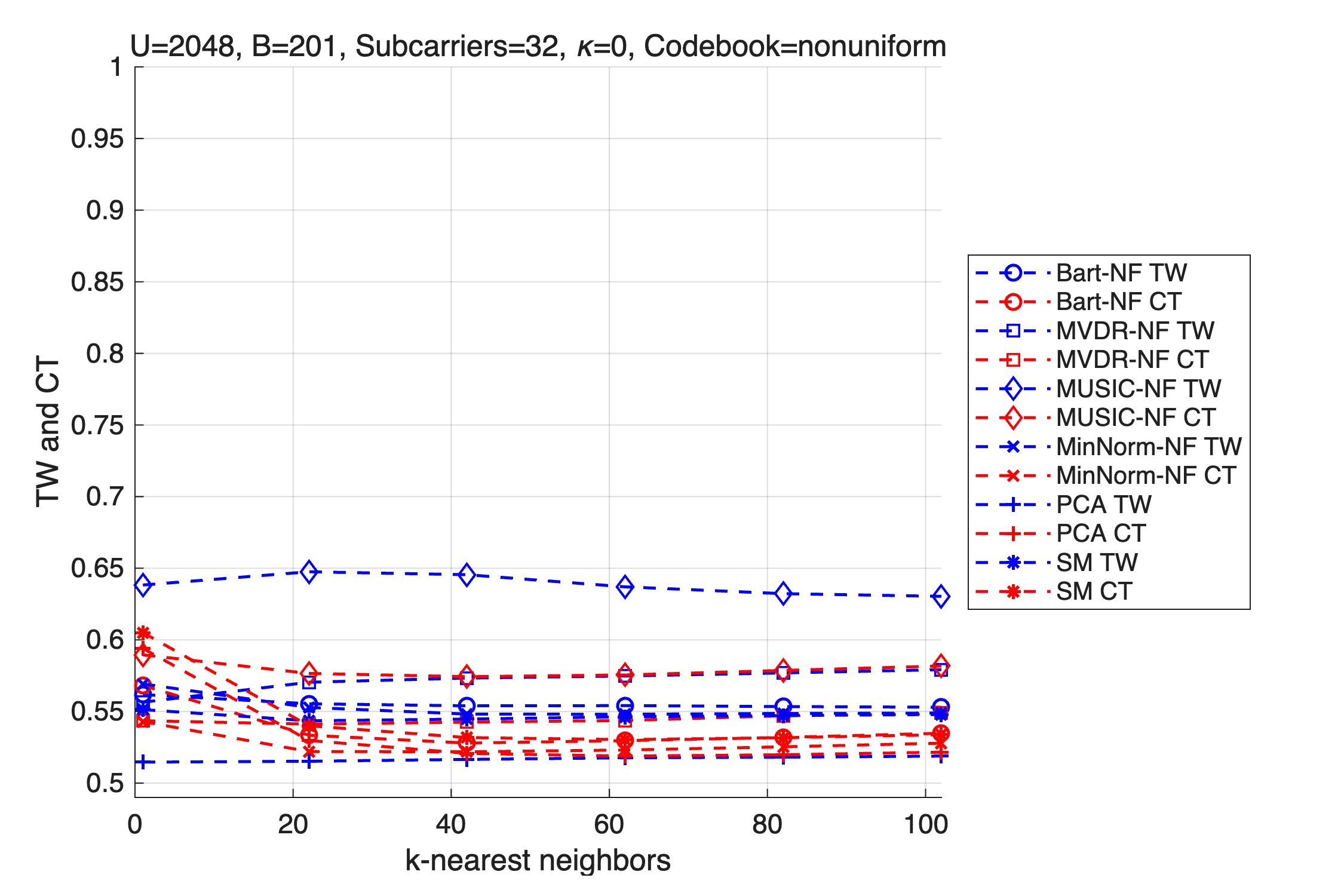}%
\includegraphics[width=0.33\textwidth]{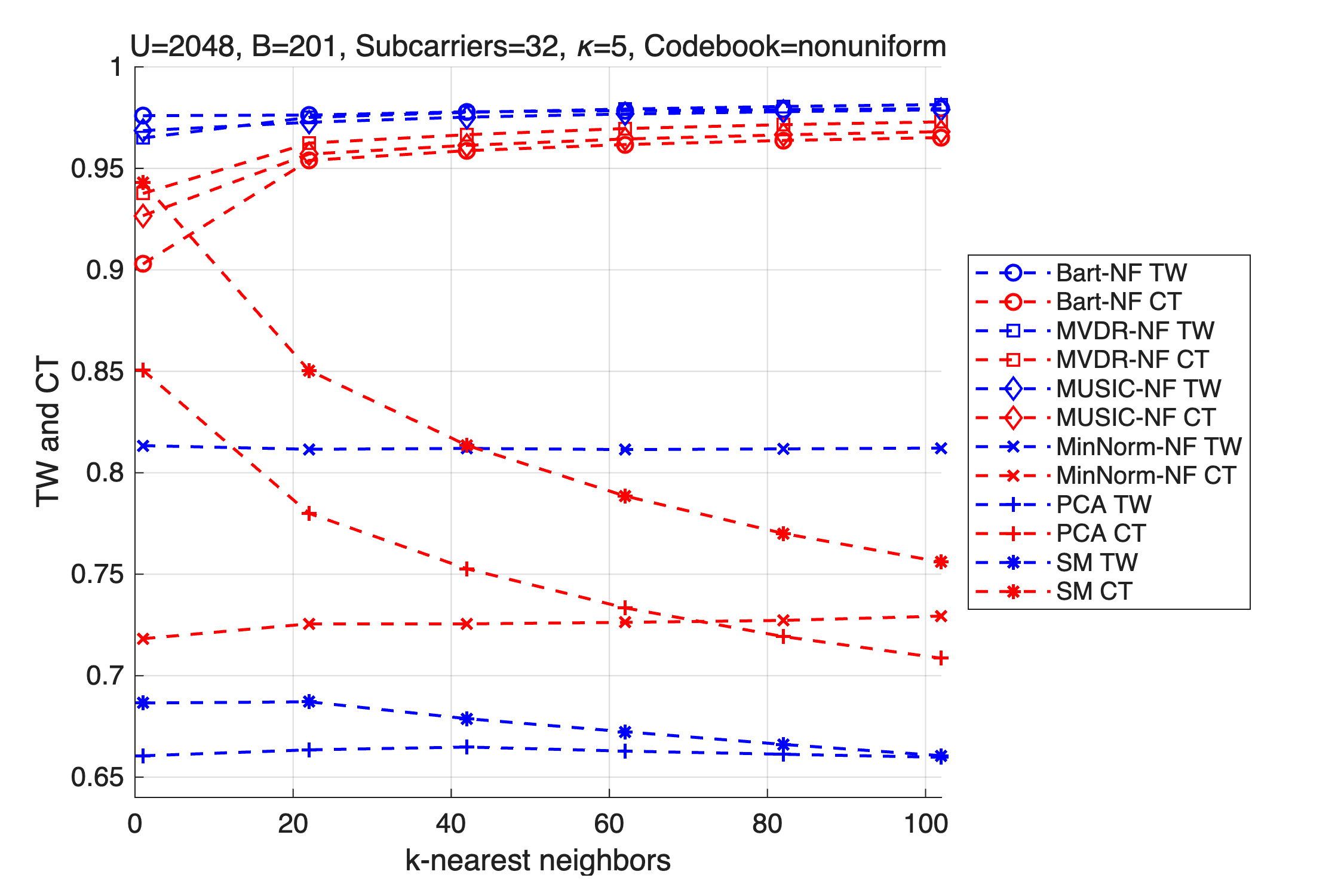}%
\includegraphics[width=0.33\textwidth]{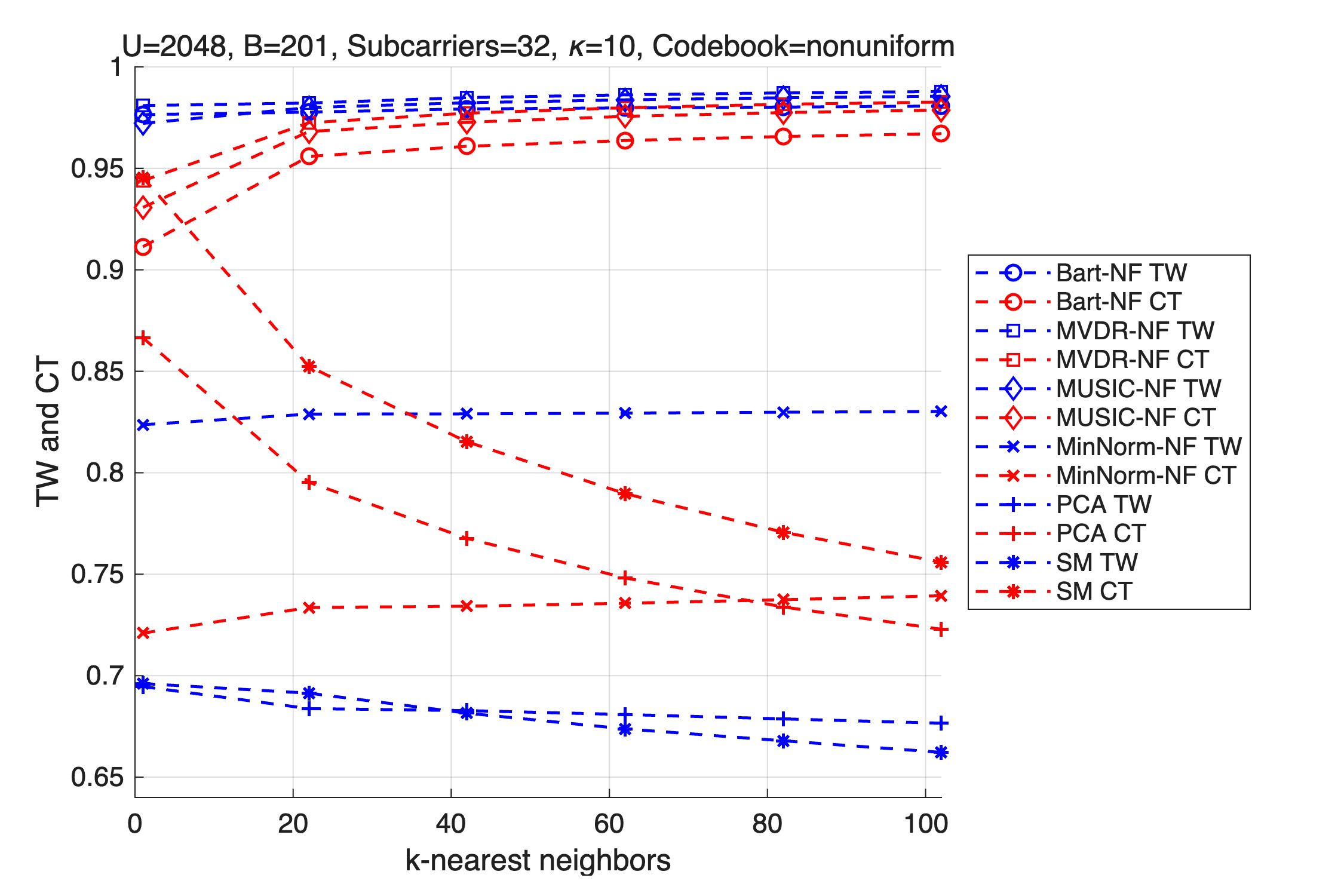}
\caption{TW and CT values under different factors $\kappa$. From left to right: $\kappa=0$, $\kappa=5$, and $\kappa=10$.}
\label{fig:TWCT_diff_kappa}
\end{figure*}

When $\kappa = 0$, only NLoS paths exist and the CSI is dominated by random multipath scattering; consequently, the dominant spectral peak no longer corresponds to the true UE location. Although the ``VIP'' pattern is recovered by neither the model-based nor the data-driven algorithms under this pure NLoS condition, Table~\ref{tab:tw_ct_dif_kappa} and Fig.~\ref{fig:TWCT_diff_kappa} show that all four model-based estimators still achieve higher TW than PCA and SM. Across all tested values of $\kappa$, SM attains a higher CT than MinNorm-NF, yet remains inferior to the other three model-based estimators.

However, once a LoS component is present ($\kappa \neq 0$), Bartlett-NF, MUSIC-NF, and MVDR-NF accurately reconstruct the ``VIP'' geometry and significantly outperform PCA and SM in both TW and CT. Furthermore, increasing $\kappa$ from $5$ to $10$ yields a noticeably cleaner mapping along the boundary regions. As confirmed by Table~\ref{tab:tw_ct_dif_kappa}, MinNorm-NF also exhibits a slight improvement as $\kappa$ increases from $5$ to $10$, and consistently outperforms both PCA and SM in terms of TW (while outperforming PCA in CT).

% channel charts with respect to different Rician factor

% CT and TW values with respect to different Rician factor

% 需要 \usepackage{multirow}
\begin{table*}[!t]
\renewcommand{\arraystretch}{1.1}
\caption{TW and CT of Different Methods for Different $\kappa$ at 102-Nearest Neighbors (Codebook = Nonuniform)}
\label{tab:tw_ct_dif_kappa}
\centering
\begin{tabular}{cc|cccccc}
\hline\hline
$\kappa$ & TW/CT & Bart-NF & MVDR-NF & MUSIC-NF & MinNorm-NF & PCA & SM \\
\hline
\multirow{2}{*}{0}  & TW & 0.5530 & 0.5792 & 0.6304 & 0.5489 & 0.5189 & 0.5479 \\
                    & CT & 0.5348 & 0.5488 & 0.5817 & 0.5279 & 0.5216 & 0.5338 \\
\hline
\multirow{2}{*}{5}  & TW & 0.9794 & 0.9814 & 0.9789 & 0.8122 & 0.6598 & 0.6625 \\
                    & CT & 0.9652 & 0.9729 & 0.9681 & 0.7294 & 0.7086 & 0.7610 \\
\hline
\multirow{2}{*}{10} & TW & 0.9807 & 0.9879 & 0.9856 & 0.8302 & 0.6766 & 0.6627 \\
                    & CT & 0.9671 & 0.9827 & 0.9787 & 0.7394 & 0.7229 & 0.7564 \\
\hline\hline
\end{tabular}
\end{table*}

\begin{table*}[!t]
\renewcommand{\arraystretch}{1.1}
\caption{Running Time (s) of Different Methods for Different $\kappa$}
\label{tab:time_kappa}
\centering
\begin{tabular}{c|cccccc}
\hline\hline
$\kappa$ & Bart-NF & MVDR-NF & MUSIC-NF & MinNorm-NF & PCA & SM \\
\hline
0  & 33.3443 & 102.6901 & 134.3945 & 87.1498 & 5.5528 & 3.4386 \\
5  & 32.0067 & 97.4848  & 139.3932 & 54.5136 & 6.1706 & 7.8004 \\
10 & 33.5631 & 99.8096  & 138.3959 & 60.6573 & 5.1303 & 6.6913 \\
\hline\hline
\end{tabular}
\end{table*}

\subsection{Computational Complexity Analysis}
\label{sec:complexity}
We first analyze the offline codebook construction complexity. Since the codebook is precomputed only once and is independent of the instantaneous CSI, assembling and storing $\mathbf{A} \in \mathbb{C}^{B \times Q}$ requires $\mathcal{O}(BQ)$ storage and complex multiplications (the overhead of the lightweight bisection search used to generate $\mathcal{G}_{\mathrm{NU}}$ is negligible). Recall that $Q$ can be $Q_\mathrm{U}$ or $Q_\mathrm{NU}$. Because $Q_{\mathrm{NU}} \ll Q_{\mathrm{U}}$, the proposed nonuniform codebook immediately reduces memory footprint by an order of magnitude.

Next, we examine the online computational complexity per UE. For our model-based estimators, the online pipeline generally comprises two stages: (i) sample covariance estimation and preprocessing, and (ii) vectorized spectral matching over the codebook $\mathbf{A}$ (while the subsequent peak search and 2D projection incur a negligible $\mathcal{O}(Q)$ cost). Explicitly forming the sample covariance matrix $\hat{\mathbf{R}}_u = \frac{1}{N_{\mathrm{sc}}}\mathbf{H}_u\mathbf{H}_u^H$ requires $\mathcal{O}(B^2 N_{\mathrm{sc}})$ multiplications.

For Bartlett-NF, exploiting the factored form $\mathbf{A}^H\mathbf{H}_u$ bypasses explicit covariance formation and reduces the per-UE complexity from $\mathcal{O}(B^2 N_{\mathrm{sc}} + B^2 Q)$ to $\mathcal{O}(B N_{\mathrm{sc}} Q)$. Because $N_{\mathrm{sc}} = 32 \ll B = 201$ in our ELAA setup, this factorization explains why Bartlett-NF runs nearly three times faster than MVDR-NF and MUSIC-NF in Tables~\ref{tab:running_time} and~\ref{tab:time_kappa}. Moreover, since its complexity scales linearly with $Q$ without any $Q$-independent $\mathcal{O}(B^3)$ bottleneck, compressing the codebook from $Q_{\mathrm{U}}$ to $Q_{\mathrm{NU}}$ yields a $7.7\times$ runtime speedup, keeping Bartlett-NF the fastest model-based estimator overall.

For MVDR-NF, computing $\hat{\mathbf{R}}_u$ and inverting the diagonally loaded matrix $\tilde{\mathbf{R}}_u$ incur a preprocessing cost of $\mathcal{O}(B^2 N_{\mathrm{sc}} + B^3)$, while evaluating $\tilde{\mathbf{R}}_u^{-1}\mathbf{A}$ and the diagonal inner products in~\eqref{eq:mvdr_spec} requires $\mathcal{O}(B^2 Q)$ multiplications. Since $N_{\mathrm{sc}} < B$, the total per-UE complexity is $\mathcal{O}(B^3 + B^2 Q)$. For MUSIC-NF and MinNorm-NF, extracting the noise subspace $\mathbf{U}_{n,u}$ via EVD incurs a $Q$-independent cost of $\mathcal{O}(B^2 N_{\mathrm{sc}} + B^3)$. By evaluating~\eqref{eq:music_spec} through the column-wise squared $\ell_2$-norms of $\mathbf{U}_{n,u}^H\mathbf{A}$, MUSIC-NF requires $\mathcal{O}(B(B-L)Q)$ multiplications for spectral matching, yielding a total per-UE complexity of $\mathcal{O}(B^3 + B(B-L)Q)$, where $L$ is the dimension of the signal subspace. Applying the same factorization to MinNorm-NF via the single matrix--vector product $\mathbf{A}^H\mathbf{w}_u$ in~\eqref{eq:minnorm_spec} reduces its spectral matching cost to $\mathcal{O}(BQ)$, resulting in a total per-UE complexity of $\mathcal{O}(B^3 + BQ)$. This theoretical breakdown directly explains Table~III: for MVDR-NF and MUSIC-NF, the $Q$-dependent spectral matching terms ($\mathcal{O}(B^2 Q)$ and $\mathcal{O}(B(B-L)Q)$) heavily dominate the $\mathcal{O}(B^3)$ preprocessing cost even under $Q_{\mathrm{NU}}$, so compressing $Q$ by an order of magnitude translates directly into $12.5\times$ and $10.1\times$ speedups (with cache locality further aiding MVDR-NF). By contrast, for MinNorm-NF---whose spectral matching is only $\mathcal{O}(BQ)$---the $Q$-independent $\mathcal{O}(B^3)$ EVD overhead dominates once $Q$ is reduced, limiting its speedup to $6.2\times$.

By contrast, PCA and SM are global batch algorithms that jointly process the $M'$-dimensional channel features of all $U$ UEs~\cite{studerChannelChartingLocating2018}. Specifically, PCA forms the $U \times U$ feature Gram matrix and performs an EVD, incurring a total complexity of $\mathcal{O}(M' U^2 + U^3)$ (or $\mathcal{O}(M' U)$ per iteration via truncated power iterations for $2$D projection)~\cite{studerChannelChartingLocating2018}. SM is an iterative nonlinear mapping algorithm that first computes the $U \times U$ pairwise feature dissimilarity matrix in $\mathcal{O}(M' U^2)$ and then updates the embedding over $I_{\mathrm{SM}}$ iterations until convergence at $\mathcal{O}(U^2)$ per iteration, yielding a total complexity of $\mathcal{O}(M' U^2 + I_{\mathrm{SM}} U^2)$~\cite{biswasEvaluationProjectionAlgorithms1981, yinViSOMNovelMethod2002}, where $I_{\mathrm{SM}}$ is not known a priori. Unlike our model-based methods—whose total complexity scales linearly with $U$ and naturally supports per-UE online out-of-sample mapping—SM is nonparametric and scales quadratically with $U$~\cite{studerChannelChartingLocating2018}. All complexities are summarized in Table~\ref{tab:complexity}.

\begin{table*}[!t]
\renewcommand{\arraystretch}{1.15}
\caption{Computational Complexity Comparison of Different Channel Charting Algorithms}
\label{tab:complexity}
\centering
\begin{tabular}{lccc}
\hline\hline
Method & Per-UE Preprocessing & Per-UE Spectral Matching & Total Online Complexity ($U$ UEs) \\
\hline
Bartlett-NF & --- & $\mathcal{O}(B N_{\mathrm{sc}} Q)$ & $\mathcal{O}(U B N_{\mathrm{sc}} Q)$ \\
MVDR-NF     & $\mathcal{O}(B^2 N_{\mathrm{sc}} + B^3)$ & $\mathcal{O}(B^2 Q)$ & $\mathcal{O}\!\left(U(B^3 + B^2 Q)\right)$ \\
MUSIC-NF    & $\mathcal{O}(B^2 N_{\mathrm{sc}} + B^3)$ & $\mathcal{O}\!\left(B(B-L)Q\right)$ & $\mathcal{O}\!\left(U(B^3 + B(B-L)Q)\right)$ \\
MinNorm-NF  & $\mathcal{O}(B^2 N_{\mathrm{sc}} + B^3)$ & $\mathcal{O}(B Q)$ & $\mathcal{O}\!\left(U(B^3 + B Q)\right)$ \\
\hline
PCA~\cite{studerChannelChartingLocating2018} & \multicolumn{2}{c}{Global batch (Gram matrix + EVD)} & $\mathcal{O}(M' U^2 + U^3)$ \\
SM~\cite{studerChannelChartingLocating2018}  & \multicolumn{2}{c}{Global batch (pairwise distances + $I_{\mathrm{SM}}$ iterations)} & $\mathcal{O}(M' U^2 + I_{\mathrm{SM}} U^2)$ \\
\hline\hline
\end{tabular}
\end{table*}

\section{Conclusion}
In this paper, we proposed a model-based near-field channel charting framework tailored for 3D ELAA systems. By leveraging the Fresnel approximation under a fixed-height 3D geometry, we derived an offline nonuniform range-sampling codebook and established an analytical upper bound on the linear phase distortion. We then integrated the precomputed codebook with four vectorized model-based spectral estimators: Bartlett-NF, MVDR-NF, MUSIC-NF, and MinNorm-NF. The proposed nonuniform codebook significantly reduced storage overhead and achieved online runtime speedups of $6.2\times$ to $12.5\times$ with virtually lossless charting accuracy, compared to the uniform codebook. Furthermore, in the presence of a LoS component, Bartlett-NF, MVDR-NF, and MUSIC-NF accurately preserved the 2D spatial geometry in the learned channel charts and significantly outperformed the data-driven PCA and SM baselines in terms of both TW and CT, while scaling linearly with the number of UEs.

In future work, combining the proposed model-based framework with physics-informed learning and multi-cell cooperation represents two promising directions to further enhance charting robustness in severe NLoS environments.

\bibliographystyle{IEEEtran}
\bibliography{references}

\begin{thebibliography}{10}
\providecommand{\url}[1]{#1}
\csname url@samestyle\endcsname
\providecommand{\newblock}{\relax}
\providecommand{\bibinfo}[2]{#2}
\providecommand{\BIBentrySTDinterwordspacing}{\spaceskip=0pt\relax}
\providecommand{\BIBentryALTinterwordstretchfactor}{4}
\providecommand{\BIBentryALTinterwordspacing}{\spaceskip=\fontdimen2\font plus
\BIBentryALTinterwordstretchfactor\fontdimen3\font minus
  \fontdimen4\font\relax}
\providecommand{\BIBforeignlanguage}[2]{{%
\expandafter\ifx\csname l@#1\endcsname\relax
\typeout{** WARNING: IEEEtran.bst: No hyphenation pattern has been}%
\typeout{** loaded for the language `#1'. Using the pattern for}%
\typeout{** the default language instead.}%
\else
\language=\csname l@#1\endcsname
\fi
#2}}
\providecommand{\BIBdecl}{\relax}
\BIBdecl

\bibitem{RecommendationITURM21600}
``\BIBforeignlanguage{en}{Framework and {Overall} {Objectives} of the {Future}
  {Development} of {IMT} for 2030 and {Beyond}},'' Recommendation ITU-R
  M.2160-0, Nov. 2023.

\bibitem{pennanen6GIntelligentNetwork2025}
\BIBentryALTinterwordspacing
H.~Pennanen, T.~Hänninen, O.~Tervo, A.~Tölli, and M.~Latva-Aho, ``{6G}: {The}
  intelligent network of everything,'' \emph{IEEE Access}, vol.~13, pp.
  1319--1421, 2025. [Online]. Available:
  \url{https://ieeexplore.ieee.org/document/10812743/}
\BIBentrySTDinterwordspacing

\bibitem{heWiFiFingerprintBasedIndoor2016}
S.~He and S.-H.~G. Chan, ``Wi-{Fi} fingerprint-based indoor positioning:
  {Recent} advances and comparisons,'' \emph{IEEE Communications Surveys \&
  Tutorials}, vol.~18, no.~1, pp. 466--490, 2016.

\bibitem{voSurveyFingerprintBasedOutdoor2016}
Q.~D. Vo and P.~De, ``A survey of fingerprint-based outdoor localization,''
  \emph{IEEE Communications Surveys \& Tutorials}, vol.~18, no.~1, pp.
  491--506, 2016.

\bibitem{savicFingerprintingBasedPositioning2015}
V.~Savic and E.~G. Larsson, ``Fingerprinting-based positioning in distributed
  massive {MIMO} systems,'' in \emph{Proc. {IEEE} 82nd {Veh}. {Technol}.
  {Conf}. ({VTC2015}-{Fall})}, Sep. 2015, pp. 1--5.

\bibitem{vieiraDeepConvolutionalNeural2017}
J.~Vieira, E.~Leitinger, M.~Sarajlić, X.~Li, and F.~Tufvesson, ``Deep
  convolutional neural networks for massive {MIMO} fingerprint-based
  positioning,'' in \emph{Proc. {IEEE} 28th {Annu}. {Int}. {Symp}. {Pers}.,
  {Indoor}, {Mobile} {Radio} {Commun}. ({PIMRC})}, Oct. 2017, pp. 1--6.

\bibitem{studerChannelChartingLocating2018}
\BIBentryALTinterwordspacing
C.~Studer, S.~Medjkouh, E.~Gonultaş, T.~Goldstein, and O.~Tirkkonen,
  ``\BIBforeignlanguage{en-US}{Channel charting: {Locating} users within the
  radio environment using channel state information},''
  \emph{\BIBforeignlanguage{en-US}{IEEE Access}}, vol.~6, pp. 47\,682--47\,698,
  2018. [Online]. Available:
  \url{https://ieeexplore.ieee.org/document/8444621/}
\BIBentrySTDinterwordspacing

\bibitem{alyRef2}
\BIBentryALTinterwordspacing
J.~Deng, S.~Medjkouh, N.~Malm, O.~Tirkkonen, and C.~Studer, ``Multipoint
  channel charting for wireless networks,'' in \emph{52nd {Asilomar} {Conf}.
  {Signals}, {Syst}., {Comput}.}, 2018, pp. 286--290. [Online]. Available:
  \url{https://doi.org/10.1109/acssc.2018.8645281}
\BIBentrySTDinterwordspacing

\bibitem{alyRef6}
\BIBentryALTinterwordspacing
C.~Geng, H.~Huang, and J.~Langerman, ``Multipoint channel charting with
  multiple-input multiple-output convolutional autoencoder,'' in
  \emph{{IEEE}/{ION} {Position}, {Location} {Navigat}. {Symp}. ({PLANS})},
  2020, pp. 1022--1028. [Online]. Available:
  \url{https://doi.org/10.1109/plans46316.2020.9109875}
\BIBentrySTDinterwordspacing

\bibitem{alyRef9}
\BIBentryALTinterwordspacing
J.~Pihlajasalo, M.~Koivisto, J.~Talvitie, S.~Ali-Löytty, and M.~Valkama,
  ``Absolute positioning with unsupervised multipoint channel charting for {5G}
  networks,'' in \emph{{IEEE} 92nd {Veh}. {Technol}. {Conf}. ({VTC}-{Fall})},
  2020, pp. 1--5. [Online]. Available:
  \url{https://doi.org/10.1109/vtc2020-fall49728.2020.9348571}
\BIBentrySTDinterwordspacing

\bibitem{alyRef14}
\BIBentryALTinterwordspacing
J.~Deng, O.~Tirkkonen, J.~Zhang, X.~Jiao, and C.~Studer, ``Network-side
  localization via semi-supervised multi-point channel charting,'' in
  \emph{Int. {Wireless} {Commun}. {Mobile} {Comput}. ({IWCMC})}, 2021, pp.
  1654--1660. [Online]. Available:
  \url{https://doi.org/10.1109/iwcmc51323.2021.9498723}
\BIBentrySTDinterwordspacing

\bibitem{alyRef20}
\BIBentryALTinterwordspacing
P.~Agostini, Z.~Utkovski, and S.~Stanczak, ``Federated learning for multipoint
  channel charting,'' in \emph{{IEEE} 23rd {Int}. {Workshop} {Signal}
  {Process}. {Adv}. {Wireless} {Commun}. ({SPAWC})}, 2022, pp. 1--5. [Online].
  Available: \url{https://doi.org/10.1109/spawc51304.2022.9833960}
\BIBentrySTDinterwordspacing

\bibitem{garauBurgueraDistributedMultipointChannel2026}
P.~Garau~Burguera, H.~Al-Tous, and O.~Tirkkonen, ``Distributed multi-point
  channel charting for cell-free massive {MIMO} systems,'' in \emph{2026 {IEEE}
  {Vehicular} {Technology} {Conference} ({VTC2026}-{Spring})}, 2026, pp. 1--6.

\bibitem{garauBurgueraDistributedAlgorithmsWideArea2026}
\BIBentryALTinterwordspacing
------, ``Distributed algorithms for wide-area channel charting in cell-free
  massive {MIMO} systems,'' in \emph{{IEEE} {Global} {Communications}
  {Conference} ({GLOBECOM})}, 2026. [Online]. Available:
  \url{https://research.aalto.fi/en/publications/distributed-algorithms-for-wide-area-channel-charting-in-cell-fre/}
\BIBentrySTDinterwordspacing

\bibitem{vindasMultiSiteWirelessChannel2024}
Y.~Vindas and M.~Guillaud, ``Multi-site wireless channel charting through
  latent space alignment,'' in \emph{2024 {IEEE} 25th {International}
  {Workshop} on {Signal} {Processing} {Advances} in {Wireless} {Communications}
  ({SPAWC})}, 2024.

\bibitem{alyRef8}
\BIBentryALTinterwordspacing
P.~Ferrand, A.~Decurninge, L.~G. Ordoñez, and M.~Guillaud, ``Triplet-based
  wireless channel charting,'' in \emph{{GLOBECOM} {IEEE} {Global} {Commun}.
  {Conf}.}, 2020, pp. 1--6. [Online]. Available:
  \url{https://doi.org/10.1109/globecom42002.2020.9322643}
\BIBentrySTDinterwordspacing

\bibitem{alyRef11}
\BIBentryALTinterwordspacing
------, ``Triplet-based wireless channel charting: {Architecture} and
  experiments,'' \emph{IEEE Journal on Selected Areas in Communications},
  vol.~39, no.~8, pp. 2361--2373, 2021. [Online]. Available:
  \url{https://doi.org/10.1109/jsac.2021.3087251}
\BIBentrySTDinterwordspacing

\bibitem{alyRef16}
\BIBentryALTinterwordspacing
B.~Rappaport, E.~Gönültas, J.~Hoydis, M.~Arnold, P.~K. Srinath, and
  C.~Studer, ``Improving channel charting using a split triplet loss and an
  inertial regularizer,'' in \emph{17th {Int}. {Symp}. {Wireless} {Commun}.
  {Syst}. ({ISWCS})}, 2021, pp. 1--6. [Online]. Available:
  \url{https://doi.org/10.1109/iswcs49558.2021.9562215}
\BIBentrySTDinterwordspacing

\bibitem{alyRef19}
\BIBentryALTinterwordspacing
T.~Yassine, L.~L. Magoarou, S.~Paquelet, and M.~Crussière, ``Leveraging
  triplet loss and nonlinear dimensionality reduction for on-the-fly channel
  charting,'' in \emph{{IEEE} 23rd {Int}. {Workshop} {Signal} {Process}. {Adv}.
  {Wireless} {Commun}. ({SPAWC})}, 2022, pp. 1--5. [Online]. Available:
  \url{https://doi.org/10.1109/spawc51304.2022.9834035}
\BIBentrySTDinterwordspacing

\bibitem{alyRef21}
\BIBentryALTinterwordspacing
F.~Euchner, P.~Stephan, M.~Gauger, S.~Dörner, and S.~T. Brink, ``Improving
  triplet-based channel charting on distributed massive {MIMO} measurements,''
  in \emph{{IEEE} 23rd {Int}. {Workshop} {Signal} {Process}. {Adv}. {Wireless}
  {Commun}. ({SPAWC})}, 2022, pp. 1--5. [Online]. Available:
  \url{https://doi.org/10.1109/spawc51304.2022.9833925}
\BIBentrySTDinterwordspacing

\bibitem{alyRef7}
\BIBentryALTinterwordspacing
P.~Kazemi, H.~Al-Tous, C.~Studer, and O.~Tirkkonen, ``{SNR} prediction in
  cellular systems based on channel charting,'' in \emph{{IEEE} 8th {Int}.
  {Conf}. {Commun}. {Netw}. ({ComNet})}, 2020, pp. 1--8. [Online]. Available:
  \url{https://doi.org/10.1109/comnet47917.2020.9306087}
\BIBentrySTDinterwordspacing

\bibitem{alyRef13}
\BIBentryALTinterwordspacing
P.~Kazemi, T.~Ponnada, H.~Al-Tous, Y.-C. Liang, and O.~Tirkkonen, ``Channel
  charting based beam {SNR} prediction,'' in \emph{Joint {Eur}. {Conf}. {Netw}.
  {Commun}. {6G} {Summit} ({EuCNC}/{6G} {Summit})}, 2021, pp. 72--77. [Online].
  Available: \url{https://doi.org/10.1109/eucnc/6gsummit51104.2021.9482548}
\BIBentrySTDinterwordspacing

\bibitem{alyRef23}
\BIBentryALTinterwordspacing
P.~Kazemi, H.~Al-Tous, C.~Studer, and O.~Tirkkonen, ``Channel charting assisted
  beam tracking,'' in \emph{{IEEE} 95th {Veh}. {Technol}. {Conf}. ({VTC}
  {Spring})}, 2022, pp. 1--5. [Online]. Available:
  \url{https://doi.org/10.1109/vtc2022-spring54318.2022.9860709}
\BIBentrySTDinterwordspacing

\bibitem{alyRef10}
\BIBentryALTinterwordspacing
L.~Ribeiro, M.~Leinonen, H.~Djelouat, and M.~Juntti, ``Channel charting for
  pilot reuse in {mMTC} with spatially correlated {MIMO} channels,'' in
  \emph{{IEEE} {GLOBECOM} {Workshops} ({GC} {Wkshps}}, 2020, pp. 1--6.
  [Online]. Available: \url{https://doi.org/10.1109/gcwkshps50303.2020.9367434}
\BIBentrySTDinterwordspacing

\bibitem{alyRef22}
\BIBentryALTinterwordspacing
L.~Ribeiro, M.~Leinonen, I.~Rathnayaka, H.~Al-Tous, and M.~Juntti, ``Channel
  charting aided pilot allocation in multi-cell massive {MIMO} {mMTC}
  networks,'' in \emph{{IEEE} 23rd {Int}. {Workshop} {Signal} {Process}. {Adv}.
  {Wireless} {Commun}. ({SPAWC})}, 2022, pp. 1--5. [Online]. Available:
  \url{https://doi.org/10.1109/spawc51304.2022.9834004}
\BIBentrySTDinterwordspacing

\bibitem{garauBurgueraPilotAllocationCellFree2024}
P.~Garau~Burguera, B.~Shaikh, H.~Al-Tous, M.~Juntti, and O.~Tirkkonen, ``Pilot
  allocation for cell-free massive {MIMO} based on channel charting,'' in
  \emph{2024 58th {Asilomar} {Conference} on {Signals}, {Systems}, and
  {Computers}}, 2024, pp. 1647--1652.

\bibitem{stephanChannelChartingBasedChannel2025}
\BIBentryALTinterwordspacing
P.~Stephan, F.~Euchner, and S.~t. Brink, ``Channel charting-based channel
  prediction on real-world distributed massive {MIMO} {CSI},'' in \emph{2025
  {IEEE} {Wireless} {Communications} and {Networking} {Conference} ({WCNC})},
  Mar. 2025, pp. 1--6, iSSN: 1558-2612. [Online]. Available:
  \url{https://ieeexplore.ieee.org/document/10978279/}
\BIBentrySTDinterwordspacing

\bibitem{alyModelBasedApproachesChannel2024}
\BIBentryALTinterwordspacing
A.~Aly and E.~Ayanoglu, ``\BIBforeignlanguage{en-US}{Model-based approaches to
  channel charting},'' \emph{\BIBforeignlanguage{en-US}{IEEE Transactions on
  Communications}}, vol.~72, no.~2, pp. 1207--1222, Feb. 2024. [Online].
  Available: \url{https://ieeexplore.ieee.org/document/10305209/}
\BIBentrySTDinterwordspacing

\bibitem{jiangAlternativeChannelCharting2024}
\BIBentryALTinterwordspacing
Y.~Jiang and E.~Ayanoglu, ``\BIBforeignlanguage{en}{Alternative channel
  charting techniques in cellular wireless communications},'' in
  \emph{\BIBforeignlanguage{en}{2024 58th {Asilomar} {Conference} on {Signals},
  {Systems}, and {Computers}}}, Oct. 2024, pp. 1653--1659, arXiv:2412.13217
  [eess.SY]. [Online]. Available: \url{http://arxiv.org/abs/2412.13217}
\BIBentrySTDinterwordspacing

\bibitem{luTutorialNearFieldXLMIMO2024}
\BIBentryALTinterwordspacing
H.~Lu, Y.~Zeng, C.~You, Y.~Han, J.~Zhang, Z.~Wang, Z.~Dong, S.~Jin, C.-X. Wang,
  T.~Jiang, X.~You, and R.~Zhang, ``\BIBforeignlanguage{en-US}{A tutorial on
  near-field {XL}-{MIMO} communications towards {6G}},'' Apr. 2024,
  arXiv:2310.11044 [cs.IT]. [Online]. Available:
  \url{http://arxiv.org/abs/2310.11044}
\BIBentrySTDinterwordspacing

\bibitem{leiNearFieldUserLocalization2025}
\BIBentryALTinterwordspacing
H.~Lei, J.~Zhang, Z.~Wang, B.~Ai, and E.~Björnson, ``Near-field user
  localization and channel estimation for {XL}-{MIMO} systems: {Fundamentals},
  recent advances, and outlooks,'' \emph{IEEE Wireless Communications},
  vol.~32, no.~4, pp. 190--198, Aug. 2025. [Online]. Available:
  \url{https://ieeexplore.ieee.org/document/10839245/}
\BIBentrySTDinterwordspacing

\bibitem{cuiChannelEstimationExtremely2022a}
\BIBentryALTinterwordspacing
M.~Cui and L.~Dai, ``Channel estimation for extremely large-scale {MIMO}:
  {Far}-field or near-field?'' \emph{IEEE Transactions on Communications},
  vol.~70, no.~4, pp. 2663--2677, Apr. 2022. [Online]. Available:
  \url{https://ieeexplore.ieee.org/document/9693928/}
\BIBentrySTDinterwordspacing

\bibitem{luCommunicatingExtremelyLargeScale2022}
\BIBentryALTinterwordspacing
H.~Lu and Y.~Zeng, ``\BIBforeignlanguage{en-US}{Communicating with extremely
  large-scale array/surface: {Unified} modeling and performance analysis},''
  \emph{\BIBforeignlanguage{en-US}{IEEE Transactions on Wireless
  Communications}}, vol.~21, no.~6, pp. 4039--4053, Jun. 2022. [Online].
  Available: \url{https://ieeexplore.ieee.org/document/9617121/}
\BIBentrySTDinterwordspacing

\bibitem{dongNearFieldSpatialCorrelation2022a}
\BIBentryALTinterwordspacing
Z.~Dong and Y.~Zeng, ``\BIBforeignlanguage{en-US}{Near-field spatial
  correlation for extremely large-scale array communications},''
  \emph{\BIBforeignlanguage{en-US}{IEEE Communications Letters}}, vol.~26,
  no.~7, pp. 1534--1538, Jul. 2022. [Online]. Available:
  \url{https://ieeexplore.ieee.org/document/9763525/}
\BIBentrySTDinterwordspacing

\bibitem{ben-itzhakRISEnabledWirelessChannel2026}
\BIBentryALTinterwordspacing
G.~Ben-Itzhak and E.~Ayanoglu, ``{RIS}-enabled wireless channel equalization:
  {Adaptive} {RIS} equalizer and deep reinforcement learning,'' \emph{IEEE Open
  Journal of the Communications Society}, vol.~7, pp. 8786--8808, 2026.
  [Online]. Available: \url{https://ieeexplore.ieee.org/document/11623122/}
\BIBentrySTDinterwordspacing

\bibitem{liuNearFieldCommunicationsTutorial2023}
\BIBentryALTinterwordspacing
Y.~Liu, Z.~Wang, J.~Xu, C.~Ouyang, X.~Mu, and R.~Schober,
  ``\BIBforeignlanguage{en-US}{Near-field communications: {A} tutorial
  review},'' \emph{\BIBforeignlanguage{en-US}{IEEE Open Journal of the
  Communications Society}}, vol.~4, pp. 1999--2049, 2023. [Online]. Available:
  \url{https://ieeexplore.ieee.org/document/10220205/}
\BIBentrySTDinterwordspacing

\bibitem{jiangModelBasedApproachesChannel}
Y.~Jiang and E.~Ayanoglu, ``\BIBforeignlanguage{en}{Model-based approaches for
  channel charting in next-generation wireless networks with large-scale
  antenna arrays},'' in \emph{\BIBforeignlanguage{en}{2026 {IEEE} 27th
  {International} {Workshop} on {Signal} {Processing} and {Artificial}
  {Intelligence} for {Wireless} {Communications} ({SPAWC})}}.\hskip 1em plus
  0.5em minus 0.4em\relax IEEE, Sep. 2026.

\bibitem{shermanPropertiesFocusedApertures1962}
\BIBentryALTinterwordspacing
J.~Sherman, ``Properties of focused apertures in the {Fresnel} region,''
  \emph{IRE Transactions on Antennas and Propagation}, vol.~10, no.~4, pp.
  399--408, Jul. 1962. [Online]. Available:
  \url{https://ieeexplore.ieee.org/document/1137900/}
\BIBentrySTDinterwordspacing

\bibitem{burdenNumericalAnalysis2011}
R.~L. Burden and J.~D. Faires, \emph{Numerical analysis}, 9th~ed.\hskip 1em
  plus 0.5em minus 0.4em\relax Boston, MA: Brooks/Cole, Cengage Learning, 2011.

\bibitem{nadeemElevationBeamformingFull2019}
\BIBentryALTinterwordspacing
Q.-U.-A. Nadeem, A.~Kammoun, and M.-S. Alouini,
  ``\BIBforeignlanguage{en-US}{Elevation beamforming with full dimension {MIMO}
  architectures in {5G} systems: {A} tutorial},''
  \emph{\BIBforeignlanguage{en-US}{IEEE Communications Surveys \& Tutorials}},
  vol.~21, no.~4, pp. 3238--3273, 2019. [Online]. Available:
  \url{https://ieeexplore.ieee.org/document/8770245/}
\BIBentrySTDinterwordspacing

\bibitem{selvanFraunhoferFresnelDistances2017}
\BIBentryALTinterwordspacing
K.~T. Selvan and R.~Janaswamy, ``Fraunhofer and {Fresnel} distances: {Unified}
  derivation for aperture antennas,'' \emph{IEEE Antennas and Propagation
  Magazine}, vol.~59, no.~4, pp. 12--15, Aug. 2017. [Online]. Available:
  \url{https://ieeexplore.ieee.org/document/7942128/}
\BIBentrySTDinterwordspacing

\bibitem{FluidAntennaArrayEnabled}
\BIBentryALTinterwordspacing
J.~Ren, Y.~Tian, B.~Liu, T.~Wu, W.~Liu, K.-K. Wong, K.-F. Tong, and K.-M. Luk,
  ``\BIBforeignlanguage{en-US}{An fluid antenna array-enabled {DOA} estimation
  method: {End}-fire effect suppression}.'' [Online]. Available:
  \url{https://arxiv.org/html/2512.18981}
\BIBentrySTDinterwordspacing

\bibitem{biswasEvaluationProjectionAlgorithms1981}
\BIBentryALTinterwordspacing
G.~Biswas, A.~K. Jain, and R.~C. Dubes, ``Evaluation of projection
  algorithms,'' \emph{IEEE Transactions on Pattern Analysis and Machine
  Intelligence}, vol. PAMI-3, no.~6, pp. 701--708, Nov. 1981. [Online].
  Available: \url{https://ieeexplore.ieee.org/document/4767175/}
\BIBentrySTDinterwordspacing

\bibitem{yinViSOMNovelMethod2002}
\BIBentryALTinterwordspacing
H.~Yin, ``{ViSOM} - {A} novel method for multivariate data projection and
  structure visualization,'' \emph{IEEE Transactions on Neural Networks},
  vol.~13, no.~1, pp. 237--243, Jan. 2002. [Online]. Available:
  \url{https://ieeexplore.ieee.org/document/977314/}
\BIBentrySTDinterwordspacing

\end{thebibliography}
\vfill

\end{document}